\documentclass[11pt]{article}
\pdfoutput=1
\usepackage{lmodern}
\usepackage[margin=1in]{geometry}
\usepackage{array,amsmath,amssymb,amsthm,mathtools,booktabs,enumitem,graphicx,tikz}
\usetikzlibrary{arrows.meta,positioning}
\usepackage[colorlinks=true,linkcolor=blue,citecolor=blue,urlcolor=blue]{hyperref}
\newtheorem{theorem}{Theorem}[section]
\newtheorem{proposition}[theorem]{Proposition}
\newtheorem{lemma}[theorem]{Lemma}
\newtheorem{corollary}[theorem]{Corollary}
\newtheorem{fact}[theorem]{Fact}
\theoremstyle{definition}
\newtheorem{definition}[theorem]{Definition}
\newtheorem{example}[theorem]{Example}
\newtheorem{remark}[theorem]{Remark}
\newtheorem{question}[theorem]{Open question}
\newtheorem*{restatedx}{\restname}
\newcommand{\restname}{}\newenvironment{restated}[1][]{\renewcommand{\restname}{#1}\begin{restatedx}}{\end{restatedx}}
\newcommand{\R}{\mathbb{R}}
\newcommand{\C}{\mathbb{C}}
\newcommand{\Sym}{\mathbb{S}}
\newcommand{\Sol}{\operatorname{Sol}}
\newcommand{\rank}{\operatorname{rank}}
\newcommand{\tr}{\operatorname{tr}}
\newcommand{\im}{\operatorname{im}}
\newcommand{\row}{\operatorname{row}}
\newcommand{\adj}{\operatorname{adj}}
\newcommand{\cA}{\mathfrak{A}}

\newcommand{\cP}{\mathcal{P}}
\newcommand{\cS}{\mathcal{S}}
\newcommand{\feas}{\mathrm{feas}}
\setlist{itemsep=2pt,topsep=3pt}

\newcommand{\slo}{\operatorname{low}}

\title{When Can a Control Problem Be Turned into an LMI?\\[3pt]
\large Algebraic and Topological Obstructions to Convexification}
\author{Donghwan Lee\\[2pt]
{\small School of Electrical Engineering, Korea Advanced Institute of Science and Technology (KAIST),}\\
{\small Daejeon, South Korea}\\
{\small\texttt{donghwan@kaist.ac.kr}}}
\date{December 26, 2026}
\hypersetup{pdftitle={When Can a Control Problem Be Turned into an LMI?},pdfauthor={Donghwan Lee},pdfsubject={Algebraic and topological obstructions to convexification}}
\begin{document}
\maketitle

\begin{abstract}
A change of variables such as $Y=KG$ can simplify the stability inequality while complicating the constraint on the gain $K$. We characterize convexity of the transformed pairs by invariance of the gain space under a matrix algebra. For dynamic output feedback we give tests for one fixed plant and for all plants, and distinguish convexity of the normalized image from preservation of stabilizability. For a finite family of plants, a Gramian-based update gives a stationarity test even when its inner infimum is unattained. We then study equivalences that preserve all solutions and allow changes of coordinates and convex slack fibres. Under the semialgebraic rules specified here, an open solution set admits a strict LMI reformulation exactly when it is semialgebraic and either empty or contractible. This existence statement allows domains defined using the solution set itself. For second-order static output feedback we construct one semialgebraic reformulation valid across all input and output ranks. Upper triangular stabilizers form a contractible set for identity actuation but can be disconnected for a permutation of the inputs. For a segment of two-dimensional plants, the full robust gain set has the homotopy type of a circle and no gain admits a common quadratic certificate.
\end{abstract}

\section{Introduction}

The system $x_{t+1}=Ax_t+Bu_t$ with $u_t=Kx_t$ is stable exactly when there is $P\succ0$ with
\begin{equation}\label{eq:sfbilin}
P-(A+BK)P(A+BK)^T\succ0 .
\end{equation}
This is not an LMI in $(K,P)$, because of the product $KP$. The standard remedy is to put $Y=KP$, which loses nothing since $K=YP^{-1}$, and to take a Schur complement:
\begin{equation}\label{eq:sflmi}
\begin{bmatrix}P&AP+BY\\(AP+BY)^T&P\end{bmatrix}\succ0 .
\end{equation}
For static output feedback $u_t=Ky_t$, $y_t=Cx_t$, set $Z=KCP$. If $C$ has full row rank, then $K=ZP^{-1}C^+$, where $C^+$ is the Moore--Penrose inverse. The difficulty is enforcing $\row(Z)\subseteq\row(CP)$ as $P$ varies. If $C$ is row deficient, one must also retain the freedom in the kernel of $K\mapsto KC$. The same difficulty appears whenever the gain has a prescribed structure, as in decentralized control: the constraint on $K$ is linear, but the resulting constraint on $Y=KP$ usually is not. No exact LMI of this kind is known for static output feedback, and recent preprints report that the problem is computationally hard~\cite{Lof26,ACNT26,Liu26}. Is this a failure of imagination, or is there a structural reason? We answer two questions.

\paragraph{When does a given substitution work?} Let the gain be restricted to a linear subspace $\cS$ and the Lyapunov matrix to a linear subspace $\cP$. The structure of $K$ becomes a linear constraint on $Y$ when the set of pairs $(KP,P)$ is convex. Theorem~\ref{thm:module} says:
\begin{quote}
\emph{The set of pairs $(KP,P)$ is convex if and only if $KPQ^{-1}\in\cS$ for all $K\in\cS$ and all positive definite $P,Q\in\cP$.}
\end{quote}
In other words, $\cS$ must be a \emph{module} over the algebra generated by the products $PQ^{-1}$. This is a finite linear-algebra test.

\paragraph{When can no substitution work?} We call a problem \emph{reachable from an LMI} if a finite sequence of the four operations of Section~\ref{sec:Mtopo} and their inverses connects it with an LMI. Every step is an equivalence, so such an LMI describes \emph{all} solutions. Corollary~\ref{cor:semialg} says:
\begin{quote}
\emph{A problem is reachable from an LMI by semialgebraic steps if and only if its solution set is semialgebraic and is empty or contractible.}
\end{quote}
Informally, ``contractible'' means one piece without holes, and ``semialgebraic'' means described by finitely many polynomial equations and inequalities. Rational substitutions such as $K=YP^{-1}$ are semialgebraic on their natural domains. The converse permits arbitrary semialgebraic homeomorphisms of open feasible sets. It gives no bound on the cost of finding or evaluating such a map.

The two answers fit together. When the first criterion holds, the transformed structural constraint is linear. The resulting design LMI may find only some of the gains, because the Lyapunov structure is restricted. The second criterion concerns the specified operations together and asks for all gains. Both concern \emph{design}: the LMI must return the gains. LMIs that only \emph{decide} whether, say, a stabilizing gain exists are a different matter; for static output feedback in fixed dimensions they do exist. They are the subject of the companion paper~\cite{LeeDec}.

\paragraph{Contributions.}
\begin{enumerate}
\item We characterize convexity of the full transformed pairs for symmetric and nonsymmetric multipliers (Theorems~\ref{thm:module} and~\ref{thm:slack}). For dynamic output feedback, Theorem~\ref{thm:dofmodule} and Propositions~\ref{prop:coupled} and~\ref{prop:fixed} treat product and coupled realization constraints. Example~\ref{ex:normalization} shows how normalization can lose all stabilizers.
\item For a prescribed reference we identify all compatible linear slack spaces and their largest member (Proposition~\ref{prop:largest}). We compute the algebra for net tie-line measurements (Proposition~\ref{prop:tie}) and compare certificates on load-frequency models.
\item The inner value in a Gramian-based iteration equals the current cost exactly at directionally stationary gains (Theorem~\ref{thm:ref}). A rank test guarantees compact sublevels and hence existence of stabilizing accumulation points (Corollary~\ref{cor:compact}).
\item A necessary and sufficient condition for reachability using semialgebraic operations (Theorems~\ref{thm:inv} and~\ref{thm:nash}, Corollary~\ref{cor:semialg}). With unrestricted semialgebraic slack domains, rational coordinate changes suffice (Proposition~\ref{prop:rationaltube}).
\item Section~\ref{sec:Mconseq} separates structured and robust problems by their solution sets. It gives a uniform second-order output-feedback construction (Theorem~\ref{thm:uniformsof}), a contraction for triangular feedback under identity actuation (Proposition~\ref{prop:triangle}), and a circle of robust gains up to homotopy (Theorem~\ref{thm:ring}).
\end{enumerate}

\paragraph{Related work.} \emph{Algebraic criteria.} Furieri et al.~\cite{FZPK20} give sparsity invariance tests and maximal denominator patterns. Ferrante, Dabbene and Ravazzi~\cite{FDR20} impose the same multiplier condition as ours at the identity for invertible slacks. We ask when the \emph{entire set of transformed pairs} is convex, including for linear spaces with no admissible identity reference. This yields a converse for general linear gain spaces and a test for coupled dynamic realizations. Quadratic invariance~\cite{RL06,LL16} instead concerns a plant-dependent feedback transformation. Section~\ref{sec:Mref} relates the iteration to extended $H_2$ inequalities~\cite{OGB02,MEDS25} and successive upper-bound minimization~\cite{RHL13}.

\emph{Topology.} Stable equivalence of realization spaces already uses rational maps and projections~\cite{RGZ95,Boege22}. We use its convex-fibre argument and ask for a converse for strict LMIs. Disconnected stabilizers are classical~\cite{Ack80,BMM19a,BMM19b,FL19,FL20}. The full triangular example below contains a known disconnected line section, and the cubic example specializes a polynomial family of Gryazina and Polyak~\cite{GP05}. We give explicit comparisons in Section~\ref{sec:Mconseq}. For the robust segment we determine the homotopy type of the entire feasible gain set. Appendix~\ref{sec:related} gives further comparisons and the scope of the literature review.

\section{Preliminaries}\label{sec:Mprelim}

Vector norms are Euclidean and $\|\cdot\|_2$ (also written $\|\cdot\|$ unless specified otherwise) is the induced spectral norm. We specify weak and strict inequalities separately. The reachability framework of Section~\ref{sec:Mtopo} concerns strict LMIs on open domains. It does not classify general semidefinite programs with weak inequalities or optimal-value constraints.

$\Sym^n$ is the space of real symmetric $n\times n$ matrices, and $M_n=\R^{n\times n}$. For a set $U$ of matrices, $UP=\{XP:X\in U\}$. A square matrix is \emph{Schur} if all its eigenvalues lie in the open unit disk. $X$ is Schur if and only if $P-XPX^T\succ0$ for some $P\succ0$, and if and only if $P-X^TPX\succ0$ for some $P\succ0$ (Lemma~\ref{fact:lyap}). By the Schur complement (Lemma~\ref{lem:schur}), for $P\succ0$,
\begin{equation}\label{eq:lyapforms}
P-XPX^T\succ0\iff\begin{bmatrix}P&XP\\PX^T&P\end{bmatrix}\succ0,\qquad
P-X^TPX\succ0\iff\begin{bmatrix}P&(PX)^T\\PX&P\end{bmatrix}\succ0.
\end{equation}
A real $2\times2$ matrix $X$ is Schur if and only if (proof in Lemma~\ref{lem:2x2})
\begin{equation}\label{eq:2x2}
1-\det X>0,\qquad 1-\tr X+\det X>0,\qquad 1+\tr X+\det X>0 .
\end{equation}

\section{The module criterion}\label{sec:Mmodule}

\subsection{Symmetric Lyapunov matrices}

Let $\cP\subseteq\Sym^n$ be a subspace of allowed Lyapunov matrices with $\cP^+=\{P\in\cP:P\succ0\}\neq\emptyset$. Let $\cA(\cP)$ be the span of all products $P_1Q_1^{-1}\cdots P_rQ_r^{-1}$ with $P_i,Q_i\in\cP^+$. This matrix algebra contains $I$. If $I\in\cP$, it is the algebra generated by $\cP$, since $\cP^+$ spans $\cP$ and each $Q_i^{-1}$ is a polynomial in $Q_i$.
Let $\cS\subseteq\R^{m\times n}$ be a subspace of allowed variations and $A\in\R^{m\times n}$ a fixed offset. We call $\cS$ a \emph{right $\cA(\cP)$-module} if $XT\in\cS$ for all $X\in\cS$, $T\in\cA(\cP)$. Define
\[
\mathcal Z_R(A)=\{((A+K)P,\ P):K\in\cS,\ P\in\cP^+\}.
\]
When $m=n$, also put $\mathcal Z_L(A)=\{(P(A+K),P):K\in\cS,\ P\in\cP^+\}$. For state feedback one may apply the square case to closed-loop variations $BK$, or the rectangular case with zero offset to the gain $K$ itself.

\begin{theorem}[Module criterion]\label{thm:module}
The set $\mathcal Z_R(A)$ is convex for every offset $A$ if and only if $\cS$ is a right $\cA(\cP)$-module. In that case, for any fixed $P_0\in\cP^+$,
\[
\mathcal Z_R(A)=\{(Y,P):P\in\cP^+,\ Y-AP\in\cS P_0\},
\]
a set cut out by linear equations and the condition $P\succ0$. Symmetrically (with $m=n$), $\mathcal Z_L(A)$ is convex for every $A$ if and only if $T\cS\subseteq\cS$ for all $T\in\cA(\cP)^T$, and then $\mathcal Z_L(A)=\{(Z,P):P\in\cP^+,\ Z-PA\in P_0\cS\}$.
\end{theorem}
\begin{proof}
($\Leftarrow$) Let $P,Q\in\cP^+$. Since $PQ^{-1}\in\cA(\cP)$, the module condition gives $\cS PQ^{-1}\subseteq\cS$, that is, $\cS P\subseteq\cS Q$. Exchanging $P$ and $Q$ gives $\cS P=\cS Q$. As $K$ ranges over $\cS$, $(A+K)P$ ranges over $AP+\cS P=AP+\cS P_0$. This is the stated formula, and its right side is convex.

($\Rightarrow$) Take $A=0$ and write $\mathcal Z=\mathcal Z_R(0)$. If $(KP,P)\in\mathcal Z$ and $t>0$, then $(tKP,tP)\in\mathcal Z$. So $\mathcal Z$, being convex, is closed under addition. Let $K\in\cS$ and $P,Q\in\cP^+$, and choose $t>0$ with $Q-tP\succ0$. Then $(tKP,tP)$ and $(0,Q-tP)$ lie in $\mathcal Z$, and so does their sum $(tKP,Q)$. By the definition of $\mathcal Z$, $tKP=K'Q$ for some $K'\in\cS$, that is, $KPQ^{-1}=K'/t\in\cS$. Applying this repeatedly and taking linear combinations gives $\cS T\subseteq\cS$ for all $T\in\cA(\cP)$. The left case is the same, with $(tPK,tP)+(0,Q-tP)=(QK',Q)$.
\end{proof}

For square $X=A+K$, the inequality $P-XPX^T\succ0$ with $P\succ0$ is equivalent by~\eqref{eq:lyapforms} to $\left[\begin{smallmatrix}P&Y\\Y^T&P\end{smallmatrix}\right]\succ0$ with $Y=XP$. The module condition gives an LMI in $(Y,P)$ with linear side constraints, and $K=YP^{-1}-A$. With $\cP=\Sym^n$ this describes all Schur matrices in $A+\cS$. A smaller $\cP$ can ease the module condition at the cost of excluding some Lyapunov certificates. For gains in $\cS\subseteq\R^{m\times n}$, the same linear constraint on $Y=KP$ serves several plants $(A_i,B_i)$ at once when they share $P$. If the module condition fails, even two feasible Lyapunov pairs for a suitable plant can have a midpoint that recovers a forbidden gain (Appendix~\ref{sec:module}).

\begin{corollary}[Unconstrained Lyapunov matrix]\label{cor:free}
Let $\cP=\Sym^n$. Then $\cA(\cP)=M_n$, and $\cS$ is a right $M_n$-module if and only if $\cS=\{K\in\R^{m\times n}:\im K\subseteq U\}$ for some subspace $U\subseteq\R^m$.
\end{corollary}

Thus with an unconstrained Lyapunov matrix, the pairs $(KP,P)$ form a convex set precisely when the gain structure specifies a subspace of allowed actuator directions and imposes no further restrictions.

\begin{corollary}[Static output feedback]\label{cor:sofmodule}
Let $B\in\R^{n\times m}$ and $C\in\R^{p\times n}$ both be nonzero. Set $\cS=\{BKC:K\in\R^{m\times p}\}$ and $\cP=\Sym^n$. For $X=A+BKC$, the pairs $(PX,P)$ admit the linear description in Theorem~\ref{thm:module} for every $A$ if and only if $\rank B=n$. The corresponding condition for $(XP,P)$ is $\rank C=n$.
\end{corollary}

For $n=2$ one further fact completes the classification. If $\rank B=1$ or $\rank C=1$, the characteristic polynomial of $A+BKC$ is affine in $K$ for every $n$ (Proposition~\ref{prop:rankone}).

\begin{corollary}[Second-order static output feedback]\label{cor:sof2}
For $n=2$ the following three rational formulas preserve all stabilizing gains. In the first two cases take $P\in\Sym^2$, $U\in\R^{m\times p}$ and impose
\[
\begin{bmatrix}P&Z\\Z^T&P\end{bmatrix}\succ0.
\]
Use either applicable row, with $B^+,C^+$ denoting Moore--Penrose inverses.
\begin{center}\small
\begin{tabular}{@{}lll@{}}\toprule
case & off-diagonal block $Z$ & gain recovery\\\midrule
$\rank B=2$ & $(PA+BUC)^T$ & $K=(B^+P^{-1}B+I_m-B^+B)U$\\[2pt]
$\rank C=2$ & $AP+BUC$ & $K=U(CP^{-1}C^++I_p-CC^+)$\\\bottomrule
\end{tabular}
\end{center}
If both ranks are at most one, keep $K$ as the variable. With $H=BKC$, set $t=\tr(A+H)$ and $d=\det A+\tr(\adj(A)H)$. The three affine inequalities are
\[
1-d>0,\qquad 1-t+d>0,\qquad 1+t+d>0.
\]
\end{corollary}

Any sparsity pattern is a module over the diagonal matrices. For a single plant with the additional requirement that the closed loop be entrywise nonnegative, $Y=KP$ with diagonal $P$ gives an exact convex formulation with both strict and weak inequalities~\cite{Ran15}. See Table~\ref{tab:module}.

\subsection{Non-symmetric slack variables}

All our criteria follow from one lemma on families of affine subspaces.

\begin{lemma}[Fibre lemma]\label{lem:fibre}
Let $\Omega$ be a nonempty open convex subset of a vector space, and for every $\omega\in\Omega$ let $f(\omega)\in V$ and let $\mathcal W(\omega)\subseteq V$ be a subspace of a vector space $V$, of the same finite dimension $k$ for all $\omega$. Then $\mathcal Z=\{(v,\omega):\omega\in\Omega,\ v\in f(\omega)+\mathcal W(\omega)\}$ is convex if and only if (i) $\mathcal W(\omega)=\mathcal W$ does not depend on $\omega$, and (ii) $\pi\circ f$ is affine on $\Omega$, where $\pi:V\to V/\mathcal W$ is the quotient map.
\end{lemma}
\begin{proof}
($\Leftarrow$) By (i) and (ii), $\mathcal Z=\{(v,\omega):\omega\in\Omega,\ \pi(v)=\pi(f(\omega))\}$, and $\pi(v)-\pi(f(\omega))$ is affine in $(v,\omega)$. So $\mathcal Z$ is convex.

($\Rightarrow$) Let $\omega_1,\omega_2\in\Omega$, $0<t<1$, $\omega_t=(1-t)\omega_1+t\omega_2$, and $w_i\in\mathcal W(\omega_i)$. The points $(f(\omega_i)+w_i,\omega_i)$ lie in $\mathcal Z$, hence so does their convex combination:
\begin{equation}\label{eq:fibrestep}
(1-t)f(\omega_1)+tf(\omega_2)+(1-t)w_1+tw_2\ \in\ f(\omega_t)+\mathcal W(\omega_t).
\end{equation}
Subtract from this the same statement with $w_1=w_2=0$: $(1-t)w_1+tw_2\in\mathcal W(\omega_t)$. With $w_2=0$ or $w_1=0$ we see that $\mathcal W(\omega_t)$ contains $\mathcal W(\omega_1)$ and $\mathcal W(\omega_2)$. All three have dimension $k$, so they are equal. This is (i). Now~\eqref{eq:fibrestep} with $w_1=w_2=0$ says $\pi f(\omega_t)=(1-t)\pi f(\omega_1)+t\pi f(\omega_2)$, which is (ii).
\end{proof}

Applied to $\Omega=\cP^+$, the lemma shows that convexity of $\mathcal Z_R(A)$ for a \emph{single} offset $A$ already implies the module condition.

De Oliveira, Bernussou and Geromel~\cite{dOBG99} showed that $X$ is Schur if and only if there are $P\in\Sym^n$ and $G\in\R^{n\times n}$ with
\begin{equation}\label{eq:ext}
\begin{bmatrix}P&XG\\G^TX^T&G+G^T-P\end{bmatrix}\succ0 ,
\end{equation}
and every solution has $P\succ0$ and $G+G^T\succ0$, so $G$ is invertible (Lemma~\ref{lem:ext}). With $X=A+BK$ and $Y=KG$, $XG=AG+BY$ is affine. The structure is now imposed on the slack: $G$ lies in a subspace $\mathcal G\subseteq\R^{n\times n}$, while $P$ stays a full matrix. Let $\mathcal G^+=\{G\in\mathcal G:G+G^T\succ0\}\neq\emptyset$ and let $\cA(\mathcal G^+)$ be the span of all products $G_1H_1^{-1}\cdots G_rH_r^{-1}$ with $G_i,H_i\in\mathcal G^+$.

\begin{theorem}[Module criterion for slack variables]\label{thm:slack}
Let $\cS\subseteq\R^{n\times n}$ be a subspace and $A\in\R^{n\times n}$. The set $\mathcal Z_G(A)=\{((A+K)G,\ G):K\in\cS,\ G\in\mathcal G^+\}$ is convex if and only if $\cS$ is a right $\cA(\mathcal G^+)$-module. In that case $\mathcal Z_G(A)=\{(W,G):G\in\mathcal G^+,\ W-AG\in\cS G_0\}$ for any $G_0\in\mathcal G^+$. Then~\eqref{eq:ext} with $XG=W$ is an LMI in $(W,G,P)$ with linear side constraints, and $K=WG^{-1}-A$ recovers the gain.
\end{theorem}
\begin{proof}
Every $G\in\mathcal G^+$ is invertible (Lemma~\ref{lem:GGT}). Apply Lemma~\ref{lem:fibre} with $\Omega=\mathcal G^+$, $f(G)=AG$ and $\mathcal W(G)=\cS G$, which has dimension $\dim\cS$. Condition (ii) holds because $f$ is linear. Condition (i) says $\cS GH^{-1}=\cS$ for all $G,H\in\mathcal G^+$, which is the module condition, and then $\cS G=\cS G_0$. Every solution of~\eqref{eq:ext} has $G+G^T\succ0$ (Lemma~\ref{lem:ext}), so no feasible point is lost.
\end{proof}

As before, the LMI is a sufficient condition unless pairs with $G\in\mathcal G$ always exist. It is never more conservative than the symmetric version with $\cP\subseteq\mathcal G$, since one may take $G=P$. What the slack adds is algebras that are \emph{not} closed under transposition; for symmetric $\cP\ni I$, $\cA(\cP)$ always is (Lemma~\ref{lem:star}).

\begin{corollary}[Nested information]\label{cor:poset}
Let $\preceq$ be a partial order on $\{1,\dots,n\}$ and $\mathcal I(\preceq)=\{G:G_{ij}=0\text{ unless }i\preceq j\}$. Let $B=I_n$ and $\cS=\{K:K_{rj}=0\text{ for }j\notin J_r\}$, where $J_r$ is the set of states that actuator $r$ may use. Then $Y=KG$ with $G\in\mathcal I(\preceq)$ gives a convex set $\mathcal Z_G(A)$ if and only if every $J_r$ is an up-set: $i\in J_r$ and $i\preceq j$ imply $j\in J_r$. In particular, triangular slacks work for triangular gains, whereas a symmetric structure $\cP\ni I$ works for them only if $\cP$ consists of diagonal matrices.
\end{corollary}

In random tests with triangular gains and $n=3$, diagonal $P$, diagonal $G$ and triangular $G$ certify $27$, $62$ and $98$ of $200$ stable closed loops (Table~\ref{tab:slack}).

\subsection{Dynamic output feedback}

Consider the plant $x_{t+1}=Ax_t+Bu_t$, $y_t=Cx_t$ with $m$ inputs and $p$ outputs, and a full-order controller $(A_K,B_K,C_K,D_K)$. The transformation of Scherer, Gahinet and Chilali~\cite{SGC97}, normalized by $N=I$, $M^T=I-YX$, uses the variables $X,Y\in\Sym^n$ and
\begin{equation}\label{eq:sgc}
\begin{aligned}
\hat B&=B_K+YBD_K,\qquad \hat C=C_KM^T+D_KCX,\qquad \hat D=D_K,\\
\hat A&=A_KM^T+B_KCX+YBC_KM^T+Y(A+BD_KC)X .
\end{aligned}
\end{equation}
For Lyapunov matrices whose plant--controller cross block $N$ equals $I$, the closed-loop inequality becomes an LMI in $(\hat A,\hat B,\hat C,\hat D,X,Y)$. It implies $(X,Y)\in\Omega=\{(X,Y):\left[\begin{smallmatrix}X&I\\I&Y\end{smallmatrix}\right]\succ0\}$, where $M$ is invertible. Equation~\eqref{eq:sgcinv} recovers the normalized realization. Given a product of subspaces $\mathcal K=\mathcal K_A\times\mathcal K_B\times\mathcal K_C\times\mathcal D$, let $\mathcal Z_{\mathcal K}(A,B,C)$ consist of the tuples obtained by~\eqref{eq:sgc} from controllers in $\mathcal K$ and $(X,Y)\in\Omega$, before imposing stability.

\begin{theorem}[Module criterion for dynamic output feedback]\label{thm:dofmodule}
$\mathcal Z_{\mathcal K}(A,B,C)$ is convex for every plant $(A,B,C)$ of the given dimensions if and only if
\begin{enumerate}
\item[(1)] $\mathcal K_A=\R^{n\times n}$: the controller state matrix is unconstrained;
\item[(2)] $\mathcal K_C=\{C_K:\im C_K\subseteq U\}$ for some subspace $U\subseteq\R^m$;
\item[(3)] $\im D\subseteq U$ for all $D\in\mathcal D$, and $\mathcal K_B\supseteq\{ZD:Z\in\R^{n\times m},\ D\in\mathcal D\}$.
\end{enumerate}
In that case, over $\Omega$ the set $\mathcal Z_{\mathcal K}$ is cut out by the linear constraints $\hat B\in\mathcal K_B$, $\hat C\in\mathcal K_C$, $\hat D\in\mathcal D$, and the inverse transformation returns a controller in $\mathcal K$.
\end{theorem}

The proof applies Lemma~\ref{lem:fibre} over $\Omega$. Condition (ii) forces the bilinear term $YAX$ to vanish modulo $\mathcal W$, which gives (1). Condition (i) makes $\mathcal K_C$ a module over $M_n$, giving (2). Proposition~\ref{prop:coupled} extends the criterion to joint linear constraints on the four blocks.

For a \emph{fixed} plant the test changes. In Proposition~\ref{prop:fixed}, the first block column of a realization must still split off, but the remaining inclusions involve only the given $A,B,C$. For example, a feedthrough direction annihilated by both plant channels may survive. The criterion concerns the image over all $(X,Y)\in\Omega$, before imposing the stability inequality. Rank-constrained formulations that retain the controller explicitly~\cite{KM06} answer a different synthesis question.

The theorem concerns the convexity of normalized variables. When the structure is invariant under changes of controller coordinates, normalization preserves the existence of a stabilizing realization (Remark~\ref{rem:dofsurvive}). Otherwise the LMI can be infeasible even under (1)--(3) and even when an admissible stabilizer exists. Example~\ref{ex:normalization} shows this for diagonal $B_K$.

\section{Decentralized control with local measurements}\label{sec:Mlocal}

\subsection{The largest slack structure}

Which slack structure should one use for a given subspace $\cS\subseteq\R^{m\times n}$ of gains? Put
\[
\mathfrak M(\cS)=\{T\in\R^{n\times n}:\ KT\in\cS\ \text{for all }K\in\cS\},
\]
the solution set of finitely many linear equations (test a basis of $\cS$).

\begin{proposition}[Largest slack structure]\label{prop:largest}\leavevmode
\begin{enumerate}[label=(\alph*)]
\item $\mathfrak M(\cS)$ is an algebra that contains $I$, and it contains $T^{-1}$ for every invertible $T\in\mathfrak M(\cS)$.
\item Let $\mathcal G\subseteq\R^{n\times n}$ be a subspace and $G_0\in\mathcal G^+$. The set $\{(KG,G):K\in\cS,\ G\in\mathcal G^+\}$ is convex if and only if $\mathcal G\subseteq\mathfrak M(\cS)G_0$.
\item So, among all slack structures that contain a given $G_0$ with $G_0+G_0^T\succ0$, the largest one for which $Y=KG$ gives a convex set is $\mathfrak M(\cS)G_0$. With it, the design conditions are the linear constraints $Y\in\cS G_0$, $G\in\mathfrak M(\cS)G_0$ together with
\begin{equation}\label{eq:localLMI}
\begin{bmatrix}P&AG+BY\\(AG+BY)^T&G+G^T-P\end{bmatrix}\succ0,\qquad K=YG^{-1}\in\cS .
\end{equation}
\end{enumerate}
\end{proposition}
\begin{proof}
(a) Sums and products are clear. If $T\in\mathfrak M(\cS)$ is invertible, then $\cS T\subseteq\cS$ and both sides have the same dimension. So $\cS T=\cS$, and multiplying by $T^{-1}$ gives $\cS=\cS T^{-1}$.

(b) All $G\in\mathcal G^+$ are invertible (Lemma~\ref{lem:GGT}). By Lemma~\ref{lem:fibre} with $f=0$ and $\mathcal W(G)=\cS G$, the set is convex if and only if $\cS G=\cS G_0$ for all $G\in\mathcal G^+$. If this holds, then $\cS GG_0^{-1}=\cS$, so $GG_0^{-1}\in\mathfrak M(\cS)$ for every $G\in\mathcal G^+$. If $H\in\mathcal G$, then $G_0+\varepsilon H\in\mathcal G^+$ for small $\varepsilon>0$. So $\mathcal G^+$ spans $\mathcal G$, and $\mathcal G\subseteq\mathfrak M(\cS)G_0$. Conversely, if $G=TG_0\in\mathcal G^+$ with $T\in\mathfrak M(\cS)$, then $T=GG_0^{-1}$ is invertible, and $\cS G=\cS TG_0=\cS G_0$ by (a).

(c) The first claim is (b). If $Y=K'G_0$ with $K'\in\cS$ and $G=TG_0$, then $YG^{-1}=K'T^{-1}\in\cS$ by (a).
\end{proof}

At $G_0=I$, the invertible multipliers are exactly the ones described by the basis equations of Ferrante, Dabbene and Ravazzi~\cite[Thm.~2]{FDR20}. For patterns, Furieri et al.~\cite[Thms.~1--2 and Cors.~1--2]{FZPK20} also allow a fixed right factor. Part (b) characterizes every linear slack subspace through a prescribed $G_0$ by convexity of the full image. The algebra and its translates need not coincide. See Appendix~\ref{sec:slackcompare} for the comparison.

\begin{corollary}[Local measurements]\label{cor:local}
Let controller $i$ measure $y_i=C_ix$ and act on its own inputs, $u_i=L_iC_ix$, $i=1,\dots,N$, where $L_i$ is free and $C_i$ has full row rank. Then $T\in\mathfrak M(\cS)$ if and only if there are matrices $M_i$ with $C_iT=M_iC_i$ for all $i$.
\end{corollary}
\begin{proof}
$\cS$ consists of all $K$ whose $i$-th block row has its rows in $\row C_i$. So $\cS T\subseteq\cS$ means $vT\in\row C_i$ for all $v\in\row C_i$ and all $i$.
\end{proof}

For a single controller, $G_0=I$ and a symmetric slack $T=P$, the condition $CP=MC$ is the well-known sufficient condition of Crusius and Trofino~\cite{CT99}. The structure is a sparsity pattern in suitable state coordinates only if one basis of $\R^{1\times n}$ contains a basis of every $\row C_i$. Redundant measurements can violate this, as the next example shows.

\subsection{Net tie-line flows}\label{sec:Mtie}

In a power network with $N$ areas, area $i$ measures its own states and its \emph{net tie-line flow}, the total power it exports to the other areas. What one area exports the others import, so the $N$ net flows sum to zero.

\begin{proposition}[Net flows are not a sparsity pattern]\label{prop:tie}
Let $N\ge3$ and $x=(\xi_1,\dots,\xi_N,f)$ with $\xi_i\in\R^{k_i}$ and $f\in\R^{N-1}$. Let area $i$ measure $\xi_i$ and $\tau_if$, where $\tau_1,\dots,\tau_N\in\R^{1\times(N-1)}$ satisfy $\sum_i\tau_i=0$ and any $N-1$ of them are linearly independent. Let $\cS$ be the set of gains with $u_i=K_i\xi_i+\kappa_i\tau_if$.
\begin{enumerate}[label=(\alph*)]
\item In no state coordinates is $\cS$ a sparsity pattern. Consider any sparsity pattern contained in $\cS$ that retains independent access to all own states in each area, i.e., allows all gains with every $\kappa_i=0$. It must force $\kappa_i=0$ for at least one area $i$.
\item $\mathfrak M(\cS)$ consists of the matrices
\begin{equation}\label{eq:tiealg}
T=\begin{bmatrix}D_1&&&\mu_1\tau_1\\&\ddots&&\vdots\\&&D_N&\mu_N\tau_N\\0&\cdots&0&\lambda I\end{bmatrix},\qquad D_i\in\R^{k_i\times k_i},\ \mu_i\in\R^{k_i\times1},\ \lambda\in\R .
\end{equation}
\item Let $G_0=\mathrm{diag}(I,Q_0)$ with $Q_0\succ0$. The symmetric matrices in $\mathfrak M(\cS)G_0$ are exactly $\mathrm{diag}(D_1,\dots,D_N,\lambda Q_0)$ with symmetric $D_i$. So a symmetric $P$ of this structure must be block diagonal, while the slack $G$ also has the couplings $\mu_i\tau_iQ_0$.
\end{enumerate}
\end{proposition}
The reason is a count of dimensions: the $N$ measurement spaces have dimension $k_i+1$ each and intersect only in $0$, but $\sum_i(k_i+1)=n+1$. The proof is in Appendix~\ref{sec:tieproof}.

Using all $N$ net flows as separate states makes the structure \emph{look} like a sparsity pattern, but then their sum is constant in time for every input. The sampled model has an uncontrollable eigenvalue $1$, so no LMI can certify Schur stability on this redundant state space (Remark~\ref{rem:redundant}).

\subsection{Example: load-frequency control of three areas}\label{sec:Mlfc}

Dritsas et al.~\cite[Props.~1--2]{DKVKHT22} identified the uncontrollable continuous-time mode from keeping all $N$ net flows and eliminated the last flow. We use the same reduction. The issue here is how the $N$ measurement spaces constrain the gain and its multipliers in the reduced coordinates. Bevrani, Mitani and Tsuji~\cite{BMT04} used iterative LMIs for decentralized $H_\infty$ load-frequency control. Ahmadi and Aldeen~\cite{AA17} designed overlapping PI controllers with generation-rate constraints and communication delays. Here we keep local access to each aggregate net flow and compare the resulting discrete-time certificates under a common gain.

In area $i$, the states are the frequency deviation $\omega_i$, the turbine power $p_i$, the governor position $g_i$ and the integral $z_i$ of the area control error:
\begin{gather*}
M_i\dot\omega_i=p_i-D_i\omega_i-\tau_if,\qquad T_{t,i}\,\dot p_i=g_i-p_i,\qquad T_{g,i}\,\dot g_i=u_i-g_i-\omega_i/R_i,\\
\dot z_i=\beta_i\omega_i+\tau_if,\qquad \tfrac{d}{dt}(\tau_if)=2\pi\textstyle\sum_{j\neq i}T_{ij}(\omega_i-\omega_j).
\end{gather*}
Here $f$ contains the net flows of areas 1 and 2, so $n=14$. Each area uses only its local measurements, $u_i=K_i\xi_i+\kappa_i\tau_if$. The area parameters are those of~\cite{SB10}, and the tie-line coefficients $T_{ij}$ are our choice (Appendix~\ref{sec:lfc}). The model is sampled with $h=0.1$\,s. We ask for \emph{one} gain that works in two operating conditions, in which all $T_{ij}$ are multiplied by $0.5$ or by $1.5$. In~\eqref{eq:localLMI} we use the same $(Y,G)$ and a separate $P$ for each condition, and divide $AG+BY$ by $\gamma$, so that a solution guarantees a spectral radius below $\gamma$.

\begin{table}[t]\centering\small
\begin{tabular}{@{}lcc@{}}\toprule
LMI design & best $\gamma$ found & all flows allowed?\\\midrule
block-diagonal $P$, $Y=KP$ & --- & yes\\
block-diagonal $G$, full $P$ & 0.935 & yes\\
only own states, no net flows & 0.970 & no\\
sparsity pattern, net flow of area 1 / 2 / 3 dropped & 0.820 / 0.890 / 0.855 & no\\
largest slack structure~\eqref{eq:tiealg}, full $P$ & \textbf{0.780} & yes\\\bottomrule
\end{tabular}
\caption{Three-area load-frequency control, one gain for two operating conditions, $h=0.1$\,s. The search uses a final step of $0.005$ and six choices of $Q_0$. A dash means that the solver found no certificate at $\gamma=1$. The sparsity patterns use their largest admissible slack structures.}\label{tab:Mlfc}
\end{table}

For the common block-diagonal Lyapunov matrix, the solver returned no certificate. Among the sparsity patterns in Table~\ref{tab:Mlfc} that keep all own states, the best bound found was $0.820$. The largest slack structure for the full measurement set gave $0.780$ at the best of six choices of $Q_0$ and $0.915$ at the worst. This dependence on $G_0$ motivates the next construction.

\subsection{Choosing the reference matrix}\label{sec:Mref}

A stabilizing gain supplies its own reference matrix. Consider plants $(A_s,B_s)$, $s=1,\dots,N_p$, one common gain $K\in\cS$, matrices $W_s\succ0$, and the worst-case quadratic cost
\begin{equation}\label{eq:cost}
J(K)=\max_s\ \tr\bigl(C_KP_s(K)C_K^T\bigr),\qquad P_s(K)=(A_s+B_sK)P_s(K)(A_s+B_sK)^T+W_s ,
\end{equation}
where $C_K=C+DK$, and $J(K)=\infty$ if $K$ does not stabilize all plants. For $K_0\in\cS$ with $J(K_0)<\infty$, put $G_s=P_s(K_0)$. Fix a subspace $\mathcal T\subseteq\mathfrak M(\cS)$ with $I\in\mathcal T$. Define $v_{\mathcal T}(K_0)$ as the infimum of $c$ over $T\in\mathcal T$, $Y\in\cS$, symmetric $P_s,Z_s$ and $c\in\R$, subject for each $s$ to $\tr Z_s\le c$ and
\begin{equation}\label{eq:refLMI}
\begin{bmatrix}P_s-W_s&(A_sT+B_sY)G_s\\ *&TG_s+G_sT^T-P_s\end{bmatrix}\succeq0,\qquad
\begin{bmatrix}Z_s&(CT+DY)G_s\\ *&TG_s+G_sT^T-P_s\end{bmatrix}\succeq0 .
\end{equation}
This semidefinite program uses one common pair $(T,Y)$ and a separate slack $TG_s$ for each plant. Its infimum need not be attained (Appendix~\ref{sec:refproof}). At iteration $j$, take $K_j$ as the reference gain, set $G_s=P_s(K_j)$, and choose any feasible point satisfying
\[
 c_j\le\min\{J(K_j),\,v_{\mathcal T}(K_j)+\eta_j\},\qquad K_{j+1}=Y_jT_j^{-1},
\]
where $\eta_j>0$ and $\eta_j\to0$. An exact optimizer can be used whenever one exists. A sufficiently tight certified lower bound on the infimum can be used to check the gap condition.

For a single plant, replacing $G_s$ by $I$ in~\eqref{eq:refLMI} recovers the two block expressions in Miller et al.~\cite[Lemma~2.4]{MEDS25}, with $R=T$, $L=Y$, $EE^T=W_s$ and $Q=Z_s$, based on the extended inequalities in~\cite{OGB02}. Their strict inequalities and structural restrictions differ from the conditions here. Our weak inequalities allow exact contact at $K_j$. The references vary by plant and iteration while $T,Y$ remain common. The proof verifies first-order contact and descent in these lifted variables, in the spirit of successive upper-bound minimization~\cite[Thm.~1]{RHL13}, without assuming an inner minimizer.

\begin{theorem}[Automatic reference]\label{thm:ref}\leavevmode
\begin{enumerate}[label=(\alph*)]
\item Every feasible point of~\eqref{eq:refLMI} gives a gain $K=YT^{-1}\in\cS$ with $J(K)\le c$.
\item $v_{\mathcal T}(K_0)\le J(K_0)$. The stated update is always possible and $J(K_{j+1})\le c_j\le J(K_j)$.
\item $\displaystyle\inf_{K_0\in\cS:\,J(K_0)<\infty}v_{\mathcal T}(K_0)=\inf_{K\in\cS}J(K)$.
\item $v_{\mathcal T}(K_0)=J(K_0)$ if and only if $K_0$ is stationary on $\cS$, meaning $J'(K_0;E)\ge0$ for every $E\in\cS$ (right directional derivative). Every accumulation point of the stated iteration that stabilizes all plants is stationary.
\end{enumerate}
\end{theorem}
Multiplication of the first matrix in~\eqref{eq:refLMI} by $[I\ \ -(A_s+B_sK)]$ and its transpose removes the slack and gives $P_s\succeq(A_s+B_sK)P_s(A_s+B_sK)^T+W_s$. The choice $T=I$, $Y=K_0$, $P_s=G_s$ recovers the current cost. For part~(d), a gain step of length $t$ costs only $O(t^2)$ extra in the semidefinite program. Conversely, any feasible improvement yields a descent direction by interpolation. Appendix~\ref{sec:refproof} gives the proof and a bounded variant that attains its optimum.

The theorem requires a stabilizing start. A heuristic for finding one is to replace $(A_s,B_s)$ by $(A_s,B_s)/g$ for a large $g$ and reduce $g$ until a gain stabilizes the original plants. Success is not guaranteed. The theorem concerns a finite family. To certify stability throughout a polytope by direct vertex interpolation, one may use a common reference $G_s=G$ so the off-diagonal blocks interpolate affinely. This extra restriction need not preserve the cost or stationarity guarantees.

Part~(d) holds even for $\mathcal T=\R I$. Enlarging $\mathcal T$ can only lower or preserve the infimum at a fixed reference. Different choices can lead to different later iterates, with no guaranteed ordering of the final costs.

Both qualifications in part~(d) matter. An admissible sequence can approach the stability boundary, and even exact minimizers can alternate. Appendix~\ref{sec:refproof} gives the two sequences. Corollary~\ref{cor:compact} rules out the first behaviour if $D$ has full column rank and the system matrices have full column rank on the unit circle.

\paragraph{The three-area example, with all designs tuned.} We separately tuned the decay bound $\gamma$ by alternating design and fixed-gain analysis LMIs. This is a different objective from~\eqref{eq:cost}. Over six starts the best bounds found were $0.742$ for the largest slack structure, $0.777$ for the best sparsity pattern, $0.864$ for block-diagonal multipliers and $0.883$ without net flows. One start gave only $0.811$ for the largest slack structure. At $h=0.5$\,s, tuning from a single start gave similar bounds of $0.837$ with one net flow dropped and $0.839$ with all of them.

\paragraph{Larger networks.}
\begin{table}[t]\centering\small
\begin{tabular}{@{}lcccccc@{}}\toprule
number of areas $N$ & 3 & 4 & 5 & 6 & 8 & 10\\
number of states & 14 & 19 & 24 & 29 & 39 & 49\\\midrule
$h=0.1$\,s, best drop & $4.8$ & $3.7$ & $2.5$ & $2.1$ & $1.4$ & $1.0$\\
$h=0.1$\,s, all net flows dropped & $19.3$ & $24.9$ & $21.3$ & $26.1$ & $23.3$ & $24.6$\\
$h=0.5$\,s, best drop & $0.1$ & $0.1$ & $0.0$ & $0.0$ & $0.0$ & $0.0$\\
$h=0.5$\,s, all net flows dropped & $1.8$ & $4.0$ & $3.2$ & $3.9$ & $4.6$ & $5.1$\\
\bottomrule
\end{tabular}
\caption{Estimated extra worst-case cost~\eqref{eq:cost} in percent relative to the gain found with all net flows. Each entry is a median over $20$ random networks with one gain for two operating conditions. The best drop tries all $N$ choices of the omitted net flow.}\label{tab:Mbig}
\end{table}
We generated networks with $3$ to $10$ areas, varying the area parameters by $\pm20\%$ on a ring with random extra tie lines. For sparsity patterns retaining all own states we compared all ways to omit one net flow. At $h=0.1$\,s the median extra cost for the best omission fell from about $5\%$ for three areas to about $1\%$ for ten. At $h=0.5$\,s it was at most $0.1\%$ in each column. Dropping \emph{all} net flows remained expensive at $h=0.1$\,s.

Table~\ref{tab:Mbig} uses a quasi-Newton method to obtain candidate gains. In a separate test, we compared numerical updates from~\eqref{eq:refLMI} against a quasi-Newton reference cost. At $h=0.1$\,s, over ten three-area networks, the median relative gaps after six updates were $0.4\%$ for $\mathcal T=\mathfrak M(\cS)$, $1.4\%$ for block-diagonal $T$ and $7.1\%$ for $\mathcal T=\R I$. On the two five-area networks tested at the same sampling time, the first variant still had a median gap of $4.5\%$ after twelve updates. Appendix~\ref{sec:refnum} gives the details.

\section{What no substitution can do}\label{sec:Mtopo}

\subsection{The standard steps}

A \emph{problem} is a continuous map $F:V\to\Sym^m$ on an open set $V\subseteq\R^n$; its \emph{solution set} is $\Sol(F)=\{x\in V:F(x)\succ0\}$, an open set. It is an \emph{LMI} if $V=\R^n$ and $F$ is affine. We allow four operations and their reverses.
\begin{enumerate}
\item[(C)] \textbf{Congruence.} Replace $F$ by $T^TFT$, with $T(x)$ continuous in $x$ and invertible.
\item[(S)] \textbf{Schur complement.} Replace $\left[\begin{smallmatrix}Q&S\\S^T&R\end{smallmatrix}\right]\succ0$ by $R\succ0$ and $Q-SR^{-1}S^T\succ0$, evaluating the inverse only on the open subdomain $R\succ0$.
\item[(V)] \textbf{Change of variables.} Replace the problem by any problem with solution set $\phi(\Sol(F))$, where $\phi$ is a homeomorphism of $\Sol(F)$ onto an open set in a Euclidean space. The map need only be defined on the solution set. In particular the identity can change the defining function or restrict its domain to the solution set.
\item[(E)] \textbf{Slack variables.} Replace $F(x)$ by $G(x,w)$ with new variables $w\in\R^k$, where $G$ is continuous on an open domain with convex fibres in $w$, $G(x,w)$ is affine in $w$ for each $x$, and $x\in\Sol(F)$ if and only if $G(x,w)\succ0$ for some $w$.
\end{enumerate}
Operation (E) covers Lyapunov matrices and multipliers whenever the stated domain, affinity and equivalence conditions hold. A problem is \emph{reachable from an LMI} if a finite sequence of these operations and their reverses connects it to a strict LMI. We call a sequence \emph{semialgebraic} if the maps $\phi$ in (V) and the lifted maps $G$ in (E), including their domains, are semialgebraic in the indicated forward directions. Operations (C) and (S) leave the solution set unchanged. For state feedback, (E) adds $P$, (V) uses $(K,P)\mapsto(KP,P)$, and (S) gives~\eqref{eq:sflmi}. Two problems with the same open solution set are equivalent by the identity in (V) (Remark~\ref{rem:noinfo}).

\subsection{The criterion}

Two sets $M,N$ are \emph{homotopy equivalent}, $M\simeq N$, if there are continuous maps $M\to N$ and $N\to M$ whose two compositions can be continuously deformed into the identity maps. $M$ is \emph{contractible} if it is homotopy equivalent to a point. Convex nonempty sets are contractible, and contractible sets are path connected. An annulus is not contractible. A nonempty open subset of the plane is contractible exactly when it has one piece and no holes. Appendix~\ref{sec:background} gives the background.

\begin{lemma}[Projection along convex fibres]\label{lem:proj}
Let $M\subseteq\R^n$ and let $\tilde M\subseteq M\times\R^k$ be open in $\R^{n+k}$ with nonempty convex fibres $\tilde M_x=\{w:(x,w)\in\tilde M\}$, $x\in M$. Then the projection $\tilde M\to M$ is a homotopy equivalence.
\end{lemma}
The idea is that a good $w$ for one $x$ is also good for nearby $x$, and that averages of good $w$ are good. This gives a continuous choice $x\mapsto s(x)$, and each fibre can be shrunk to the point $s(x)$ (proof in Appendix~\ref{sec:topo}).

\begin{theorem}[Invariance]\label{thm:inv}
If two problems are related by a finite sequence of operations (C), (S), (V), (E) and their reverses, their solution sets are homotopy equivalent. In particular, if a problem is reachable from an LMI, its solution set is empty or contractible.
\end{theorem}
\begin{proof}
(C) and (S) do not change the solution set (Lemmas~\ref{lem:cong} and~\ref{lem:schur}), and (V) replaces it by a homeomorphic set. For (E), $\Sol(G)$ is open, and its fibre over $x\in\Sol(F)$ is nonempty, and convex because $G(x,\cdot)$ is affine. So $\Sol(G)\simeq\Sol(F)$ by Lemma~\ref{lem:proj}. The solution set of an LMI is convex, hence empty or contractible (Lemma~\ref{lem:topo}).
\end{proof}

Thus several components or a noncontractible loop can rule out such a reformulation. Convexity of the feasible slack fibres suffices for the proof. Affinity is one way to guarantee it on convex domain fibres. Dropping convexity can invalidate the conclusion (Example~\ref{ex:nonaffine}). This argument does not cover arbitrary continuous surjections from convex sets. We next give a converse for open semialgebraic solution sets.

\begin{theorem}[Completeness]\label{thm:nash}
Let $M\subseteq\R^n$ be a contractible open semialgebraic set, $k\ge1$ and $n+k\ge6$. Then there is a bijection $M\times\R^k\to\R^{n+k}$ that is semialgebraic and real-analytic with real-analytic inverse (a Nash diffeomorphism). Consequently a problem with solution set $M$ is reachable by semialgebraic steps using $k$ free slack variables. The empty solution set is represented directly by $-1>0$.
\end{theorem}

One proof applies the product theorem of Stallings~\cite[Corollary~5.3]{Sta62} and the Nash classification of Shiota~\cite[Corollary~3]{Shi83}. The proof in the appendix and Remark~\ref{rem:sources} give details, including a compactification argument. If $M$ is star-shaped with a continuous radial function, the explicit map $x\mapsto x/(1-|x|/\rho(x/|x|))$ onto $\R^n$, where $\rho(u)$ is the radius of $M$ in the direction $u$, is enough and no slack is needed (Proposition~\ref{prop:star}). This covers the set of all Schur matrices.

\begin{corollary}[Exact criterion for semialgebraic steps]\label{cor:semialg}
A problem is reachable from an LMI by a semialgebraic sequence of operations if and only if its solution set is semialgebraic and is empty or contractible.
\end{corollary}
\begin{proof}
In either direction, (C) and (S) keep the set unchanged. For (V) use the graph of the semialgebraic homeomorphism or its inverse. For (E) the lifted set is semialgebraic by assumption on $G$ and its domain, and so is its projection (Fact~\ref{fact:quant}). Theorem~\ref{thm:inv} now gives necessity. Conversely, apply the identity in (V) to obtain the constant $1$ on the open semialgebraic solution set $M$, even if the original defining function is not semialgebraic. For nonempty contractible $M$, use (E) to add free variables and apply Theorem~\ref{thm:nash} and (V) to obtain $1>0$ on the whole space. For empty $M$ use (V) directly with target $-1>0$.
\end{proof}

The proof assumes access to the feasible set itself. A single rational change after adding free variables may fail (Remark~\ref{rem:rational}), whereas flexible slack domains allow an alternative construction (Proposition~\ref{prop:rationaltube}). When a reformulation yields a product of a nonempty LMI set and a symmetry group $G$, the original solution set is homotopy equivalent to $G$ (Corollary~\ref{cor:sym}).

\section{Consequences for design problems}\label{sec:Mconseq}

\subsection{One plant}

\begin{theorem}[Static output feedback]\label{thm:sof}
Consider the closed-loop matrix $A+BKC$ with $A\in\R^{n\times n}$, $B\in\R^{n\times m}$, $C\in\R^{p\times n}$.
\begin{enumerate}[label=(\alph*)]
\item If $n\le2$, the set of stabilizing $K$ is empty or contractible, for every $(A,B,C)$.
\item For $n=3$, $m=p=1$, and
\[
A=\begin{bmatrix}0&1&0\\0&0&1\\0&-\tfrac{48}{25}&0\end{bmatrix},\qquad
B=\begin{bmatrix}0\\0\\1\end{bmatrix},\qquad
C=-\begin{bmatrix}\tfrac{64}{125}&0&\tfrac{12}{5}\end{bmatrix},
\]
the stabilizing gains form two separate intervals, $\tfrac{25\sqrt{1357}}{944}<|k|<\tfrac{365}{364}$. So this problem is not reachable from an LMI. Such a counterexample exists for every $n\ge3$, by adding stable modes that the input does not affect.
\end{enumerate}
\end{theorem}

Part (b) follows from the third-order stability test applied to $p_k(z)=z^3+\tfrac{12}5kz^2+\tfrac{48}{25}z+\tfrac{64}{125}k$; for example, $p_{\pm1}(z)=(z\pm\tfrac45)^3$ is stable while $p_0$ is not. So no method built from the standard steps can turn every instance of static output feedback into an LMI \emph{while keeping all stabilizing gains}, as soon as $n\ge3$.

The cubic is the slice $n=3$, $\alpha=48/25$, $(k_1,k_2)=(12k/5,64k/125)$ of the family $z^n+k_1z^{n-1}+\alpha z^{n-2}+k_2$ studied by Gryazina and Polyak~\cite[Example~7]{GP05}. The intervals above concern that particular line. In the other direction, Theorem~\ref{thm:uniformsof} gives a single data-preserving reformulation for $n=2$.

\begin{proposition}[Two pieces for diagonal feedback]\label{prop:decentral}
Let $B=I_2$, $K=\mathrm{diag}(k_1,k_2)$, and let $A=(a_{ij})\in\R^{2\times2}$ with $a_{12}a_{21}\le-1$. Then the set of stabilizing $(k_1,k_2)$ has exactly two connected components, each homeomorphic to an open triangle. Hence decentralized state feedback is not reachable from an LMI.
\end{proposition}

By Theorem~\ref{thm:module}, diagonal $K$ with diagonal $P$ gives an LMI. A continuous recovery from a nonempty convex set can meet at most one component of the stabilizing gains. Here the diagonal LMI is always infeasible, as shown in Remark~\ref{rem:diagP}.

\paragraph{Triangular gains and local measurements.}
For upper triangular $K$ and $B=I$ the full stabilizing set is contractible for \emph{every} $A$ (Proposition~\ref{prop:triangle}). The proof successively removes upper entries in scaled coordinates, removes the diagonal, and ends at the strictly lower part of $A$. This gives instance-wise reachability by Corollary~\ref{cor:semialg}. Exactness of a particular triangular slack LMI does not follow.

Even an input permutation can change the answer. Take $A=\mathrm{diag}(2,0)$ and let $B$ swap the two inputs. Then
\[
 K=\begin{bmatrix}x&y\\0&z\end{bmatrix},\qquad
 X=A+BK=\begin{bmatrix}2&z\\x&y\end{bmatrix},\qquad
 \det(2I-X)=-xz .
\]
For real Schur $X$ the determinant is positive, since real roots give positive factors and a conjugate pair gives a squared modulus. Both $(1,-2,-4)$ and $(-1,-2,4)$ give $X^2=0$, so the sign of $x$ separates two nonempty relatively open sets. The slice $y=-2$, $z=-4x$ is similar to the family in~\cite[Prop.~4.10]{BMM19b}. Appendix~\ref{sec:structured} gives the similarity. The sign test proves separation in the full three-parameter space.

For the measurements of Proposition~\ref{prop:tie}, Example~\ref{ex:netcounter} embeds both diagonal components with the net-flow gains free. This is an obstruction for unrestricted plant matrices. It leaves open the problem restricted to the power-system dynamics in Section~\ref{sec:Mlfc}.

\begin{figure}[t]\centering
\includegraphics[width=\textwidth]{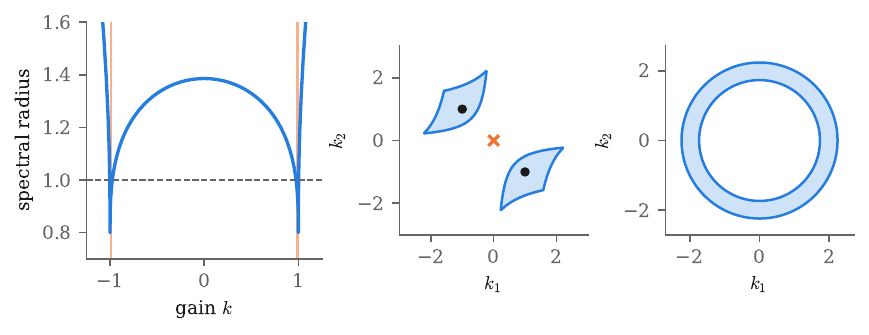}
\caption{Three solution sets that are not contractible. Left: Theorem~\ref{thm:sof}(b), the spectral radius of $A+kBC$ is below one only on two short intervals near $k=\pm1$. Middle: Proposition~\ref{prop:decentral} with $A=\left[\begin{smallmatrix}0&3/2\\-1&0\end{smallmatrix}\right]$; both marked gains stabilize, their midpoint does not. Right: the ring~\eqref{eq:annulusset}.}\label{fig:shapes}
\end{figure}

\emph{Connectedness is not enough.} Let $B=I_2$, $K=\left[\begin{smallmatrix}k_1&k_2\\k_2&-k_1\end{smallmatrix}\right]$ and $A=\left[\begin{smallmatrix}0&-2\\2&0\end{smallmatrix}\right]$. Then $\tr(A+K)=0$ and $\det(A+K)=4-k_1^2-k_2^2$, so by~\eqref{eq:2x2} the stabilizing gains form the annulus
\begin{equation}\label{eq:annulusset}
3<k_1^2+k_2^2<5 .
\end{equation}
It is connected, but it is not contractible, so this structured problem is not reachable (Example~\ref{ex:annulus}).

\emph{Dynamic output feedback} has a well-known LMI solution, although its stabilizing controllers without feedthrough ($D_K=0$) can form two pieces, for example with first-order controllers for $x_{t+1}=2x_t+u_t$, $y_t=x_t$ (Example~\ref{ex:dof}). The product description with the coordinate group $GL_n$ concerns controller--Lyapunov pairs whose Lyapunov cross block $N$ is invertible. It need not hold for all pairs or for controllers alone.

\subsection{Uncertain and switched plants}

Let $(A_i,B_i)$, $i=1,\dots,N$, be the vertices of a polytope of plants, or the modes of a switched system.

\begin{proposition}[Quadratic design]\label{prop:quad}
Each of the following sets of gains is reachable from an LMI by a semialgebraic sequence, with well-known LMIs. In particular, each is empty or contractible.
\begin{enumerate}[label=(\alph*)]
\item The gains $K$ for which one $P\succ0$ satisfies $P-(A_i+B_iK)P(A_i+B_iK)^T\succ0$ for all $i$; also with mode-dependent gains $K_i$.
\item The mode-dependent gains for which there are $S_i\succ0$ with $S_j-X_iS_iX_i^T\succ0$ for all $i,j$, where $X_i=A_i+B_iK_i$~\cite{DRI02}.
\item The gains $K$ for which one $P\succ0$ satisfies $P-X_\Theta PX_\Theta^T\succ0$ for all real full blocks $\Theta$ of compatible size with $\|\Theta\|_2\le1$, where $X_\Theta=A+BK+E\Theta(F_1+F_2K)$.
\end{enumerate}
\end{proposition}

These are the gains that admit a Lyapunov function \emph{of the chosen type}. The set of \emph{all} robustly stabilizing gains behaves differently, already for $n=2$, two vertices and $B=I$.

\begin{theorem}[A hole in the set of robust gains]\label{thm:ring}
Let $J=\left[\begin{smallmatrix}0&-1\\1&0\end{smallmatrix}\right]$, $1\le s<\sqrt2$, and consider $x_{t+1}=\theta sJx_t+u_t$ with an unknown constant $\theta\in[-1,1]$. Let $\mathcal K$ be the set of $K\in\R^{2\times2}$ such that $K+\theta sJ$ is Schur for every $\theta\in[-1,1]$.
\begin{enumerate}[label=(\alph*)]
\item $\mathcal K$ is nonempty, path connected and homotopy equivalent to the circle $S^1$. Hence no reformulation of the stated kind preserves all robustly stabilizing gains for this plant family.
\item No $K\in\mathcal K$ is quadratically stabilizing: the LMI for Proposition~\ref{prop:quad}(a) is infeasible for this polytope.
\end{enumerate}
\end{theorem}
\begin{proof}
Write $K=\left[\begin{smallmatrix}a+p&q-b\\q+b&a-p\end{smallmatrix}\right]$ and $r^2=p^2+q^2$. Then $\tr(K+\theta sJ)=2a$ and $\det(K+\theta sJ)=a^2+(b+\theta s)^2-r^2$. By~\eqref{eq:2x2}, this determinant must lie strictly between $2|a|-1$ and $1$ for every $\theta$. Maximizing and minimizing $(b+\theta s)^2$ on the interval gives the exact conditions
\begin{equation}\label{eq:ringbound}
L:=a^2+(|b|+s)^2-1<r^2<U+\max\{|b|-s,0\}^2,\qquad U:=(1-|a|)^2.
\end{equation}
If $|b|>s$, comparing the bounds gives $4|b|s<2-2|a|\le2$, impossible for $s\ge1$. Thus $L<r^2<U$, and $L\ge0$. The admissible base points form
\[
D=\{(a,b):2|a|+(s+|b|)^2<2\}.
\]
Indeed, this is exactly $L<U$, and it implies $|b|<s$. The set $D$ is open, convex and contains $(0,0)$ when $s<\sqrt2$.

(a) The map
\[
K\longmapsto\left((a,b),\,\frac{r^2-L}{U-L},\,\frac{(p,q)}{r}\right)
\]
is a homeomorphism onto $D\times(0,1)\times S^1$. Its inverse uses $(p,q)=\sqrt{L+t(U-L)}\,u$ for $t\in(0,1)$ and $u\in S^1$. The first two factors contract to a point. The claim follows from noncontractibility of $S^1$ and Theorem~\ref{thm:inv}.

(b) A common $P\succ0$ at both endpoints would imply $\|P^{-1/2}(K\pm sJ)P^{1/2}\|_2<1$ for each sign. Taking half their difference and using the triangle inequality yields
\[
s=\rho(sJ)\le\|P^{-1/2}sJP^{1/2}\|_2<1,
\] a contradiction.
\end{proof}

For the two endpoints $\theta=\pm1$ alone, the simultaneous stabilizers form a noncontractible set for every $s\ge1$. For the full segment $\mathcal K$ is empty when $s\ge\sqrt2$ (Remark~\ref{rem:ringsharp}).

For switched systems with arbitrary switching, uniform exponential stability means that the joint spectral radius $\mathrm{JSR}(X_1,\dots,X_N)$ is below one. If every mode is fully actuated ($B_i=I$) and gains $K_i$ can be chosen independently, the stabilizing gain tuples are a translate of $\mathcal M=\{\mathbf X:\mathrm{JSR}(\mathbf X)<1\}$.

\begin{proposition}[Switching: right shape, wrong algebra]\label{prop:jsrshape}
(a) $\mathcal M$ is open and contractible, and $\mathbf X\mapsto\mathbf X/(1-\mathrm{JSR}(\mathbf X))$ is a homeomorphism from $\mathcal M$ onto $(\R^{n\times n})^N$. (b) If $n,N\ge2$, $\mathcal M$ is not reachable from an LMI by a semialgebraic sequence of operations. (c) The set of $\mathbf X$ whose convex hull contains only Schur matrices is reachable by a semialgebraic sequence.
\end{proposition}

Part (b) holds because $\mathcal M$ is not semialgebraic, by a theorem of Kozyakin~\cite{Koz90,Koz13} (see also~\cite{LeeDec}). So the word ``semialgebraic'' in Corollary~\ref{cor:semialg} cannot be dropped (Appendix~\ref{sec:switch}).

\subsection{One formula for all plants}

In practice, a reformulation is one formula for all plant data $d$ in an open semialgebraic parameter space. Let $E=\{(d,x):x\in\Sol(d)\}$ and $D_\feas=\{d:\Sol(d)\neq\emptyset\}$. A \emph{uniform semialgebraic reformulation} adds slack variables with convex fibres to $E$ and maps the result, by a semialgebraic homeomorphism that keeps $d$ fixed, onto $\{(d,y):F(d,y)\succ0\}$ with $F$ polynomial in $d$ and affine in $y$ (Appendix~\ref{sec:uniform}).

\begin{theorem}[Necessary conditions for uniformity]\label{thm:uniform}
If a uniform semialgebraic reformulation exists, then
\begin{enumerate}[label=(\arabic*)]
\item Each $\Sol(d)$ is empty or contractible.
\item The sets $E$ and $D_\feas$ are open and semialgebraic, and there is a continuous semialgebraic map $\sigma:D_\feas\to\R^n$ with $\sigma(d)\in\Sol(d)$ for every feasible $d$.
\item The projection $E\to D_\feas$ is a homotopy equivalence.
\end{enumerate}
\end{theorem}

The regularized analytic centre gives one such selection. For a jointly open semialgebraic family, contractibility of every nonempty fibre already implies the selection and homotopy conclusions (Proposition~\ref{prop:selection}). The stronger requirement in Definition~\ref{def:uniform} is a single homeomorphism onto an LMI family.

\begin{theorem}[A uniform formula for second-order static output feedback]\label{thm:uniformsof}
Fix $m,p\ge1$. For all real data $d=(A,B,C)$ with two states, $m$ inputs and $p$ outputs, the stabilizing gains $K$ for $A+BKC$ admit a uniform semialgebraic reformulation. It uses $mp+1$ slack variables and a diagonal strict LMI of size three.
\end{theorem}

\paragraph{Construction.}
For an auxiliary gain $L$ write $a=\tr(A+BLC)$, $b=\det A+\tr(\adj(A)BLC)$ and $e=\det(BB^T)\det(C^TC)$. The LMI has diagonal
\[
 (1-b,\,1-a+b,\,1+a+b)+et(1,1,1).
\]
The variables are $L,t$ and an unrestricted $m\times p$ matrix. If $e=0$, the omitted term $\det(BLC)$ vanishes, so the first two variables already describe exactly the stabilizing $L$ with $t$ free. If $e>0$, every $L$ is allowed for some $t$ and every closed loop is realizable. To keep \emph{all} gains, we add a feasible $(L,t)$ to $K$ and use two radial maps to encode $K$ in the free matrix. The first is locally the identity at every feasible rank drop. Appendix~\ref{sec:sofproof} constructs both maps and their joint continuous inverse.

\section{Classification and open problems}\label{sec:Mclass}

\begin{table}[t]\centering\small
\begin{tabular}{@{}>{\raggedright\arraybackslash}p{6.3cm}>{\raggedright\arraybackslash}p{6.2cm}>{\raggedright\arraybackslash}p{3.1cm}@{}}\toprule
Problem & Formulation and scope & Source\\\midrule
State feedback & reachable, uniform rational & \eqref{eq:sflmi}\\
Actuator-direction constraints & reachable via $Y=KP$ & Cor.~\ref{cor:free}\\
Sparse feedback with entrywise nonnegative closed loop & exact with diagonal $P$ and weak linear inequalities, outside Section~\ref{sec:Mtopo} & \cite{Ran15}, Table~\ref{tab:module}\\
Static output feedback, $n\le2$ & uniform semialgebraic, rational by rank case & Cor.~\ref{cor:sof2}, Thm.~\ref{thm:uniformsof}\\
Static output feedback, $n\ge3$ & not reachable & Thm.~\ref{thm:sof}\\
General structured state feedback & not reachable & \eqref{eq:annulusset}\\
Decentralized (diagonal) state feedback & not reachable & \cite{FL20}, Prop.~\ref{prop:decentral}\\
Triangular state feedback, $B=I$ & reachable for each $A$ & Prop.~\ref{prop:triangle}\\
Triangular feedback, general $B$ & not reachable, even for a permutation & Sec.~\ref{sec:Mconseq}, App.~\ref{sec:structured}\\
Net-flow measurements, general plant & not reachable. The physical model is a separate question & Ex.~\ref{ex:netcounter}\\
Full-order dynamic output feedback, $D_K=0$ & controllers need not be reachable. Pairs with $\det N\ne0$ admit an LMI modulo $GL_n$ & Ex.~\ref{ex:dof}, Cor.~\ref{cor:sym}\\
\ldots with a proper linear restriction on $A_K$ & no convex normalized image for all plants via~\eqref{eq:sgc} & Thm.~\ref{thm:dofmodule}\\
Quadratic stabilization: polytopic, one full norm-bounded block, switched & reachable, uniform rational & Prop.~\ref{prop:quad}\\
Robust state feedback for a polytope & not reachable & Thm.~\ref{thm:ring}\\
Arbitrary switching, $B_i=I$, independent gains, $n,N\ge2$ & not reachable by semialgebraic steps & Prop.~\ref{prop:jsrshape}\\\bottomrule
\end{tabular}
\caption{Classification of standard design problems. The positive-system row permits a weak entrywise inequality, as detailed in Table~\ref{tab:module}. ``Not reachable'' means that some instances of the class are not reachable, so no sequence of standard steps works for the whole class.}\label{tab:Mclass}
\end{table}

Table~\ref{tab:Mclass} summarizes the results. For structured gains, first compute $\mathfrak M(\cS)$ (Proposition~\ref{prop:largest}) and fix an admissible reference matrix. This gives a sufficient LMI. If its certificates are too restrictive, study the topology of the full solution set. Disconnectedness or a noncontractible loop rules out the equivalences of Section~\ref{sec:Mtopo}. One can still seek certificates for subsets, use separate formulations for different components or address feasibility alone~\cite{LeeDec}.

Appendix~\ref{sec:class} lists the remaining questions. These include rationality with product slack domains, uniformity for general families, global optimality of reference updates and the effect of restricting Lyapunov blocks. The fixed-plant test in Proposition~\ref{prop:fixed} assumes the full normalization domain.

Exact and random checks of the main claims, with scripts, are listed in Appendix~\ref{sec:numerics}.

\section*{Use of AI Tools}\phantomsection\addcontentsline{toc}{section}{Use of AI Tools}
The author developed the core ideas, proposed the algorithm, articulated the motivation, and formulated the research questions. The author contributed substantially at every stage and used Claude (Anthropic) and GPT (OpenAI) extensively, but not exclusively, for proofs, writing, and simulations. The author takes full responsibility for the paper.

{\footnotesize\fontsize{8.7}{9.9}\selectfont
}

\clearpage
\appendix

\section{Related work and status of results}\label{sec:related}

\paragraph{Structured design.}
Furieri et al.~\cite{FZPK20} give the inverse-recovery criterion for binary sparsity and construct a maximal denominator pattern. For general spaces, the structure set of Ferrante, Dabbene and Ravazzi~\cite{FDR20} already gives the admissible invertible multipliers at the identity. Appendix~\ref{sec:slackcompare} relates these results to convexity of all pairs for an arbitrary reference. Distributed designs with structured Lyapunov matrices~\cite{FWS24,WFS24} and the rank-constrained method of Kim and Moon~\cite{KM06} make different choices of decision variables. In dynamic output feedback we use the transformation of Scherer, Gahinet and Chilali~\cite{SGC97}. Adamek et al.~\cite[Sec.~IV.B]{ASD24} discuss the difficulty of preserving fixed realization blocks in FIR synthesis. Propositions~\ref{prop:coupled} and~\ref{prop:fixed} classify linear realization spaces for the specified normalization, with and without quantification over the plant. Neither classification removes the coordinate restriction illustrated in Example~\ref{ex:normalization}.

\paragraph{Topology of gains.}
Ackermann~\cite[Example~3]{Ack80} gave a third-order discrete-time plant with two disconnected stabilizing output-feedback regions and discussed disconnected intersections for several plants~\cite[Sec.~IV-E]{Ack80}. Bu, Mesbahi and Mesbahi~\cite{BMM19a,BMM19b} studied the topology of stabilizing gains. Their scalar input-output bound of $\lceil n/2\rceil$ components covers the single-interval phenomenon in order two under their hypotheses. Their structured example with $2^{n/2}$ components uses a product of two-state blocks. The scalar slice in Theorem~\ref{thm:sof}(b) falls within the polynomial family of~\cite[Example~7]{GP05}. For continuous-time decentralized feedback, Feng and Lavaei~\cite{FL19,FL20} obtained exponentially many components and used disconnectedness to rule out smooth convexifications. Here Proposition~\ref{prop:decentral} provides explicit discrete-time component charts. The triangular result in Appendix~\ref{sec:structured} treats the entire gain pattern. Rosinov\'a, Vesel\'y and Ku\v{c}era~\cite[Thm.~1]{RVK03} give a criterion for existence of a discrete-time static output feedback. Theorem~\ref{thm:uniformsof} requires a joint inverse that also retains all directions invisible in the closed loop.

\paragraph{Robust and dynamic problems.}
Y{\i}lmaz~\cite{Yil25} studies the Schur stability of a prescribed matrix segment. Mason and Shorten~\cite{MS04} study common quadratic Lyapunov functions for discrete-time pairs. In Theorem~\ref{thm:ring} both endpoints $K\pm sJ$ vary with one unknown gain. We determine the homotopy type of the set of \emph{all} such gains and exclude a common quadratic certificate throughout it. Related work concerns single-plant $H_\infty$ sublevel sets~\cite{HZ22}, passivating gains~\cite{GJH26}, and simultaneous design in domain randomization~\cite{FLMP25}. Tang, Zheng and Li~\cite{TZL21} describe the possible components of continuous-time full-order strictly proper dynamic stabilizers and their relation to similarity transformations. Our product with $GL_n$ in Corollary~\ref{cor:sym} concerns controller--certificate pairs with an invertible cross block.

\paragraph{What an equivalence preserves.}
Lossless convexification for duality can use a surjective substitution~\cite[Def.~4]{Lee24}. For example, the map $x\mapsto-x^2$ in~\cite[Example~1]{Lee24} identifies two feasible components. Extended convex lifting~\cite{ZPT24} can also retain a disconnected auxiliary factor. Here the four operations preserve homotopy type. Stable equivalence in realization spaces already combines rational equivalences with projections~\cite[Def.~3]{RGZ95}. In particular, Boege~\cite[Sec.~5.3, Lemmas~5.12--5.13]{Boege22} uses local sections, a partition of unity and interpolation for convex fibres. We use that argument for open graphs. The converse exploits the freedom to choose the lifted domain and gives no complexity bound.

\paragraph{Scope of the claims.}
The state-feedback and quadratic LMIs, the mechanisms behind disconnectedness and the nonsemialgebraicity result for switching~\cite{Koz90,Koz13} are prior results. Theorem~\ref{thm:nash} follows from~\cite{Sta62,Shi83}. We give a second proof using~\cite{Cos,Dem09}. We did not locate the same fixed-plant classification, rank-uniform all-gain construction or homotopy calculation for the robust segment in the works examined. The literature search cannot establish priority. The complexity results~\cite{Lof26,ACNT26,Liu26} serve as motivation only.

\section{Background on matrices and stability}\label{sec:prelim}

\subsection{Matrices}

$\Sym^m$ is the space of real symmetric $m\times m$ matrices. $M\succ0$ ($M\succeq0$) means $M$ is positive definite (semidefinite). $M^+$ is the Moore--Penrose pseudoinverse. For a set $U$ of matrices and a matrix $P$, $UP=\{XP:X\in U\}$.

\begin{lemma}[Congruence]\label{lem:cong}
If $T$ is invertible, then $M\succ0$ if and only if $T^TMT\succ0$, and $M\succeq0$ if and only if $T^TMT\succeq0$.
\end{lemma}
\begin{proof}
For $v\neq0$, $v^TT^TMTv=(Tv)^TM(Tv)$, and $Tv\neq0$ because $T$ is invertible. Every nonzero vector $u$ is of the form $Tv$ with $v=T^{-1}u\neq0$. So $u^TMu>0$ for all $u\neq0$ if and only if $v^TT^TMTv>0$ for all $v\neq0$, and the same holds with $\ge$.
\end{proof}

\begin{lemma}[Schur complement]\label{lem:schur}
Let $M=\left[\begin{smallmatrix}Q&S\\S^T&R\end{smallmatrix}\right]$ with $R\succ0$. Then $M\succ0$ if and only if $Q-SR^{-1}S^T\succ0$, and $M\succeq0$ if and only if $Q-SR^{-1}S^T\succeq0$. Moreover $M\succ0$ already implies $R\succ0$. The same holds with the roles of the two diagonal blocks exchanged.
\end{lemma}
\begin{proof}
With $T=\left[\begin{smallmatrix}I&0\\-R^{-1}S^T&I\end{smallmatrix}\right]$ (invertible), a direct computation gives
$T^TMT=\left[\begin{smallmatrix}Q-SR^{-1}S^T&0\\0&R\end{smallmatrix}\right]$. A block-diagonal matrix is positive definite (semidefinite) exactly when both blocks are. Apply Lemma~\ref{lem:cong}. If $M\succ0$, then for $v\ne0$, $(0,v)^TM(0,v)=v^TRv>0$, so $R\succ0$. Exchanging the two blocks is a congruence with a permutation matrix (Lemma~\ref{lem:cong}).
\end{proof}

The matrix square root $M\mapsto M^{1/2}$ is continuous on positive definite matrices; we use this once (Remark~\ref{rem:noinfo}).

\begin{lemma}\label{lem:GGT}
If $G\in\R^{n\times n}$ and $G+G^T\succ0$, then $G$ is invertible.
\end{lemma}
\begin{proof}
If $Gx=0$, then $x^T(G+G^T)x=2x^TGx=0$, so $x=0$.
\end{proof}

\begin{lemma}[Matrix determinant lemma]\label{lem:det}
For $M\in\R^{n\times n}$, a column $b$ and a row $v$, $\det(M-bv)=\det M-v\,\adj(M)\,b$.
\end{lemma}
\begin{proof}
Let $M$ be invertible. Then $\det(M-bv)=\det M\cdot\det(I-M^{-1}bv)$. The matrix $M^{-1}bv$ has rank at most one, so its eigenvalues are $0$ ($n-1$ times) and its trace $vM^{-1}b$. Hence $\det(I-M^{-1}bv)=1-vM^{-1}b$, and $\det M\cdot M^{-1}=\adj(M)$. Both sides of the claim are polynomials in the entries of $M$, and they agree for all invertible $M$, which are dense. So they agree for all $M$.
\end{proof}

\begin{lemma}[Concavity]\label{lem:logdet}
The function $\log\det$ is concave on the positive definite matrices.
\end{lemma}
\begin{proof}
Let $A\succ0$ and let $B$ be symmetric. Let $\lambda_i$ be the eigenvalues of $A^{-1/2}BA^{-1/2}$. As long as $A+tB\succ0$, $\log\det(A+tB)=\log\det A+\sum_i\log(1+t\lambda_i)$, which is a concave function of $t$. So $\log\det$ is concave on every line segment.
\end{proof}

\subsection{Schur stability}

A square matrix $X$ is \emph{Schur} if all eigenvalues satisfy $|\lambda|<1$. Since $X$ and $X^T$ have the same eigenvalues, $X$ is Schur exactly when $X^T$ is.

\begin{lemma}[Lyapunov]\label{fact:lyap}
$X$ is Schur if and only if there is $P\succ0$ with $P-X^TPX\succ0$, and if and only if there is $P\succ0$ with $P-XPX^T\succ0$.
\end{lemma}
\begin{proof}
Let $P\succ0$ and $P-X^TPX\succ0$, and let $Xv=\lambda v$ with a complex vector $v\neq0$. For a real positive definite matrix $M$, $v^*Mv>0$. So $0<v^*(P-X^TPX)v=(1-|\lambda|^2)\,v^*Pv$, and $|\lambda|<1$. Conversely, if $X$ is Schur, then $\|X^k\|\le c\,\eta^k$ for some $c$ and some $\eta<1$ (from the Jordan form). So $P=\sum_{k\ge0}(X^T)^kX^k$ converges, $P\succeq I$, and $P-X^TPX=I\succ0$. The second statement is the first one for $X^T$, which has the same eigenvalues as $X$.
\end{proof}

\begin{lemma}[Lyapunov equation]\label{lem:lyapeq}
Let $X$ be Schur and $W$ symmetric. Then $P=XPX^T+W$ has exactly one solution, $P=\sum_{k\ge0}X^kW(X^T)^k$. It is a rational function of the entries of $X$ and $W$. If a symmetric $Q$ satisfies $Q\succeq XQX^T+W$, then $Q\succeq P$.
\end{lemma}
\begin{proof}
As in the proof of Lemma~\ref{fact:lyap}, the series converges, and it solves the equation. Let $Q\succeq XQX^T+W$ and $D=Q-P$. Then $D\succeq XDX^T$, and by repetition $D\succeq X^kD(X^T)^k\to0$. So $Q\succeq P$. For uniqueness let $Q$ be any other solution, allowing nonsymmetric $Q$. Then $D=Q-P=XDX^T$, so $D=X^kD(X^T)^k\to0$ and $Q=P$. So the linear system for $P$ has a unique solution, and Cramer's rule shows that it is rational.
\end{proof}

The equivalences~\eqref{eq:lyapforms} follow from Lemma~\ref{lem:schur}: for the first, use $XPX^T=(XP)P^{-1}(XP)^T$; for the second, $X^TPX=(PX)^TP^{-1}(PX)$.

\begin{lemma}[Second-order test]\label{lem:2x2}
A real $2\times2$ matrix $X$ is Schur if and only if
\[
1-\det X>0,\qquad 1-\tr X+\det X>0,\qquad 1+\tr X+\det X>0 .
\]
\end{lemma}
\begin{proof}
Let $t=\tr X$, $d=\det X$. The eigenvalues are the roots of $p(z)=z^2-tz+d$. The three conditions say $d<1$, $p(1)>0$ and $p(-1)>0$.

($\Rightarrow$) If the roots are complex, $\lambda,\bar\lambda$, then $d=|\lambda|^2<1$, and $p(\pm1)=|{\pm1}-\lambda|^2>0$. If the roots are real, $\lambda_1,\lambda_2\in(-1,1)$, then $d=\lambda_1\lambda_2<1$ and $p(\pm1)=(\pm1-\lambda_1)(\pm1-\lambda_2)>0$, since both factors have the same sign.

($\Leftarrow$) If the roots are complex, $|\lambda|^2=d<1$. If they are real with $\lambda_1\le\lambda_2$, then $p(z)=(z-\lambda_1)(z-\lambda_2)$ is positive exactly outside the closed interval $[\lambda_1,\lambda_2]$. So $p(\pm1)>0$ says that neither $1$ nor $-1$ lies in $[\lambda_1,\lambda_2]$. Since an interval is connected, $[\lambda_1,\lambda_2]$ lies entirely in one of $(-\infty,-1)$, $(-1,1)$, $(1,\infty)$. In the two outer cases both roots have the same sign and absolute value greater than one, so $d=\lambda_1\lambda_2>1$, contradicting $d<1$. Hence both roots lie in $(-1,1)$.
\end{proof}

\begin{lemma}[Third-order test~\cite{Jur64}]\label{fact:jury3}
The real polynomial $z^3+az^2+bz+c$ has all roots in the open unit disk if and only if
\[
1+a+b+c>0,\quad 1-a+b-c>0,\quad |c|<1,\quad 1-c^2>|b-ac|.
\]
\end{lemma}
\begin{proof}
Let $p(z)=z^3+az^2+bz+c$. For a real polynomial $f$ of degree at most three put $f^*(z)=z^3f(1/z)$, which reverses the order of the coefficients. For $|z|=1$ we have $|f^*(z)|=|f(z)|$. If $p$ is stable (all roots in the open disk), then $|c|<1$, because $-c$ is the product of the roots. So assume $|c|<1$ and put
\[
r(z)=p(z)-c\,p^*(z)=z\,q(z),\qquad q(z)=(1-c^2)z^2+(a-bc)z+(b-ac).
\]

\emph{Claim: $p$ is stable if and only if $q$ is.} Suppose that $p$ is stable. For $0\le\tau\le1$ and $|z|=1$, $|p(z)-\tau c\,p^*(z)|\ge(1-|c|)\,|p(z)|>0$, and the leading coefficient $1-\tau c^2$ is not zero. The roots of $p-\tau cp^*$ depend continuously on $\tau$ and never meet the unit circle, so all three stay inside. For $\tau=1$ this says that $r$, and hence $q$, is stable. Conversely, let $q$ be stable. Then $r=zq$ is stable, $r^*=p^*-c\,p$, and $r+c\,r^*=(1-c^2)p$. The polynomials $r+\tau cr^*$ have the leading coefficient $1-c^2\neq0$, and the same argument shows that $p$ is stable.

\emph{Conclusion.} The roots of $q$ are the eigenvalues of a $2\times2$ matrix with determinant $(b-ac)/(1-c^2)$ and trace $-(a-bc)/(1-c^2)$. By Lemma~\ref{lem:2x2}, $q$ is stable if and only if $b-ac<1-c^2$ and
\[
1-c^2+b-ac+(a-bc)=(1-c)(1+a+b+c)>0,\qquad 1-c^2+b-ac-(a-bc)=(1+c)(1-a+b-c)>0 .
\]
Since $|c|<1$, the last two conditions are $1+a+b+c>0$ and $1-a+b-c>0$. Adding them in their first form gives $1-c^2+b-ac>0$, so $b-ac<1-c^2$ may be replaced by $|b-ac|<1-c^2$.
\end{proof}

\subsection{Two facts on LMIs}

\begin{lemma}[Petersen~\cite{Pet87}]\label{lem:petersen}
Let $M\in\Sym^N$, $D\in\R^{N\times a}$, $F\in\R^{b\times N}$. Then $M+D\Theta F+F^T\Theta^TD^T\succ0$ for all $\Theta\in\R^{a\times b}$ with $\|\Theta\|_2\le1$ if and only if there is $\varepsilon>0$ with $M-\varepsilon DD^T-\varepsilon^{-1}F^TF\succ0$.
\end{lemma}
\begin{proof}
Put $m(x)=x^TMx$, $d(x)=|D^Tx|$, $f(x)=|Fx|$. The smallest value of $2(D^Tx)^T\Theta(Fx)$ over $\|\Theta\|\le1$ is $-2d(x)f(x)$. So the first condition says
\begin{equation}\label{eq:pet}
m(x)>2d(x)f(x)\quad\text{for all }x\neq0,
\end{equation}
and the second says $a_\varepsilon(x):=m(x)-\varepsilon d(x)^2-\varepsilon^{-1}f(x)^2>0$ for all $x\ne0$.

($\Leftarrow$) Since $\varepsilon d^2+\varepsilon^{-1}f^2\ge2df$, $a_\varepsilon(x)>0$ implies~\eqref{eq:pet}.

($\Rightarrow$) \emph{Step 1: one vector.} Fix $|x|=1$ and put $h=m+\sqrt{m^2-4d^2f^2}>0$. Solving a quadratic equation for $\varepsilon$ shows that $a_\varepsilon(x)>0$ exactly for $l(x)<\varepsilon<u(x)$, where $l=2f^2/h$ and $1/u=2d^2/h$ (and $u=\infty$ if $d=0$). Both $l$ and $1/u$ are continuous in $x$, and by~\eqref{eq:pet}, $l<u$. If $d>0$, then $lu=f^2/d^2$.

\emph{Step 2: two vectors.} We claim $l(x)<u(y)$ for all unit vectors $x,y$. Suppose $u(y)\le l(x)$ and take $\varepsilon=l(x)>0$. Then $a_\varepsilon(x)=0$ and $a_\varepsilon(y)\le0$. Consider the quadratic form $\beta(z)=\varepsilon^2d(z)^2-f(z)^2$. If $d(x)>0$, then $\varepsilon^2<l(x)u(x)=f(x)^2/d(x)^2$; so $\beta(x)<0$, and this also holds if $d(x)=0$, since then $f(x)>0$. For $y$, $\varepsilon^2\ge u(y)^2>l(y)u(y)=f(y)^2/d(y)^2$, so $\beta(y)>0$. In particular, $x$ and $y$ are not parallel. Replacing $y$ by $-y$ if necessary, we may assume that the mixed term of $a_\varepsilon$ in $x$ and $y$ is $\le0$; then $a_\varepsilon\le0$ on the segment from $x$ to $y$. On this segment $\beta$ changes sign, so $\beta(z)=0$ for some $z$ on it, and $z\neq0$. Then $f(z)=\varepsilon d(z)$ and $a_\varepsilon(z)\le0$ give $m(z)\le\varepsilon d(z)^2+\varepsilon^{-1}f(z)^2=2d(z)f(z)$, which contradicts~\eqref{eq:pet}.

\emph{Step 3: all vectors.} The unit sphere is compact, so $l$ attains its maximum at some $x$ and $u$ its minimum at some $y$. By Step 2 there is $\varepsilon>0$ with $l(x)<\varepsilon<u(y)$, and then $a_\varepsilon>0$ on the whole sphere by Step 1.
\end{proof}

\begin{lemma}[Diagonal Lyapunov matrices for nonnegative matrices]\label{lem:posdiag}
If $X$ is Schur and all its entries are nonnegative, there is a diagonal $P\succ0$ with $P-XPX^T\succ0$.
\end{lemma}
\begin{proof}
Let $\mathbf 1$ be the vector of ones, $v=\sum_{k\ge0}X^k\mathbf 1$ and $w=\sum_{k\ge0}(X^T)^k\mathbf 1$. The entries of $v$ and $w$ are at least one, and $Xv=v-\mathbf 1<v$ and $X^Tw=w-\mathbf 1<w$ in every entry. Let $P=\mathrm{diag}(v_i/w_i)$ and $y\neq0$. By the Cauchy--Schwarz inequality,
\[
\begin{aligned}
y^TXPX^Ty&=\sum_j\frac{v_j}{w_j}\Bigl(\sum_iX_{ij}y_i\Bigr)^2\le\sum_j\frac{v_j}{w_j}\Bigl(\sum_iX_{ij}w_i\Bigr)\Bigl(\sum_iX_{ij}\frac{y_i^2}{w_i}\Bigr)\\
&\le\sum_i\frac{y_i^2}{w_i}\sum_jX_{ij}v_j<\sum_i\frac{v_i}{w_i}y_i^2=y^TPy .
\end{aligned}
\]
The second inequality uses $\sum_iX_{ij}w_i\le w_j$, and the last one uses $Xv<v$. So $P-XPX^T\succ0$. (The two series converge as in the proof of Lemma~\ref{fact:lyap}.)
\end{proof}

\section{Details on the module criterion}\label{sec:module}

We use the notation of Section~\ref{sec:Mmodule}. Typical examples of $\cP$ are all of $\Sym^n$, diagonal matrices and block-diagonal matrices. If $m=n$, $\cS$ is a \emph{left module} if $T\cS\subseteq\cS$ for all $T$ in the algebra. In Theorem~\ref{thm:module}, $\cA(\cP)^T$ is the span of the products $Q_1^{-1}P_1\cdots Q_r^{-1}P_r$; if $I\in\cP$, then $\cA(\cP)^T=\cA(\cP)$, and the condition says that $\cS$ is a left $\cA(\cP)$-module.

\begin{lemma}\label{lem:SP}
If $\cS$ is a right $\cA(\cP)$-module, then $\cS P=\cS Q$ for all $P,Q\in\cP^+$.
\end{lemma}
\begin{proof}
$PQ^{-1}\in\cA(\cP)$, so $\cS PQ^{-1}\subseteq\cS$, that is, $\cS P\subseteq\cS Q$. Exchanging $P$ and $Q$ gives the reverse inclusion.
\end{proof}

So, under the module condition, $\cS_\cP:=\cS P_0$ does not depend on the choice of $P_0\in\cP^+$. If $I\in\cP$, then $\cS_\cP=\cS$, but in general it may differ: for $\cP=\mathrm{span}\{\mathrm{diag}(1,2)\}$ and $\cS=\mathrm{span}\{[1\ 1]\}$, we have $\cA(\cP)=\R I$ and $\cS_\cP=\mathrm{span}\{[1\ 2]\}\neq\cS$.

\paragraph{Uncertain and switched plants.} The criterion concerns the pairs $(KP,P)$ only. If the gain itself is restricted to a subspace $\cS$ of $\R^{m\times n}$, Theorem~\ref{thm:module} with $A=0$ says when the set of pairs $(KP,P)$ is convex. The same linear constraint on $Y$ then serves all plants $(A_i,B_i)$ at once, since $A_iP+B_iY$ is affine in $(Y,P)$. So the results on the module criterion also apply to structured gains in Proposition~\ref{prop:quad}(a).

\paragraph{A forbidden midpoint inside the stability LMI.} If the module condition fails, there are $P,Q\in\cP^+$ and $K\in\cS$ with $KPQ^{-1}\notin\cS$, since the products $PQ^{-1}$ generate $\cA(\cP)$. Take $t>0$ so that $Q-tP\succ0$. The pairs $(\varepsilon tKP,tP)$ and $(0,Q-tP)$ are admissible for $\varepsilon>0$, whereas their midpoint recovers $\varepsilon tKPQ^{-1}\notin\cS$. Take the plant $A=0$ with any fixed $B\in\R^{n\times m}$. At $\varepsilon=0$ both Lyapunov LMIs~\eqref{eq:sflmi} are strictly feasible. By continuity they remain so for all sufficiently small $\varepsilon>0$, and convexity of the LMI gives feasibility of the midpoint.

\subsection{Consequences}

\begin{lemma}\label{lem:span}
The products $S'S$ of two symmetric $n\times n$ matrices span $M_n$.
\end{lemma}
\begin{proof}
Let $E_{ij}$ be the matrix with a one in position $(i,j)$ and zeros elsewhere. Then $E_{ii}=E_{ii}E_{ii}$, and $E_{ij}=(E_{ij}+E_{ji})E_{jj}$ for $i\neq j$. The $E_{ij}$ span $M_n$.
\end{proof}

\begin{proof}[Proof of Corollary~\ref{cor:free}]
\emph{$\cA=M_n$.} Since $I\in\Sym^n$, $\cA$ is the algebra generated by the symmetric matrices. So $\cA=M_n$ by Lemma~\ref{lem:span}.

\emph{Modules.} Let $E_{ij}$ be as in the proof of Lemma~\ref{lem:span}. If $\cS=\{K:\im K\subseteq U\}$, then $\im(KT)\subseteq\im K\subseteq U$, so $\cS$ is a right module. Conversely, let $\cS$ be a right $M_n$-module and $U=\{Ke_1:K\in\cS\}$, a subspace. If $K\in\cS$, then $Ke_j=(KE_{j1})e_1$ with $KE_{j1}\in\cS$, so $\im K\subseteq U$. If $\im K\subseteq U$, write $Ke_j=K_je_1$ with $K_j\in\cS$; then $K=\sum_jK_jE_{1j}\in\cS$, because $K_jE_{1j}$ has $j$-th column $K_je_1$ and zeros elsewhere.
\end{proof}

\begin{example}[A concrete failure]\label{ex:modulefail}
Let $n=2$, $m=1$, and allow only gains that ignore the second state: $\cS=\{[k\ \ 0]:k\in\R\}$. This restricts information, so by Corollary~\ref{cor:free} the substitution $Y=KP$ with $P\in\Sym^2$ is not exact. Explicitly, take $K_1=[1\ 0]$, $P_1=\mathrm{diag}(1,2)$, and $K_2=0$, $P_2=\left[\begin{smallmatrix}2&1\\1&1\end{smallmatrix}\right]$. The pairs $(K_1P_1,P_1)=([1\ 0],P_1)$ and $(0,P_2)$ lie in $\mathcal Z_R(0)$. Their sum is $(Y,P)=\bigl([1\ 0],\left[\begin{smallmatrix}3&1\\1&3\end{smallmatrix}\right]\bigr)$, and
\[
YP^{-1}=[1\ 0]\cdot\tfrac18\begin{bmatrix}3&-1\\-1&3\end{bmatrix}=\bigl[\tfrac38\ \ -\tfrac18\bigr]\notin\cS .
\]
For example, take $A=0$ and $B=e_1$. The displayed sum satisfies~\eqref{eq:sflmi} because $P-(BY)P^{-1}(BY)^T=P-\tfrac38 e_1e_1^T\succ0$. Thus even a $Y$ with zero second column can yield a gain that uses the forbidden second state. By contrast, $\cS=\{K\in\R^{2\times2}:\text{second row}=0\}$ is of the form $\{K:\im K\subseteq\mathrm{span}\{e_1\}\}$, and $YP^{-1}$ has zero second row whenever $Y$ does.
\end{example}

\begin{lemma}\label{lem:BKC}
$\{BKC:K\in\R^{m\times p}\}=\{X\in\R^{n\times n}:\im X\subseteq\im B,\ \row X\subseteq\row C\}$, where $\row X$ is the span of the rows.
\end{lemma}
\begin{proof}
``$\subseteq$'' is clear. Conversely, $BB^+$ is the orthogonal projector onto $\im B$ and $C^+C$ the projector onto $\row C$. If $X$ satisfies both conditions, then $X=BB^+XC^+C=B(B^+XC^+)C$.
\end{proof}

\begin{proof}[Proof of Corollary~\ref{cor:sofmodule}]
By Theorem~\ref{thm:module} and because $\cA(\Sym^n)=M_n$ (Corollary~\ref{cor:free}), $Z=PX$ works if and only if $T\cS\subseteq\cS$ for all $T\in M_n$. If $\rank B=n$, Lemma~\ref{lem:BKC} gives $\cS=\{X:\row X\subseteq\row C\}$, and $\row(TX)\subseteq\row X$, so the condition holds. If $\rank B<n$, recall that $B,C\neq0$, so $\cS\neq\{0\}$ by Lemma~\ref{lem:BKC}. Pick $X\in\cS$, $X\neq0$, a vector $v$ with $Xv\neq0$, and $T$ with $TXv\notin\im B$; then $TX\notin\cS$ by Lemma~\ref{lem:BKC}. The case $Y=XP$ is the transpose. (If $K\mapsto BKC$ is not one-to-one, the gain is recovered up to an element of its kernel, which does not affect the closed loop.)
\end{proof}

\begin{table}[ht]\centering\small
\begin{tabular}{@{}llll@{}}\toprule
$\cS$ & $\cP$ & $\cA(\cP)$ & right module?\\\midrule
all $K$ & $\Sym^n$ & $M_n$ & yes\\
$\{KC\}$, $0<\rank C<n$ & $\Sym^n$ & $M_n$ & no\\
block diagonal & same block diagonal & block-diagonal matrices & yes\\
any sparsity pattern & diagonal & diagonal matrices & yes\\
$\{aI+bJ\}\cong\C$, $J=\left[\begin{smallmatrix}0&-1\\1&0\end{smallmatrix}\right]$ & $\R I$ & $\R I$ & yes\\
$\{aI+bJ\}\cong\C$ & $\Sym^2$ & $M_2$ & no\\\bottomrule
\end{tabular}
\caption{Examples of Theorem~\ref{thm:module}. For each row marked \emph{yes}, the common space $\cS_\cP$ equals $\cS$ since $I\in\cP$. In a row marked \emph{no}, $\cS P$ can vary with $P$. In the fourth row, imposing $A+BK\ge0$ entrywise amounts to $AP+BY\ge0$ entrywise for $Y=KP$ and positive diagonal $P$. Lemma~\ref{lem:posdiag} gives exactness for one plant. This mixed formulation lies outside the strict LMI definition in Section~\ref{sec:Mtopo}. For instance, $A=0$, $B=1$ in dimension one gives the nonopen gain interval $[0,1)$. The last two rows illustrate the dependence on the action of $\cA(\cP)$ on $\cS$.}
\label{tab:module}
\end{table}

\begin{proposition}[Rank-one actuation]\label{prop:rankone}
If $\rank B=1$ or $\rank C=1$, the coefficients of the characteristic polynomial of $A+BKC$ are affine functions of $K$, for every $n$.
\end{proposition}
\begin{proof}
Let $B=bu^T$ and $v=u^TKC$, a row vector linear in $K$. By Lemma~\ref{lem:det}, $\det(M-bv)=\det M-v\,\adj(M)\,b$ for any square $M$. With $M=zI-A$, $\det(zI-A-bv)=\det(zI-A)-v\,\adj(zI-A)\,b$, which is affine in $v$ for each $z$. The case $\rank C=1$ is the transpose.
\end{proof}

For rank-one actuation, the stabilizing set is the preimage of the set of Schur monic polynomials under an affine map. For $n=2$ that coefficient set is the open triangle of Lemma~\ref{lem:2x2}. For $n\ge3$ the coefficient set is nonconvex, as seen by multiplying the two stable endpoint polynomials of Theorem~\ref{thm:sof}(b) at $k=\pm1$ and their unstable midpoint by $z^{n-3}$.

\begin{proof}[Proof of Corollary~\ref{cor:sof2}]
Write $X=A+BKC$. When $\rank B=2$, let $E=B^+B$ and set
\[
U=(B^+PB+I_m-E)K .
\]
Here $B^+=B^T(BB^T)^{-1}$, so $BB^+=I_2$ and $BU=PBK$. Consequently $PA+BUC=PX$, as required by the second equivalence of~\eqref{eq:lyapforms}. The matrices $B^+PB$ and $B^+P^{-1}B$ multiply in either order to $E$, and both annihilate $I_m-E$ on either side. As $(I_m-E)^2=I_m-E$, the stated recovery formula is a two-sided inverse.

If $\rank C=2$, let $F=CC^+$ and set
\[
U=K(CPC^++I_p-F).
\]
Now $C^+=(C^TC)^{-1}C^T$, so $C^+C=I_2$ and $UC=KCP$. The first equivalence of~\eqref{eq:lyapforms} applies since $AP+BUC=XP$. The factors $CPC^+$ and $CP^{-1}C^+$ multiply in either order to $F$ and annihilate $I_p-F$ on both sides. This proves the other inverse formula. Thus both changes are rational bijections on the respective feasible pairs, including all directions of $K$ invisible to $B$ or $C$.

If both ranks are at most one, $\det H=0$. Expanding the two-by-two determinant gives
\[
\det(A+H)=\det A+\tr(\adj(A)H)+\det H=d .
\]
This holds also for $B=0$ or $C=0$. Apply Lemma~\ref{lem:2x2}. An ordinary linear program can test feasibility by maximizing a common lower bound $\delta\le1$ on the three left sides. Strict feasibility is equivalent to a positive optimum.

Keeping $K$ avoids a range restriction. For $B=bu^T\ne0$, the row $v=u^TKC$ must lie in $\row C$. For instance, take $A=\mathrm{diag}(2,0)$, $B=e_1$ and $C=[0\ 1]$. Every $A+BKC$ has eigenvalue $2$, yet the unattainable row $v=[-2\ 0]$ gives $A+Bv=0$.
\end{proof}

These rational formulas depend on the ranks of $B,C$. Theorem~\ref{thm:uniformsof} gives a single semialgebraic alternative whose inverse remains continuous at rank changes.

\section{Details on slack variables and dynamic output feedback}\label{sec:moduleext}

\subsection{The module criterion from the fibre lemma}

\begin{remark}\label{rem:onea}
Theorem~\ref{thm:module} also follows from Lemma~\ref{lem:fibre}, and the lemma gives a slightly stronger statement. Take $\Omega=\cP^+$ (open and convex in $\cP$), $f(P)=AP$ (linear) and $\mathcal W(P)=\cS P$, which has dimension $\dim\cS$ because $P$ is invertible. Then (ii) always holds, and (i) says $\cS P=\cS Q$ for all $P,Q\in\cP^+$, that is, $\cS PQ^{-1}=\cS$, which is the module condition. In particular, \emph{convexity of $\mathcal Z_R(A)$ for a single offset $A$ already implies the module condition}.
\end{remark}

\subsection{Non-symmetric slack variables}\label{sec:slackcompare}

The following characterization is due to de Oliveira, Bernussou and Geromel~\cite{dOBG99}. We include the short proof.

\begin{lemma}[Extended Schur test]\label{lem:ext}
A square matrix $X$ is Schur if and only if there are $P\in\Sym^n$ and $G\in\R^{n\times n}$ with~\eqref{eq:ext}.
Every solution has $P\succ0$ and $G+G^T\succ0$, so $G$ is invertible.
\end{lemma}
\begin{proof}
If $X$ is Schur, Lemma~\ref{fact:lyap} gives $P\succ0$ with $P-XPX^T\succ0$. Take $G=P$. Then~\eqref{eq:ext} is the first matrix inequality in~\eqref{eq:lyapforms}, so it holds.

Conversely, let~\eqref{eq:ext} hold. Its diagonal blocks give $P\succ0$ and $G+G^T\succ P\succ0$, so $G$ is invertible by Lemma~\ref{lem:GGT}. Multiply~\eqref{eq:ext} by $[I\ \ -X]$ from the left and by its transpose from the right. This matrix has full row rank, so the result is positive definite:
\[
P-XGX^T-XG^TX^T+X(G+G^T-P)X^T=P-XPX^T\succ0 .
\]
By Lemma~\ref{fact:lyap}, $X$ is Schur.
\end{proof}

If $I\in\mathcal G$, then $\mathcal G^+$ spans $\mathcal G$ since $I+\varepsilon H\in\mathcal G^+$ for each $H\in\mathcal G$ and small $\varepsilon>0$. Thus $\cA(\mathcal G^+)$ contains $\mathcal G$. Conversely, the algebra generated by $\mathcal G$ contains every inverse of an element of $\mathcal G^+$ by the Cayley--Hamilton theorem, giving equality.

\paragraph{What the slack adds: algebras that are not closed under transposition.} For a symmetric structure the available algebras are limited.

\begin{lemma}\label{lem:star}
If $\cP\subseteq\Sym^n$ and $I\in\cP$, then $\cA(\cP)$ is closed under transposition.
\end{lemma}
\begin{proof}
$\cA(\cP)$ is spanned by products $P_1Q_1^{-1}\cdots P_rQ_r^{-1}$ with $P_i,Q_i\in\cP^+$. The transpose of such a product is $Q_r^{-1}P_r\cdots Q_1^{-1}P_1$. Since $I\in\cP^+$, each factor $Q^{-1}P$ equals $(IQ^{-1})(PI^{-1})$, so the transpose is again such a product.
\end{proof}

A non-symmetric slack removes this limitation. For the usual order, the set $\mathcal I(\preceq)$ of Corollary~\ref{cor:poset} is the algebra of upper triangular matrices. In general it is the incidence algebra of the partial order. It contains $I$ and is closed under products, and $\mathcal I(\preceq)^+$ contains $I$.

\begin{proof}[Proof of Corollary~\ref{cor:poset}]
$\mathcal I(\preceq)$ is spanned by the matrix units $E_{ij}$ with $i\preceq j$. The matrix $KE_{ij}$ has $j$-th column $Ke_i$ and zeros elsewhere. So $\cS E_{ij}\subseteq\cS$ holds exactly when every actuator that may use state $i$ may also use state $j$. Since $\mathcal I(\preceq)$ is an algebra that contains $I$, it equals $\cA(\mathcal I(\preceq)^+)$ (inverses are polynomials by the Cayley--Hamilton theorem). Apply Theorem~\ref{thm:slack}.

For the last claim, let $\mathcal U$ be the upper triangular pattern. If $\mathcal U T\subseteq\mathcal U$, then $E_{ii}T\in\mathcal U$ for every $i$. The $i$-th row of $T$ must therefore vanish left of the diagonal, so $T$ is upper triangular. By Theorem~\ref{thm:module}, $\cA(\cP)$ must lie in the upper triangular matrices. Since $I\in\cP$, $\cP\subseteq\cA(\cP)$, so every element of $\cP$ is symmetric and upper triangular, hence diagonal. (The same holds for $Z=PK$, where the left-module condition forces $T$ to be upper triangular via $TE_{jj}$. Without $I\in\cP$ the claim fails: $\cP=\mathrm{span}\{P_0\}$ gives $\cA(\cP)=\R I$.)
\end{proof}

\begin{table}[ht]\centering\small
\begin{tabular}{@{}lccc@{}}\toprule
$n$ & diagonal $P$ (Thm.~\ref{thm:module}) & diagonal $G$, full $P$ & upper triangular $G$, full $P$ (Cor.~\ref{cor:poset})\\\midrule
2 & 111/200 & 154/200 & 167/200\\
3 & 27/200 & 62/200 & 98/200\\
4 & 0/200 & 7/200 & 24/200\\\bottomrule
\end{tabular}
\caption{Numerical tests on random Schur closed loops $A+K$ with upper triangular $K$ (entries of $A$ normal with standard deviation $0.9$, entries of $K$ standard normal, rejection sampling). The counts record solver status \texttt{optimal} with an imposed margin of $10^{-6}$. A missing certificate does not prove infeasibility. Each substitution preserves the gain structure exactly. The three restrictions on the certificate differ in conservatism. See \texttt{module\_ext.py}.}\label{tab:slack}
\end{table}

\paragraph{Relation to sparsity invariance.}
Let $S$ denote the binary gain pattern and $R\ge I$ the slack pattern. Boolean multiplication encodes the action of matrix units. The condition $\mathrm{Sparse}(S)\mathrm{Sparse}(R)\subseteq\mathrm{Sparse}(S)$ holds exactly when $SR\le S$, equivalently $SR^{n-1}\le S$ for $n>1$. For $n=1$ it is automatic. For constant matrices the inverse test also forces this condition. For each allowed off-diagonal unit $E_{ij}$ take $G=I+tE_{ij}$ with $t\ne0$ sufficiently small. Since $G^{-1}=I-tE_{ij}$, subtracting $Y$ from $YG^{-1}$ gives $YE_{ij}\in\mathrm{Sparse}(S)$ for every allowed $Y$. Diagonal units already preserve the pattern. The converse follows from Proposition~\ref{prop:largest}(a). This is the $T=S$ case of~\cite[Thm.~1]{FZPK20}. Theorem~2 and Corollaries~1--2 there give a maximal denominator pattern for fixed numerator pattern and allow a fixed invertible right factor $\Gamma$. Our criterion quantifies over general linear subspaces. Lemma~\ref{lem:star} explains the additional restriction imposed by symmetry.

\paragraph{General linear spaces.}
For a basis $S_1,\ldots,S_k$ of $\cS$ set $L=[S_1\ \cdots\ S_k]$. Ferrante, Dabbene and Ravazzi~\cite[Thm.~2, eq.~(9)]{FDR20} use
\[
 L(I_k\otimes G)=L(\Lambda\otimes I_n).
\]
The $j$th block says $S_jG=\sum_i S_i\Lambda_{ij}$. With unrestricted $\Lambda$ these linear equations describe exactly $\mathfrak M(\cS)$. When $G$ is invertible, the action on $\cS$ is injective and hence bijective, so $\Lambda$ is automatically nonsingular as required there. Thus the admissible invertible multipliers at $G_0=I$ agree. The related $H_\infty$ design in~\cite{FRD20} also allows linear gain spaces. Proposition~\ref{prop:largest}(b) characterizes convexity of the entire pair set through any admissible $G_0$, including subspaces that omit the identity.

\paragraph{Relation to quadratic invariance.} Quadratic invariance~\cite{RL06,LL16} asks that $K\mathbf GK\in\cS$ for all $K\in\cS$, where $\mathbf G$ is the plant. It makes the set of achievable closed-loop maps convex in the Youla parameter. The condition involves the plant and applies to dynamic controllers and closed-loop maps. The module criteria involve only the controller structure and the Lyapunov or slack structure. They hold for every offset $A$, with no structure on the plant, and they concern finite-dimensional Lyapunov certificates. The price is conservatism, as in Table~\ref{tab:slack}. The two theories answer different questions, and neither implies the other.

\subsection{Dynamic output feedback}

We first recall the standard transformation, in a form in which the controller is an explicit rational function of the LMI variables.

\begin{proposition}[A uniform formula for full-order output feedback]\label{prop:dofuniform}
Consider the plant $x_{t+1}=Ax_t+Bu_t$, $y_t=Cx_t$ and a full-order controller $(A_K,B_K,C_K)$. Let $X,Y\in\Sym^n$, $\hat A\in\R^{n\times n}$, $\hat B\in\R^{n\times p}$, $\hat C\in\R^{m\times n}$ satisfy the LMI of~\cite{SGC97}
\[
\begin{bmatrix}\Pi&\mathbb A\\\mathbb A^T&\Pi\end{bmatrix}\succ0,\qquad
\Pi=\begin{bmatrix}X&I\\I&Y\end{bmatrix},\qquad
\mathbb A=\begin{bmatrix}AX+B\hat C&A\\\hat A&YA+\hat BC\end{bmatrix}.
\]
Then $I-YX$ is invertible, and with $M^T=I-YX$,
\[
B_K=\hat B,\qquad C_K=\hat CM^{-T},\qquad A_K=\bigl(\hat A-YAX-YB\hat C-\hat BCX\bigr)M^{-T}
\]
is a stabilizing controller. This is the standard reconstruction with the choice $N=I$, and it is one rational formula valid for all plant data.
\end{proposition}
\begin{proof}
The LMI implies $\Pi\succ0$ (its upper-left block). Then $X\succ0$, and Lemma~\ref{lem:schur} with the roles of the two blocks exchanged gives $Y-X^{-1}\succ0$. So $I-YX=-(Y-X^{-1})X$ is a product of two invertible matrices, hence invertible.

It remains to show that the controller is stabilizing. We verify this directly. Put
\[
\Pi_1=\begin{bmatrix}X&I\\M^T&0\end{bmatrix},\qquad \Pi_2=\begin{bmatrix}I&Y\\0&I\end{bmatrix},\qquad P=\Pi_2\Pi_1^{-1},\qquad A_{\rm cl}=\begin{bmatrix}A&BC_K\\B_KC&A_K\end{bmatrix}.
\]
$\Pi_1$ is invertible because $M^T$ is. With $M=I-XY$, multiplying out gives $\Pi_1^T\Pi_2=\left[\begin{smallmatrix}X&XY+M\\I&Y\end{smallmatrix}\right]=\Pi$. So $\Pi_1^TP\Pi_1=\Pi$, and $P$ is symmetric and positive definite by Lemma~\ref{lem:cong}. Since $P\Pi_1=\Pi_2$ and $P=P^T$, we have $\Pi_1^TP=\Pi_2^T$. Next,
\[
\Pi_1^TPA_{\rm cl}\Pi_1=\Pi_2^TA_{\rm cl}\Pi_1=\begin{bmatrix}I&0\\Y&I\end{bmatrix}\begin{bmatrix}AX+BC_KM^T&A\\B_KCX+A_KM^T&B_KC\end{bmatrix}=\mathbb A ,
\]
where the last step inserts the formulas for $A_K$, $B_K$, $C_K$. So the LMI is the matrix $\left[\begin{smallmatrix}P&PA_{\rm cl}\\(PA_{\rm cl})^T&P\end{smallmatrix}\right]$ multiplied by $\mathrm{diag}(\Pi_1,\Pi_1)$ from the right and by its transpose from the left. By Lemma~\ref{lem:cong} this matrix is positive definite. By Lemma~\ref{lem:schur}, $P-A_{\rm cl}^TPA_{\rm cl}=P-(PA_{\rm cl})^TP^{-1}(PA_{\rm cl})\succ0$, so $A_{\rm cl}$ is Schur by Lemma~\ref{fact:lyap}.
\end{proof}

Now let the plant have $m$ inputs and $p$ outputs, and take a full-order controller $\Theta=(A_K,B_K,C_K,D_K)$. In the transformation of~\cite{SGC97} with the rule $N=I$, $M^T=I-YX$ of Proposition~\ref{prop:dofuniform}, the new variables are~\eqref{eq:sgc}.
The closed-loop Lyapunov inequality becomes $\left[\begin{smallmatrix}\Pi&\mathbb A\\\mathbb A^T&\Pi\end{smallmatrix}\right]\succ0$ with $\Pi$ as in Proposition~\ref{prop:dofuniform} and $\mathbb A=\left[\begin{smallmatrix}AX+B\hat C&A+B\hat DC\\\hat A&YA+\hat BC\end{smallmatrix}\right]$. This is an LMI, affine in $(\hat A,\hat B,\hat C,\hat D,X,Y)$. The inverse map is
\begin{equation}\label{eq:sgcinv}
\begin{aligned}
D_K&=\hat D,\qquad B_K=\hat B-YB\hat D,\qquad C_K=(\hat C-\hat DCX)M^{-T},\\
A_K&=\bigl(\hat A-YAX-YB\hat C-\hat BCX+YB\hat DCX\bigr)M^{-T};
\end{aligned}
\end{equation}
for $\hat D=0$ it is the reconstruction of Proposition~\ref{prop:dofuniform}. The set of admissible $(X,Y)$ is the convex open set $\Omega=\{(X,Y):\left[\begin{smallmatrix}X&I\\I&Y\end{smallmatrix}\right]\succ0\}$. In matrix form,~\eqref{eq:sgc} reads
\begin{equation}\label{eq:sgcmat}
\hat\Theta=\begin{bmatrix}\hat A&\hat B\\\hat C&\hat D\end{bmatrix}=L\Theta R+\mathrm{diag}(YAX,0),
\end{equation}
with $L=\left[\begin{smallmatrix}I&YB\\0&I\end{smallmatrix}\right]$, $R=\left[\begin{smallmatrix}M^T&0\\CX&I\end{smallmatrix}\right]$ and $\Theta=\left[\begin{smallmatrix}A_K&B_K\\C_K&D_K\end{smallmatrix}\right]$. Both $L$ and $R$ are invertible on $\Omega$ (Proposition~\ref{prop:dofuniform}).

\begin{proof}[Proof of Theorem~\ref{thm:dofmodule}]
Fix the plant. By~\eqref{eq:sgcmat}, the fibre of $\mathcal Z_{\mathcal K}(A,B,C)$ over $(X,Y)\in\Omega$ is $f(X,Y)+\mathcal W(X,Y)$ with $f(X,Y)=\mathrm{diag}(YAX,0)$ and $\mathcal W(X,Y)=L\mathcal KR$. Since $L$ and $R$ are invertible, $\dim\mathcal W=\dim\mathcal K$. So Lemma~\ref{lem:fibre} applies: convexity means that (i) $\mathcal W$ is the same for all $(X,Y)\in\Omega$, and (ii) $f$ is affine modulo $\mathcal W$. We use that $\Omega$ is open and contains $(I,cI)$ for every $c>1$.

\emph{Necessity of (1).} An affine function $g$ satisfies $g(X+S,Y+S')-g(X+S,Y)-g(X,Y+S')+g(X,Y)=0$. Apply this to $f$ modulo $\mathcal W$ at a point of $\Omega$ with $S=S'=\varepsilon I$ and small $\varepsilon>0$. For $YAX$ the left side is $S'AS=\varepsilon^2A$. So $\mathrm{diag}(A,0)\in\mathcal W$ for every matrix $A$ (note that $\mathcal W$ does not depend on $A$). Hence for every $A$ there is $\Theta\in\mathcal K$ with $L\Theta R=\mathrm{diag}(A,0)$. Reading~\eqref{eq:sgc} block by block (without the term $YAX$, see~\eqref{eq:sgcmat}) gives $D_K=0$, then $B_K=0$ and $C_KM^T=0$, so $C_K=0$, and $A_KM^T=A$. So $\mathcal K_A$ contains $AM^{-T}$ for every $A$, that is, $\mathcal K_A=\R^{n\times n}$.

\emph{Reduction.} Given (1), the component $\hat A$ of $\mathcal W$ is free, whatever the other components are. So only
\[
\mathcal W''(X,Y)=\{(B_K+YBD,\ C_KM^T+DCX,\ D):\ B_K\in\mathcal K_B,\ C_K\in\mathcal K_C,\ D\in\mathcal D\}
\]
matters, and (i) says that $\mathcal W''$ is the same for all $(X,Y)\in\Omega$.

\emph{Necessity of (2).} The elements of $\mathcal W''$ with $D=0$ form $\mathcal K_B\times\mathcal K_C(I-YX)$, so $\mathcal K_C(I-YX)$ is the same for all $(X,Y)\in\Omega$. At $(I,cI)$ it is $(1-c)\mathcal K_C=\mathcal K_C$. So $\mathcal K_C(I-YX)=\mathcal K_C$, and therefore $\mathcal K_CYX\subseteq\mathcal K_C$, for all $(X,Y)\in\Omega$. Take $X=I+\varepsilon S$ and $Y=cI+\varepsilon S'$ with symmetric $S,S'$ and small $\varepsilon$. As in the previous step, the combination
\[
\varepsilon^2S'S=(cI+\varepsilon S')(I+\varepsilon S)-(cI)(I+\varepsilon S)-(cI+\varepsilon S')I+(cI)I
\]
shows $\mathcal K_CS'S\subseteq\mathcal K_C$. The products $S'S$ span $M_n$ (Lemma~\ref{lem:span}). So $\mathcal K_C$ is a right $M_n$-module, and Corollary~\ref{cor:free} gives (2).

\emph{Necessity of (3).} Let $D\in\mathcal D$. Two elements of the same space $\mathcal W''$ with the same last component $D$ differ by an element with last component $0$, that is, by an element of $\mathcal K_B\times\mathcal K_C$. Compare $(X,Y)$ with $(X,Y+\varepsilon I)$: $\varepsilon BD\in\mathcal K_B$. Compare $(X,Y)$ with $(X+\varepsilon I,Y)$: $\varepsilon DC\in\mathcal K_C$. This holds for every plant. Since $B$ is arbitrary, $\mathcal K_B\supseteq\{ZD\}$. Since $C$ is arbitrary, (2) gives $\im(DC)\subseteq U$ for all $C$, that is, $\im D\subseteq U$.

\emph{Sufficiency.} Under (1)--(3), $YBD\in\mathcal K_B$ by (3), $\mathcal K_CM^T=\mathcal K_C$ by (2) because $M^T$ is invertible, and $DCX\in\mathcal K_C$ by (2) and (3). So $\mathcal W=\R^{n\times n}\times\mathcal K_B\times\mathcal K_C\times\mathcal D$ (in the order $\hat A,\hat B,\hat C,\hat D$) for every $(X,Y)$, and $f\in\mathcal W$. Lemma~\ref{lem:fibre} gives convexity, and with~\eqref{eq:sgcmat} it gives the linear description. The inverse map~\eqref{eq:sgcinv} gives $D_K=\hat D\in\mathcal D$, then $B_K=\hat B-YB\hat D\in\mathcal K_B$ and $C_K=(\hat C-\hat DCX)M^{-T}\in\mathcal K_C$, and $A_K$ is free.
\end{proof}

\begin{remark}[What survives]\label{rem:dofsurvive}
Suppose the product structure is invariant under every controller coordinate change
\[
(A_K,B_K,C_K,D_K)\longmapsto(TA_KT^{-1},TB_K,C_KT^{-1},D_K),\qquad T\in GL_n(\R).
\]
Then $\mathcal K_B$ is invariant under all left multipliers, since every matrix is a difference of two invertible matrices. Corollary~\ref{cor:free} applied to transposes gives $\mathcal K_B=\{B_K:\row B_K\subseteq W\}$ for a subspace $W\subseteq\R^{1\times p}$. Under Theorem~\ref{thm:dofmodule}, the invariant product structures giving convex normalized sets are therefore precisely those with free $A_K$, measurement combinations in $W$, actuator directions in $U$, and an arbitrary feedthrough subspace with rows in $W$ and columns in $U$. Indeed, the rows of $ZD$ run through all linear combinations of the rows of $D$. Block-diagonal restrictions on $A_K$ fail (1) whenever there is more than one block.

For invariant structures, the choice $N=I$ preserves feasibility. Given an admissible stabilizing controller, choose a strict Lyapunov certificate $P$ for $P-A_{\rm cl}^TPA_{\rm cl}\succ0$. Write $P=\left[\begin{smallmatrix}Y&N\\N^T&Z_0\end{smallmatrix}\right]$. We may perturb $N$ to be invertible, adjusting its transpose as well, because invertible matrices are dense and both inequalities are strict. In the controller coordinates $\eta=N\xi$, the certificate becomes
\[
P'=\mathrm{diag}(I,N^{-T})P\,\mathrm{diag}(I,N^{-1})
=\begin{bmatrix}Y&I\\I&Z\end{bmatrix}\succ0 .
\]
The transformed controller is admissible by invariance. Set $X=(Y-Z^{-1})^{-1}\succ0$. Then $Y-X^{-1}=Z^{-1}\succ0$, so $(X,Y)\in\Omega$, and $M^T=I-YX=-Z^{-1}X$. Thus $P'\Pi_1=\Pi_2$ with the matrices of Proposition~\ref{prop:dofuniform}. The same congruence, now with upper-left closed-loop block $A+BD_KC$, yields the normalized LMI and~\eqref{eq:sgc}. Conversely the inverse~\eqref{eq:sgcinv} recovers a stabilizing realization from any feasible normalized tuple in $\mathcal Z_{\mathcal K}$. This argument retains a representative of each admissible similarity class. It does not require every original realization to have a certificate with $N=I$.
\end{remark}

\paragraph{Detecting failure of convexity inside the LMI.} When the dynamic criterion fails, choose a plant with a nonconvex transformed set. There are two points whose midpoint lies outside the set. Indeed, midpoint closure alone would force the direction spaces to coincide by the subtraction in~\eqref{eq:fibrestep} with $t=1/2$. The offset modulo that common direction space would then preserve midpoints, hence all dyadic convex combinations, and all convex combinations by continuity. This would contradict nonconvexity. Replacing $(A,\Theta)$ by $(\delta A,\delta\Theta)$ for $\delta>0$ scales $\hat\Theta$ by $\delta$ and keeps $(X,Y)$ unchanged. This bijection preserves the midpoint violation. Both endpoints satisfy the stability LMI for sufficiently small $\delta$, since $\mathbb A$ scales by $\delta$ and $\Pi\succ0$. Their midpoint therefore satisfies the stability LMI but violates the normalized structure. The same argument applies to Theorem~\ref{thm:slack}, scaling $(A,K)$ by $\delta$ and choosing $P=\tfrac12(G+G^T)$ at each endpoint of~\eqref{eq:ext}.

We tested eight structures with the \texttt{dof} option of \texttt{module\_ext.py}. For each, we averaged the transformed variables of two random structured controllers at two random points of $\Omega$ and applied the inverse map~\eqref{eq:sgcinv}. The midpoint returned an admissible controller in all 300 trials exactly for the four structures that satisfy (1)--(3): diagonal $B_K$ with $D_K=0$; measurement selection; diagonal $D_K$; and actuator selection. For the four that violate them (diagonal $C_K$; measurement selection with free $D_K$; diagonal $A_K$; fully decentralized), the structure violation at the midpoint reached $6$ to $38$. The round-trip error of~\eqref{eq:sgc} followed by~\eqref{eq:sgcinv} was below $3\cdot10^{-12}$.

\begin{example}[Normalization can exclude all stabilizers]\label{ex:normalization}
Let $n=m=p=2$, $B=C=I_2$ and $A=\left[\begin{smallmatrix}0&2\\2&0\end{smallmatrix}\right]$. Allow arbitrary $A_K,C_K$, require $B_K$ diagonal and set $D_K=0$. Conditions (1)--(3) of Theorem~\ref{thm:dofmodule} hold. Taking $A_K=-A$, $B_K=I_2$ and $C_K=-A^2$ gives
\[
A_{\rm cl}=\begin{bmatrix}A&-A^2\\ I_2&-A\end{bmatrix},\qquad A_{\rm cl}^2=0 .
\]
Yet the normalized LMI is infeasible. With $H=\hat B=B_K$ diagonal, a principal submatrix in Proposition~\ref{prop:dofuniform} must satisfy
\[
\begin{bmatrix}Y&YA+H\\(YA+H)^T&Y\end{bmatrix}\succ0 .
\]
Testing $(v,v)$ and $(v,-v)$ gives $|v^T(YA+H)v|<v^TYv$ for every $v\ne0$. For $v_\pm=(1,\pm1)^T$, we have $Av_\pm=\pm2v_\pm$. Thus $v_+^THv_+<0<v_-^THv_-$, whereas both quantities equal $\tr H$. This contradiction illustrates the role of coordinate invariance in Remark~\ref{rem:dofsurvive}.
\end{example}

\subsection{Joint linear constraints on the controller blocks}

\begin{proposition}[Coupled realization subspaces]\label{prop:coupled}
Let $\mathcal K$ be any linear subspace of full-order realizations. The set $\mathcal Z_{\mathcal K}(A,B,C)$ is convex for every plant of the given dimensions if and only if there exist subspaces $U\subseteq\R^m$ and $\mathcal H\subseteq\R^{n\times p}\times\R^{m\times p}$ such that
\[
\mathcal K=\{(A_K,B_K,C_K,D_K): A_K\in M_n,\ \im C_K\subseteq U,\ (B_K,D_K)\in\mathcal H\}
\]
and, for every $(H,D)\in\mathcal H$,
\[
\im D\subseteq U,\qquad (ZD,0)\in\mathcal H\quad\text{for every }Z\in\R^{n\times m}.
\]
\end{proposition}
\begin{proof}
The mixed difference in the proof of Theorem~\ref{thm:dofmodule} forces $(A_K,0,0,0)\in\mathcal K$ for every $A_K$, independently of any product assumption. Discard this free block. At $B=C=0$, $X=I$, $Y=cI$ the remaining map sends $(H,F,D)$ to $(H,(1-c)F,D)$. The images at $c=2$ and $c=3$ coincide by Lemma~\ref{lem:fibre}. Subtracting the images of a given triple gives $(0,F,0)$ in that common image, and inverting the map at $c=2$ and changing sign puts $(0,F,0)$ in the original subspace. Thus the $C_K$ block splits off, leaving a joint subspace $\mathcal H$ for $(B_K,D_K)$.

Still at $B=C=0$, varying $(X,Y)$ shows that the space of $C_K$ blocks is invariant under right multiplication by $I-YX$. The mixed-difference argument for (2) in Theorem~\ref{thm:dofmodule} gives exactly the space $\{F:\im F\subseteq U\}$. Now allow arbitrary $B,C$. For $(H,D)\in\mathcal H$, use $C_K=0$ and compare its images at $Y$ and $Y+\varepsilon I$ for fixed $X$. Their difference has $D$ block zero, so its $(B_K,D_K)$ pair $(\varepsilon BD,0)$ belongs to $\mathcal H$. Varying $X$ instead gives $\im(DC)\subseteq U$. Arbitrary $B,C$ yield both stated conditions.

Conversely, $(H,D)\mapsto(H+YBD,D)$ maps $\mathcal H$ onto itself by the condition on $ZD$ and its inverse obtained by subtraction. The $C_K$ block stays free within the image constraint since $M^T$ is invertible and $\im(DCX)\subseteq U$. The $A_K$ block is unrestricted. Hence in~\eqref{eq:sgcmat} the direction space is constant and contains the offset. Lemma~\ref{lem:fibre} proves convexity.
\end{proof}

\subsection{Coupled constraints for one fixed plant}
Let $\mathcal K$ be a linear subspace of realizations. Write its elements as $[F\ G]$ with
$F=\binom{A_K}{C_K}$ and $G=\binom{B_K}{D_K}$. Write $J=\binom{I_n}{0_{m\times n}}$.
For $S\in\Sym^n$, put $N_S=\left[\begin{smallmatrix}0&SB\\0&0\end{smallmatrix}\right]$.
\begin{proposition}[Fixed-plant criterion]\label{prop:fixed}
For the fixed data $(A,B,C)$ the normalized image \emph{before} imposing the stability LMI is convex exactly when there are subspaces $U\subseteq\R^{n+m}$ and $\mathcal H\subseteq\R^{(n+m)\times p}$ such that
\[
\begin{aligned}
 \mathcal K&=\{[F\ G]:\im F\subseteq U,\ G\in\mathcal H\},\\
 N_SU&\subseteq U,\quad N_S\mathcal H\subseteq\mathcal H &&(S\in\Sym^n),\\
 \im(GC)&\subseteq U &&(G\in\mathcal H),\\
 \im J&\subseteq U &&\text{if } A\ne0 .
\end{aligned}
\]
Here $N_S\mathcal H$ means left multiplication. All tests reduce to bases.
\end{proposition}
\begin{proof}
\emph{Polynomial extension.} In~\eqref{eq:sgcmat} let
\[
 L_Y=I+N_Y,\qquad
 R_{X,Y}=\begin{bmatrix}I-YX&0\\CX&I_p\end{bmatrix},\qquad
 f(X,Y)=[JYAX\ \ 0].
\]
By Lemma~\ref{lem:fibre} convexity requires $L_Y\mathcal K R_{X,Y}=\mathcal W$ constant on the open set $\Omega$ and $f$ affine modulo $\mathcal W$. For each basis element of $\mathcal K$, taking the quotient by $\mathcal W$ gives a polynomial identity. It holds for all symmetric $X,Y$, including zero. Hence $\mathcal K\subseteq\mathcal W$, with equality by dimension. The offset is homogeneous of degree two, so its quotient must vanish everywhere.

\emph{Splitting.} At $X=0$ we obtain $L_Y\mathcal K=\mathcal K$, using invertibility. Consequently $\mathcal K R_{X,Y}\subseteq\mathcal K$ for all symmetric $X,Y$. Subtracting the identity action at $Y=0$ gives $[GCX\ \ 0]\in\mathcal K$. Subtracting the action at $Y=0$ from the general one gives $[FYX\ \ 0]\in\mathcal K$ up to sign. Products $YX$ span every square matrix, since $E_{ii}(E_{ij}+E_{ji})=E_{ij}$ for $i\ne j$. Thus $[FT\ \ 0]\in\mathcal K$ for every $T$. Taking $T=I$ splits off $F$. Matrix units show that all columns in the span $U$ of admissible $F$ columns can be prescribed independently. This gives the claimed product.

\emph{Remaining conditions.} Subtracting the identity from the left action on $[F\ 0]$ and $[0\ G]$ gives $N_SU\subseteq U$ and $N_S\mathcal H\subseteq\mathcal H$. Taking $X=I$ in $[GCX\ 0]$ gives $\im(GC)\subseteq U$. For $A\ne0$ choose $v$ with $Av\ne0$. Symmetric $Y$ can send $Av$ to any vector (use a basis starting along $Av$). Since $f(I,Y)\in\mathcal K$, this forces $\im J\subseteq U$. Conversely,
\[
 [F\ G]R_{X,Y}=[F(I-YX)+GCX\quad G],\quad
 L_Y[F\ G]=[F+N_YF\quad G+N_YG].
\]
The stated inclusions put both matrices and $f(X,Y)$ in $\mathcal K$. Invertibility on $\Omega$ gives equality of the direction spaces. Apply Lemma~\ref{lem:fibre}. This criterion concerns normalized convexity only.
\end{proof}

For example, let $n=m=p=2$, $A=\tfrac12 I_2$, $B=C=\mathrm{diag}(1,0)$. Take $A_K$ free, $B_K=C_K=0$ and $D_K\in\mathrm{span}\{E_{22}\}$. Here $BD_K=D_KC=0$, so the conditions hold with $U=\im J$ and $\mathcal H=\mathrm{span}\{\binom{0}{E_{22}}\}$. They fail for the all-plant test because $C_K=0$ forces the output subspace in Proposition~\ref{prop:coupled} to be zero. The zero controller stabilizes this plant. Thus the distinction already occurs for a feasible design problem.

\section{Details on local measurements and the power-system example}\label{sec:local}

In Corollary~\ref{cor:local}, the condition $T\in\mathfrak M(\cS)$ says that every row space $\row C_i$ is mapped into itself by $T$. For rows of $C_i$ this is exactly $C_iT=M_iC_i$. In the power-system example, any $N-1$ net flows are independent, and Proposition~\ref{prop:tie} applies.

\subsection{Proof of Proposition~\ref{prop:tie}}\label{sec:tieproof}

\begin{proof}
A row vector of length $n$ has one part for each $\xi_i$ and one part for $f$. Let $V_i^0$ be the space of rows that are supported on $\xi_i$, and regard $\tau_i$ as a row supported on $f$. The measurement of area $i$ has the row space $V_i=V_i^0\oplus\R\tau_i$, and $\dim V_i=k_i+1$. So $\cS$ consists of the gains whose rows for area $i$ lie in $V_i$.

(a) \emph{The spaces $V_i$ intersect only in $0$.} Let $i\neq j$ and $v\in V_i\cap V_j$. The part of $v$ on every $\xi_l$ is zero, so $v$ is a multiple of $\tau_i$ and of $\tau_j$. Since $N\ge3$, $\tau_i$ and $\tau_j$ are linearly independent, so $v=0$.

\emph{Counting.} In suitable coordinates $\cS$ is a sparsity pattern only if one basis of $\R^{1\times n}$ contains a basis of every $V_i$. These $N$ subsets of the basis are disjoint, because $V_i\cap V_j=\{0\}$. So $\sum_i(k_i+1)\le n=\sum_ik_i+N-1$, that is, $N\le N-1$, which is false.

\emph{Patterns inside $\cS$.} For each $i$ let $V_i'\subseteq V_i$ be the span of all rows allowed in the block for area $i$. This space is spanned by a subset of the same coordinate basis, even when different rows have different allowed entries. Retaining independent access to all own states gives $V_i^0\subseteq V_i'$. If any row in area $i$ may have a nonzero coefficient on $\tau_i$, subtracting its own-state part shows $\tau_i\in V_i'$, hence $V_i'=V_i$. This cannot hold for all $i$ by the preceding count.

(b) By Corollary~\ref{cor:local}, $T\in\mathfrak M(\cS)$ if and only if $V_iT\subseteq V_i$ for all $i$. \emph{Rows of $\xi_i$.} $V_i^0T\subseteq V_i$ says that the block row of $T$ for $\xi_i$ has the form $[0\ \cdots\ D_i\ \cdots\ 0\ \ \mu_i\tau_i]$. \emph{Rows of $f$.} $\tau_iT\in V_i$ says $\tau_iT=v_i+\lambda_i\tau_i$ with $v_i\in V_i^0$. Summing over $i$ and using $\sum_i\tau_i=0$ gives $0=\sum_iv_i+\sum_i\lambda_i\tau_i$. The $v_i$ and the $\tau_i$ have different supports, so $v_i=0$ for all $i$ and $\sum_i\lambda_i\tau_i=0$. Subtract $\lambda_N\sum_i\tau_i=0$: $\sum_{i<N}(\lambda_i-\lambda_N)\tau_i=0$. Since $\tau_1,\dots,\tau_{N-1}$ are independent, all $\lambda_i$ are equal to one number $\lambda$. So $\tau_iT=\lambda\tau_i$, and since the $\tau_i$ span the rows supported on $f$, the last block row of $T$ is $[0\ \cdots\ 0\ \ \lambda I]$. This is~\eqref{eq:tiealg}. Conversely, every matrix~\eqref{eq:tiealg} satisfies $V_iT\subseteq V_i$ for all $i$.

(c) By~\eqref{eq:tiealg}, $TG_0$ has the diagonal blocks $D_1,\dots,D_N,\lambda Q_0$, the last block column has the entries $\mu_i\tau_iQ_0$, and all other blocks are zero. So $TG_0$ is symmetric if and only if the $D_i$ are symmetric and $\mu_i\tau_iQ_0=0$ for all $i$.
\end{proof}

\begin{remark}[The usual model hides the problem]\label{rem:redundant}
As in~\cite[Props.~1--2]{DKVKHT22}, retaining all $N$ net flows creates a redundant state. Their sum is constant for every input. The continuous-time uncontrollable mode at zero therefore becomes a unit eigenvalue after sampling. With $w=(0,\dots,0,1,\dots,1)$ one has $wA=w$ and $wB=0$ in the sampled model, hence $w(A+BK)=w$ for every $K$. Reconstructing the flows with $\left[\begin{smallmatrix}I_{N-1}\\-\mathbf1^T\end{smallmatrix}\right]$ gives the measurement spaces of Proposition~\ref{prop:tie}.
\end{remark}

\subsection{Example: load-frequency control of three areas}\label{sec:lfc}

We use the standard linear model with $N=3$ areas. In area $i$, the states are the frequency deviation $\omega_i$, the turbine power $p_i$, the governor position $g_i$ and the integral $z_i$ of the area control error:
\begin{gather*}
M_i\dot\omega_i=p_i-D_i\omega_i-\tau_if,\qquad T_{t,i}\,\dot p_i=g_i-p_i,\qquad T_{g,i}\,\dot g_i=u_i-g_i-\omega_i/R_i,\\
\dot z_i=\beta_i\omega_i+\tau_if,\qquad \tfrac{d}{dt}(\tau_if)=2\pi\sum_{j\neq i}T_{ij}(\omega_i-\omega_j).
\end{gather*}
Here $f=(f_1,f_2)$ contains the net flows of areas 1 and 2, and the net flow of area 3 is $-f_1-f_2$. So $\xi_i\in\R^4$ and $n=14$. The controllers are $u_i=K_i\xi_i+\kappa_i\tau_if$: each area uses only what it can measure locally. The area parameters are those of the three-area example in~\cite{SB10}:
\begin{center}\small
\begin{tabular}{@{}lccccccc@{}}\toprule
area & $D_i$ & $M_i$ & $R_i$ & $T_{g,i}$ & $T_{t,i}$ & $\beta_i$ & tie lines\\\midrule
1 & 0.015 & 0.1667 & 3.00 & 0.08 & 0.40 & 0.3483 & $T_{12}=0.20$\\
2 & 0.016 & 0.2017 & 2.73 & 0.06 & 0.44 & 0.3827 & $T_{13}=0.25$\\
3 & 0.015 & 0.1247 & 2.82 & 0.07 & 0.30 & 0.3692 & $T_{23}=0.12$\\\bottomrule
\end{tabular}
\end{center}
The tie-line coefficients are our choice. We discretize by a zero-order hold with sampling time $h=0.1$\,s. All $T_{ij}$ are scaled by $0.5$ or $1.5$, and we seek a common gain. In~\eqref{eq:localLMI} we divide $AG+BY$ by $\gamma>0$ and take common $(Y,G)$ with separate $P$ for each condition. The block-diagonal Lyapunov design instead sets $P=G$ in both conditions. Feasibility guarantees spectral radius below $\gamma$ in both. Table~\ref{tab:lfc} reports the smallest bound found by decreasing $\gamma$ from $1$ and halving the trial decrement after failed steps.

\begin{table}[ht]\centering\small
\begin{tabular}{@{}>{\raggedright\arraybackslash}p{8.0cm}ccc@{}}\toprule
LMI design & $Q_0=Q_{\rm net}$ & best of 6 $Q_0$ & all flows allowed?\\\midrule
block-diagonal $P$, $Y=KP$ & --- & --- & yes\\
block-diagonal $G$, full $P$ & 0.935 & 0.935 & yes\\
only own states, no net flows & 0.970 & 0.970 & no\\
sparsity pattern, net flow of area 1 dropped & 0.820 & 0.820 & no\\
sparsity pattern, net flow of area 2 dropped & 0.890 & 0.890 & no\\
sparsity pattern, net flow of area 3 dropped & 0.855 & 0.855 & no\\
largest slack structure~\eqref{eq:tiealg}, full $P$ & \textbf{0.780} & \textbf{0.780} & yes\\\bottomrule
\end{tabular}
\caption{Three-area load-frequency control with one gain for two operating conditions at $h=0.1$\,s. The final decrement is $0.005$. A dash indicates no numerical certificate at $\gamma=1$. All designs use $G_0=\mathrm{diag}(I,Q_0)$, with $Q_0$ equal to $I$, $Q_{\rm net}$ (proportional to the leading $2\times2$ principal block of the network Laplacian), or one of four matrices of condition number $4$. Each sparsity pattern uses its largest admissible slack. See \texttt{lfc.py}.}\label{tab:lfc}
\end{table}

Table~\ref{tab:lfc} shows three things.
\begin{itemize}
\item The solver found no certificate for the common block-diagonal Lyapunov design. This does not establish mathematical infeasibility.
\item With all own states retained, the sparsity patterns omit at least one net flow. The smallest bound found among them was $0.820$.
\item The largest slack structure with all measurements gave $0.780$. Only that row of this untuned comparison met $\gamma\le0.8$. After tuning, two sparsity patterns also met it (Table~\ref{tab:reftune}). For a fixed operating condition, the geometric factor $\gamma^k$ reaches $1/50$ after about $16$, $20$ or $58$ steps for $\gamma=0.780$, $0.820$ or $0.935$, respectively. A state-norm bound also involves a Lyapunov conditioning factor.
\end{itemize}

\paragraph{Limits of the example.} For the nominal network alone, the bounds found with $Q_{\rm net}$ were $0.955$ with a block-diagonal Lyapunov matrix, $0.715$ with the best sparsity pattern and $0.655$ with the largest slack structure. For $h=0.5$\,s and two operating conditions, no certificate was found for the common block-diagonal Lyapunov design. The slack-based bounds with $Q_{\rm net}$ ranged from $0.880$ to $0.915$. A pattern omitting a single net flow gave the smallest bound, compared with $0.905$ for the largest slack structure and $0.900$ without net flows. Restricting measurements may enlarge the admissible slack space, so such comparisons need not be monotone. At $h=0.1$\,s and two operating conditions, the largest slack structure gave bounds from $0.780$ to $0.915$ over the six choices of $Q_0$. Appendix~\ref{sec:refnum} studies tuning. These are sufficient tests on a sampled benchmark model.

\subsection{Proof of Theorem~\ref{thm:ref}}\label{sec:refproof}

\begin{proof}[Proof of (a)--(c)]
(a) Let $(T,Y,P_s,Z_s,c)$ be feasible for~\eqref{eq:refLMI} with the stated trace bounds. \emph{$T$ is invertible.} The diagonal blocks give $P_s\succeq W_s\succ0$ and $TG_s+(TG_s)^T\succeq P_s\succ0$. By Lemma~\ref{lem:GGT}, $TG_s$ is invertible, hence so is $T$. By Proposition~\ref{prop:largest}(a), $T^{-1}\in\mathfrak M(\cS)$, so $K=YT^{-1}\in\cS$.

\emph{The slack cancels.} Put $X_s=A_s+B_sK$ and $C_K=C+DK$. Then $A_sT+B_sY=X_sT$ and $CT+DY=C_KT$. Multiply the first matrix in~\eqref{eq:refLMI} by $[I\ \ -X_s]$ from the left and by its transpose from the right. The result is positive semidefinite, and it equals
\[
P_s-W_s-X_sTG_sX_s^T-X_sG_sT^TX_s^T+X_s(TG_s+G_sT^T-P_s)X_s^T=P_s-W_s-X_sP_sX_s^T .
\]
In the same way, $[I\ \ -C_K]$ and the second matrix give $Z_s-C_KP_sC_K^T$. So
\begin{equation}\label{eq:refcancel}
P_s-X_sP_sX_s^T\succeq W_s\succ0,\qquad Z_s\succeq C_KP_sC_K^T .
\end{equation}

\emph{The cost.} By~\eqref{eq:refcancel} and Lemma~\ref{fact:lyap}, $X_s$ is Schur. By~\eqref{eq:refcancel} and the last statement of Lemma~\ref{lem:lyapeq}, $P_s\succeq P_s(K)$. So $\tr(C_KP_s(K)C_K^T)\le\tr(C_KP_sC_K^T)\le\tr Z_s\le c$ for every $s$, that is, $J(K)\le c$ by~\eqref{eq:cost}.

(b) Take $T=I$, $Y=K_0$, $P_s=G_s$ and $Z_s=C_{K_0}G_sC_{K_0}^T$. By~\eqref{eq:cost}, $G_s-W_s=X_sG_sX_s^T$ with $X_s=A_s+B_sK_0$. So the two matrices in~\eqref{eq:refLMI} are
\[
\begin{bmatrix}X_s\\I\end{bmatrix}G_s\begin{bmatrix}X_s\\I\end{bmatrix}^T\succeq0,\qquad
\begin{bmatrix}C_{K_0}\\I\end{bmatrix}G_s\begin{bmatrix}C_{K_0}\\I\end{bmatrix}^T\succeq0 ,
\]
and $\tr Z_s\le J(K_0)$ by~\eqref{eq:cost}. Hence $c=J(K_0)$ is feasible. At step $j$, use this point with $K_0$ replaced by $K_j$ if $J(K_j)\le v_{\mathcal T}(K_j)+\eta_j$. Otherwise there is a feasible point with $c_j<v_{\mathcal T}(K_j)+\eta_j$ by the definition of the infimum and $\eta_j>0$. In either case part~(a) gives $J(K_{j+1})\le c_j\le J(K_j)$. Thus the new gain stabilizes all plants, as needed for the next step.

(c) Part~(a) gives $v_{\mathcal T}(K_0)\ge\inf_{K\in\cS}J(K)$ for every stabilizing $K_0\in\cS$. Taking the infimum in (b) over these same $K_0$ gives the reverse inequality, since the remaining gains have infinite cost.
\end{proof}

\begin{proof}[Proof of (d)]
\emph{Directional derivatives.} The common stabilizing set is open relative to $\cS$ by continuity of the spectral radius. There $J$ is locally Lipschitz and has right directional derivatives. Indeed, each plant cost is smooth by Lemma~\ref{lem:lyapeq}. Their finite maximum is locally Lipschitz, and its directional derivative is the largest directional derivative among the costs attaining the maximum at the base point. The latter follows by expanding those costs to first order, since the remaining costs are strictly smaller in a neighbourhood.

\emph{Setting.} Let $E\in\cS$ be a direction with $J'(K_0;E)<0$. Use $T=I$ and $Y=K_t:=K_0+tE$ with small $t>0$. We suppress the index $s$ and write $G=P_s(K_0)$, $X_t=A_s+B_sK_t$, $C_t=C+DK_t$, $P_t=P_s(K_t)$. By Lemma~\ref{lem:lyapeq}, $P_t$ is a smooth function of $t$, and $P_0=G$.

\emph{Step 1: rewrite the LMI.} Let $\Delta=P-G$. Multiply the first matrix in~\eqref{eq:refLMI} by $\left[\begin{smallmatrix}I&-X_t\\0&I\end{smallmatrix}\right]$ from the left and by its transpose from the right, and the second one in the same way with $C_t$ in place of $X_t$. By Lemma~\ref{lem:cong},~\eqref{eq:refLMI} is equivalent to
\begin{equation}\label{eq:refschur}
\begin{bmatrix}P-W-X_tPX_t^T&X_t\Delta\\\Delta X_t^T&G-\Delta\end{bmatrix}\succeq0,\qquad
\begin{bmatrix}Z-C_tPC_t^T&C_t\Delta\\\Delta C_t^T&G-\Delta\end{bmatrix}\succeq0 .
\end{equation}

\emph{Step 2: choose $P$ and $Z$.} Let $S_t$ be the solution of $S_t=X_tS_tX_t^T+I$ (Lemma~\ref{lem:lyapeq}), which is bounded for small $t$. For a constant $a>0$ put $P=P_t+at^2S_t$. Then
\[
P-W-X_tPX_t^T=(P_t-X_tP_tX_t^T-W)+at^2(S_t-X_tS_tX_t^T)=at^2I
\]
by~\eqref{eq:cost}. Also $\|\Delta\|\le bt+at^2\|S_t\|$ for some $b$ independent of $a$. For fixed $a$ and small $t$, $G-\Delta\succeq\tfrac12G\succ0$, so
\[
 \|X_t\Delta(G-\Delta)^{-1}\Delta X_t^T\|\le
 2\|G^{-1}\|\|X_t\|^2(bt+at^2\|S_t\|)^2.
\]
Choose $a>2\|G^{-1}\|\|X_0\|^2b^2$. Dividing by $t^2$ and taking $t\downarrow0$ shows that the bound is strictly below $at^2$ for all sufficiently small $t>0$. By Lemma~\ref{lem:schur} the first matrix in~\eqref{eq:refschur} is then positive definite. For the second, set
\[
 Z=C_tPC_t^T+C_t\Delta(G-\Delta)^{-1}\Delta C_t^T+t^2 I .
\]
Its Schur complement is $t^2I\succ0$, and $\tr Z=\tr(C_tP_tC_t^T)+O(t^2)$, since $\Delta=O(t)$ and the inverse is bounded.

\emph{Step 3: strict improvement.} Use the same small $t$ for the finitely many plants, choosing $P_s,Z_s$ separately. Set $c=\max_s\tr Z_s$. The two matrices for each plant are positive definite and
\[
v_{\mathcal T}(K_0)\le c=J(K_t)+O(t^2)=J(K_0)+tJ'(K_0;E)+o(t)<J(K_0)
\]
for all sufficiently small $t>0$. Thus equality $v_{\mathcal T}(K_0)=J(K_0)$ implies stationarity.

\emph{Converse.} If $v_{\mathcal T}(K_0)<J(K_0)$, choose a feasible point with $c<J(K_0)$. For $0\le t\le1$, interpolate all its variables with those of part~(b), giving the improving point weight $t$. The resulting point is feasible by convexity. By part~(a) its gain satisfies
\begin{align*}
 K(t)&=((1-t)K_0+tY)((1-t)I+tT)^{-1}=K_0+t(Y-K_0T)+O(t^2),\\
 J(K(t))&\le (1-t)J(K_0)+tc .
\end{align*}
Here $E=Y-K_0T\in\cS$ by the definition of $\mathfrak M(\cS)$. Local Lipschitz continuity gives $J(K_0+tE)=J(K(t))+O(t^2)$, so $J'(K_0;E)\le c-J(K_0)<0$.

\emph{Accumulation points.} Suppose that a subsequence converges to a stabilizing gain $\bar K$ that is not stationary. Apply Steps 1--3 at $\bar K$ and fix one improving point with $c<J(\bar K)$. Keep its decision variables fixed. Since $G_s=P_s(K_0)$ depends continuously on $K_0$ and both matrices are positive definite, this point remains feasible for all reference gains $K_0\in\cS$ sufficiently close to $\bar K$. By continuity of $J$, after shrinking the neighbourhood there is a $\delta>0$ with $v_{\mathcal T}(K_0)\le c\le J(K_0)-\delta$ throughout it. For every sufficiently late visit to this neighbourhood, $\eta_j<\delta/2$, so
\[
 J(K_{j+1})\le c_j\le v_{\mathcal T}(K_j)+\eta_j\le J(K_j)-\delta/2 .
\]
Infinitely many such decreases contradict monotonicity and $J\ge0$.
\end{proof}

\paragraph{An infimum without an optimizer.}
Consider one scalar plant with $A=B=D=W=1$, $C=0$, $\cS=\mathcal T=\R$ and $K_0=-1$, so $G=1$. The stabilizing gains are $K=-\varepsilon$ for $0<\varepsilon<2$. They have $P(K)=1/[\varepsilon(2-\varepsilon)]$ and $J(K)=\varepsilon/(2-\varepsilon)>0$. Choose
\[
 T=P=P(K),\qquad Y=-\varepsilon T,\qquad Z=c=\varepsilon^2 T .
\]
Since $P-1=(1-\varepsilon)^2T$ and $2T-P=T$, the matrices in~\eqref{eq:refLMI} are $Tuu^T$ and $Tvv^T$, where $u=(1-\varepsilon,1)^T$ and $v=(-\varepsilon,1)^T$. Thus $c\to0$ as $\varepsilon\downarrow0$, yet (a) excludes $c=0$. Also $\varepsilon=3/2$ gives a feasible update with $J(K)=3>1=J(K_0)$, illustrating the need to control the cost of the chosen point.

\paragraph{A bounded alternative.}
For fixed $r>0$ add the constraints
\[
 \|T-I\|_F\le r,\qquad \|Y-K_0\|_F\le r,\qquad c\le J(K_0).
\]
The Frobenius norm bounds are LMIs after vectorization and a Schur complement. The feasible set contains the point of (b) and is closed. It is bounded since $W_s\preceq P_s\preceq TG_s+G_sT^T$ and $Z_s\succeq0$ with $\tr Z_s\le c\le J(K_0)$. Hence a minimizer exists. Parts (a)--(d) remain valid with the value of this restricted problem. The interpolation stays in the new convex constraints, and the improving points in Steps 1--3 satisfy them strictly for small $t>0$, so the neighbourhood argument also applies.

The descent construction uses $I\in\mathcal T$ and works throughout $\R I\subseteq\mathcal T\subseteq\mathfrak M(\cS)$. Iterative LMI approximations are well established~\cite{CLS98,Adegas11,SP16,DGMD12,WS17,Sebe18,LH19}. Yagoubi and Chevrel~\cite[Algorithm~3]{YC05} alternate a dilation variable and a structured gain in continuous-time $H_2$ synthesis. Here an exact closed-loop Gramian for each plant sets the next reference. This choice yields equality at the current gain and a second-order cost error, even when the worst-case cost is nonsmooth. For one plant and decay bound $\gamma>0$, any $K\in\cS$ with $\rho(A+BK)<\gamma$ admits $G=G_0=P$ in~\eqref{eq:localLMI} for $(A/\gamma,B/\gamma)$, using a Lyapunov matrix of the scaled closed loop.

\paragraph{Limits of the guarantee.}
The next two sequences satisfy the update rule in Theorem~\ref{thm:ref}. The first uses the original subproblem without the optional radius bounds.

\emph{An admissible sequence with a limit on the stability boundary.} Return to the scalar nonattainment example with $A=B=D=W=1$, $C=0$, $K_0=-1$. At each step $j\ge0$ set $\epsilon=2^{-(j+1)}$, recompute $G=P(K_j)$ and choose
\[
 P=\frac{1}{\epsilon(2-\epsilon)},\qquad
 T=P/G,\qquad Y=-\epsilon T,\qquad Z=c=\epsilon^2P.
\]
The two matrices in~\eqref{eq:refLMI} are $Puu^T$ and $Pvv^T$ with $u=(1-\epsilon,1)^T$ and $v=(-\epsilon,1)^T$. The construction works for arbitrary positive $G$ and arbitrarily small $\epsilon$, so the infimum at each reference is zero. With $\eta_j=\epsilon$, the safeguard in Section~\ref{sec:Mref} holds because $c=\epsilon/(2-\epsilon)\le\epsilon$ and the costs decrease. Yet $K_{j+1}=-\epsilon\to0$, where the closed-loop eigenvalue is one.

\emph{A sequence of exact minimizers need not converge.} In dimension one let $A=B=C=D=0$, $W=1$, and $\cS=\mathcal T=\R$. Take $G=P=T=1$, $Z=c=0$ and arbitrary $Y$. Both matrix constraints reduce to $\mathrm{diag}(0,1)\succeq0$. Alternating $Y=1,-1$ gives exact updates, stationary gains and no limit.

\begin{corollary}[Compact sublevels]\label{cor:compact}
Suppose $D$ has full column rank and, for each plant and every $\lambda\in\C$ with $|\lambda|=1$,
\[
 \begin{bmatrix}\lambda I-A_s&-B_s\\ C&D\end{bmatrix}
 \quad\text{has full column rank.}
\]
Then every finite sublevel of $J$ in $\cS$ is compact. From any stabilizing start, the sequence in Theorem~\ref{thm:ref} has accumulation points, all stabilizing and stationary.
\end{corollary}
\begin{proof}
For any $s$, $P_s(K)\succeq W_s$ gives
\[
 J(K)\ge\lambda_{\min}(W_s)\|C+DK\|_F^2,\qquad
 \sigma_{\min}(D)\|K\|_F\le \|C+DK\|_F+\|C\|_F.
\]
Since $\sigma_{\min}(D)>0$, each finite sublevel is bounded. Take $K_i$ in a fixed finite sublevel with $K_i\to\bar K$. Then $\bar K\in\cS$ since $\cS$ is a linear subspace. For each $s$, the limit closed loop $X=A_s+B_s\bar K$ has spectral radius at most one. For every $N$, passing to the limit in the first $N$ terms of the cost series gives
\[
 \lambda_{\min}(W_s)\sum_{j=0}^{N-1}\|(C+D\bar K)X^j\|_F^2\le\sup_i J(K_i).
\]
If $Xv=\lambda v$ with $|\lambda|=1$ and $\|v\|=1$, all summands dominate $\|(C+D\bar K)v\|^2$. Consequently $(C+D\bar K)v=0$, contradicting the rank condition on $(v,\bar K v)$. Continuity on the stabilizing domain now proves closedness. Theorem~\ref{thm:ref}(b) keeps the sequence in its initial compact sublevel. Part~(d) proves stationarity.
\end{proof}
For one plant, compact sublevels for a positive-definite discrete-time quadratic cost are known, for instance in the static output-feedback setting of~\cite[Lemma~4]{Duan24}. With $C=\binom{Q^{1/2}}0$, $D=\binom0{R^{1/2}}$, $Q,R\succ0$, the rank test is automatic for an effective state gain. The displayed condition also permits cross terms and tests only unit-circle modes for possible loss of stability.

\subsection{Tuned references and larger networks}\label{sec:refnum}

\paragraph{Three areas, decay rate.} For each slack-based design in Table~\ref{tab:lfc}, start from $G_0=\mathrm{diag}(I,Q_0)$ for each of six choices of $Q_0$. First search for a smaller $\gamma$ using~\eqref{eq:localLMI} with $G\in\mathcal T G_0$, $Y\in\cS G_0$ and scaled plants $(A_s/\gamma,B_s/\gamma)$. Next fix the gain found and repeat the search using~\eqref{eq:ext} with a common unrestricted slack $G$. Normalize $G$ by its spectral norm to obtain the next $G_0$. The design point is feasible in the analysis step. Conversely, the analysis certificate transfers to the next design at the same $\gamma$ by taking $T=I$ and scaling $Y=KG$ and all Lyapunov matrices by the same factor as $G$. For the block-diagonal comparison, only $T$ remains block diagonal after this update. The numerical searches allow a $0.001$ increase at initialization of subsequent substeps and halve unsuccessful decrements down to $0.0025$. We stop after at most eight rounds, or from the third round on if the improvement between consecutive reported design bounds is below $0.00125$. Table~\ref{tab:reftune} gives the reported bounds.
\begin{table}[ht]\centering\small
\begin{tabular}{@{}lcccc@{}}\toprule
& \multicolumn{2}{c}{first LMI only} & \multicolumn{2}{c}{after tuning}\\
design & best & worst & best & worst\\\midrule
largest slack structure, all net flows & 0.780 & 0.915 & 0.742 & 0.811\\
sparsity pattern, net flow of area 1 dropped & 0.818 & 0.943 & 0.777 & 0.867\\
sparsity pattern, net flow of area 2 dropped & 0.888 & --- & 0.848 & ---\\
sparsity pattern, net flow of area 3 dropped & 0.853 & 0.920 & 0.777 & 0.872\\
only own states, no net flows & 0.970 & 0.970 & 0.883 & 0.904\\
block-diagonal $T$, all net flows & 0.935 & --- & 0.864 & ---\\
\bottomrule
\end{tabular}
\caption{Three-area example, $h=0.1$\,s. Bounds $\gamma$ over six starts $Q_0$, before and after tuning, rounded to three decimals. A dash indicates no stabilizing bound reported for that start. The search resolution differs from Table~\ref{tab:lfc}. See \texttt{lfc\_ref.py}.}\label{tab:reftune}
\end{table}
The largest slack structure gave the smallest bound when the best starts were compared. Some starts still gave appreciably larger values. For $h=0.5$\,s and the start $Q_{\rm net}$, tuning gave $0.839$ for the largest slack structure, $0.837$, $0.853$ and $0.839$ for the three sparsity patterns, $0.852$ without net flows and $0.852$ for block-diagonal $T$. The two smallest values differ by less than the final search decrement.

\paragraph{Random networks.} A network with $N$ areas has the area parameters of the table above in cyclic order, each multiplied by an independent uniform factor from $[0.8,1.2]$. The tie lines form a ring with $\lfloor N/3\rfloor$ random chords where available, with coefficients uniform in $[0.1,0.25]$. The two operating conditions scale all tie lines by $0.5$ and $1.5$. The cost~\eqref{eq:cost} penalizes the frequencies, the integrals of the area control errors, the net flows and the inputs, all with weight $h$. The matrix $W_s$ is $10^{-4}I$ plus unit weight on the frequencies. The networks were generated from fixed seeds and none was removed.

Table~\ref{tab:refbig} gives the ranges for Table~\ref{tab:Mbig}. We used BFGS with the $\ell_p$ norm of the vector of plant costs, increasing $p$ through $4,16,64,256,1024,4096$. We first optimized using only own states, then started each larger design from that gain. The full design was also restarted from each new best single-omission candidate encountered, including ties. We report the actual maximum in~\eqref{eq:cost} evaluated at the candidate gains. The method does not certify local or global optimality. Small negative gaps can occur when the numerical search gives a better candidate in a smaller space.
\begin{table}[ht]\centering\small
\begin{tabular}{@{}rrcrc@{}}\toprule
$h$ & $N$ & best drop: median [min, max] & worst drop: median & no net flows: median [min, max]\\\midrule
0.1 & 3 & $4.85$ [$3.17$, $6.80$] & $7.04$ & $19.28$ [$14.43$, $28.14$]\\
0.1 & 4 & $3.68$ [$1.61$, $5.34$] & $7.23$ & $24.90$ [$18.53$, $35.44$]\\
0.1 & 5 & $2.50$ [$1.57$, $3.22$] & $5.64$ & $21.31$ [$16.89$, $31.39$]\\
0.1 & 6 & $2.11$ [$1.66$, $3.33$] & $5.83$ & $26.12$ [$18.90$, $31.93$]\\
0.1 & 8 & $1.36$ [$0.71$, $1.62$] & $3.87$ & $23.30$ [$17.91$, $31.85$]\\
0.1 & 10 & $1.03$ [$0.60$, $1.40$] & $4.09$ & $24.59$ [$18.68$, $33.25$]\\
0.5 & 3 & $0.06$ [$-0.03$, $0.62$] & $0.94$ & $1.75$ [$0.36$, $4.56$]\\
0.5 & 4 & $0.06$ [$0.00$, $0.58$] & $1.96$ & $3.99$ [$0.15$, $24.33$]\\
0.5 & 5 & $0.04$ [$-0.30$, $0.57$] & $1.40$ & $3.17$ [$1.65$, $10.22$]\\
0.5 & 6 & $0.03$ [$0.00$, $0.71$] & $1.48$ & $3.92$ [$0.68$, $14.01$]\\
0.5 & 8 & $0.00$ [$-0.07$, $0.23$] & $1.38$ & $4.62$ [$2.78$, $9.90$]\\
0.5 & 10 & $0.01$ [$-0.01$, $0.07$] & $1.73$ & $5.08$ [$1.36$, $10.91$]\\
\bottomrule
\end{tabular}
\caption{Extra worst-case cost in percent when net flows are dropped, $20$ random networks per row. Script: \texttt{lfc\_net.py big}.}\label{tab:refbig}
\end{table}

\paragraph{Speed of the iteration.} For each network in Table~\ref{tab:refspeed}, all three variants of~\eqref{eq:refLMI} use every measurement and start from the same gain designed without net flows. The block-diagonal variant takes $T=\mathrm{diag}(D_1,\dots,D_N,\lambda I)$. The reference cost $J_{\rm ref}$ here uses a single full-design BFGS run from the same start. The script accepts an update only if the evaluated cost decreases. It stops on a failed decrease or a relative reduction below $10^{-6}$ and carries the last cost forward. This finite test certifies neither a vanishing gap nor stationarity.

\begin{table}[ht]\centering\small
\begin{tabular}{@{}rrlcccccc@{}}\toprule
$N$ & $h$ & $\mathcal T$ & start & 1 & 2 & 4 & 6 & 12 steps\\\midrule
3 & 0.1 & $\mathfrak M(\cS)$ & 18.68 & 7.93 & 4.26 & 1.48 & 0.40 & 0.00\\
3 & 0.1 & block-diagonal & 18.68 & 12.64 & 8.64 & 3.56 & 1.39 & 0.08\\
3 & 0.1 & $\R I$ & 18.68 & 14.40 & 12.18 & 9.14 & 7.10 & 3.34\\
3 & 0.5 & $\mathfrak M(\cS)$ & 1.84 & 1.05 & 0.55 & 0.28 & 0.18 & 0.06\\
3 & 0.5 & block-diagonal & 1.84 & 1.15 & 0.63 & 0.39 & 0.29 & 0.12\\
3 & 0.5 & $\R I$ & 1.84 & 1.38 & 1.01 & 0.72 & 0.56 & 0.40\\
5 & 0.1 & $\mathfrak M(\cS)$ & 28.58 & 19.38 & 14.49 & 9.56 & 7.23 & 4.53\\
5 & 0.1 & block-diagonal & 28.58 & 23.16 & 19.57 & 14.27 & 10.72 & 5.74\\
5 & 0.1 & $\R I$ & 28.58 & 25.17 & 23.03 & 20.02 & 17.74 & 12.98\\
5 & 0.5 & $\mathfrak M(\cS)$ & 6.44 & 5.48 & 4.79 & 3.83 & 3.08 & 1.23\\
5 & 0.5 & block-diagonal & 6.44 & 5.57 & 4.97 & 4.16 & 3.63 & 2.65\\
5 & 0.5 & $\R I$ & 6.44 & 6.05 & 5.76 & 5.36 & 5.08 & 4.54\\
\bottomrule
\end{tabular}
\caption{Median relative gap $100(J/J_{\rm ref}-1)$ after the given number of steps ($10$ networks for $N=3$, $2$ for $N=5$). See \texttt{lfc\_net.py speed}.}\label{tab:refspeed}
\end{table}
In the reported runs, one step took about $0.7$\,s for $N=3$ and $16$\,s for $N=5$ on one core. With $q$ rows in $C$, the two semidefinite blocks have orders $2n$ and $q+n$. We did not run this iteration beyond $N=5$. For the two five-area networks at $h=0.1$\,s the median gap after twelve updates with the full multiplier algebra was $4.53\%$. The quasi-Newton method took seconds on these examples.

\paragraph{Radial networks.} We also tested tree networks with $3$ to $7$ areas in which each area measures each of its incident tie-line flows separately (10 networks per case). At $h=0.1$\,s the best assignment of each line to only one end gave a median cost increase of about $5$ to $6\%$ over the full design, with no clear decrease as $N$ grew. Using net flows alone gave a median loss below $0.1\%$ in these tests.

\section{Background from topology and real algebraic geometry}\label{sec:background}

This section collects the background for the topological criterion, with proofs where they are short.

\subsection{Topology}

All sets are subsets of some $\R^n$ with the usual topology.

\begin{definition}
Let $M,N$ be sets.
\begin{enumerate}
\item A \emph{homotopy} between continuous maps $f,g:M\to N$ is a continuous $H:M\times[0,1]\to N$ with $H(\cdot,0)=f$ and $H(\cdot,1)=g$. We then write $f\simeq g$.
\item $M$ and $N$ are \emph{homotopy equivalent}, written $M\simeq N$, if there are continuous $f:M\to N$ and $g:N\to M$ with $g\circ f\simeq\mathrm{id}_M$ and $f\circ g\simeq\mathrm{id}_N$. Each of $f$ and $g$ is then called a \emph{homotopy equivalence}.
\item $M$ is \emph{contractible} if $M$ is homotopy equivalent to a single point. Equivalently, there is $x_0\in M$ and a homotopy $H:M\times[0,1]\to M$ with $H(x,0)=x$ and $H(x,1)=x_0$.
\end{enumerate}
\end{definition}

Homeomorphic sets are homotopy equivalent, and homotopy equivalence is transitive: compose the maps and the homotopies.

\begin{lemma}\label{lem:topo}\leavevmode
\begin{enumerate}
\item Every nonempty convex set is contractible.
\item A set homotopy equivalent to a contractible set is contractible.
\item A contractible set is path connected.
\end{enumerate}
\end{lemma}
\begin{proof}
(1) Fix $x_0\in M$ and use $H(x,t)=(1-t)x+tx_0$, which stays in $M$ by convexity. (2) If $M\simeq N$ and $N\simeq\{\text{pt}\}$, then $M\simeq\{\text{pt}\}$ by transitivity. (3) For each $x$, $t\mapsto H(x,t)$ is a path from $x$ to $x_0$.
\end{proof}

\begin{lemma}[Circles and holes]\label{fact:circle}
Let $S^1$ be the unit circle.
\begin{enumerate}[label=(\alph*)]
\item There is no continuous $H:S^1\times[0,1]\to S^1$ with $H(z,0)=z$ and $H(z,1)$ constant.
\item If there are continuous maps $\iota:S^1\to M$ and $\kappa:M\to S^1$ with $\kappa(\iota(z))=z$ for all $z$, then $M$ is not contractible.
\item An open annulus $\{x\in\R^2:r_1<|x|<r_2\}$ with $0\le r_1<r_2$ is not contractible.
\end{enumerate}
\end{lemma}
\begin{proof}
(a) Suppose that $H$ exists. Write $H(e^{i\varphi},t)=e^{i\alpha(\varphi,t)}$ with a continuous angle $\alpha$ on $[0,2\pi]\times[0,1]$. To construct it, use uniform continuity to subdivide the rectangle into a finite grid so that each closed cell maps into an open semicircle. Take a continuous angle on the first cell and proceed row by row from left to right. Each subsequent cell meets the preceding union along one edge or two adjacent edges. This intersection is connected, so the new angle differs from the existing one there by a constant multiple of $2\pi$. Subtract that multiple and glue. This gives the required continuous angle. For each $t$, $\alpha(2\pi,t)-\alpha(0,t)$ is an integer multiple of $2\pi$. It is continuous in $t$, hence constant. But it is $2\pi$ for $t=0$ and $0$ for $t=1$. (b) If $H_M$ contracts $M$ to a point, then $H(z,t)=\kappa(H_M(\iota(z),t))$ contradicts (a). (c) Use $\iota(z)=rz$ with $r_1<r<r_2$ and $\kappa(x)=x/|x|$ in (b).
\end{proof}

\begin{lemma}[Continuous weights]\label{lem:partition}
Let $M\subseteq\R^n$ be covered by sets $U_\alpha$ that are open in $M$. There are countably many continuous functions $\phi_i:M\to[0,1]$, each of which vanishes outside some $U_{\alpha_i}$, such that $\sum_i\phi_i=1$ and every point of $M$ has a neighbourhood in which only finitely many $\phi_i$ are not zero.
\end{lemma}
\begin{proof}
Every point of $M$ has a ball with rational centre and radius that contains it and whose intersection with $M$ lies in some $U_\alpha$. There are countably many such balls, so countably many of the $U_\alpha$ cover $M$; call them $U_1,U_2,\dots$. Let $f_i(x)=\min\{1,\mathrm{dist}(x,M\setminus U_i)\}$ (and $f_i=1$ if $U_i=M$). This is continuous, and $f_i(x)>0$ exactly for $x\in U_i$. Put
\[
g_i(x)=\max\bigl\{0,\ f_i(x)-i\max_{j<i}f_j(x)\bigr\},\qquad g_1=f_1 .
\]
If $i$ is the first index with $f_i(x)>0$, then $g_i(x)=f_i(x)>0$. If $f_j(x_0)=2\delta>0$, then $f_j>\delta$ near $x_0$, and there $g_i=0$ for all $i>j$ with $i\delta\ge1$. So near each point only finitely many $g_i$ are not zero, and $\phi_i=g_i/\sum_kg_k$ has all the properties.
\end{proof}

\begin{fact}\label{fact:planar}
A nonempty open subset of $\R^2$ is contractible exactly when it is connected and every loop in it contracts to a point in the set. A proper simply connected domain is homeomorphic to the open disk by the Riemann mapping theorem. For the whole plane use $x\mapsto x/(1+|x|)$.
\end{fact}

Fact~\ref{fact:planar} gives a good picture to keep in mind: \emph{contractible means ``one piece, no holes''}. In higher dimensions there are other kinds of holes (for example the hollow inside a spherical shell), but this picture is enough for all examples in this paper.

\begin{example}[Which sets are contractible?]\label{ex:gallery}
The following table lists simple sets. The last column gives the reason.
\begin{center}\small
\begin{tabular}{@{}p{6cm}lp{6cm}@{}}\toprule
set & contractible? & reason\\\midrule
an open ball, a half-space, $\R^n$ & yes & convex (Lemma~\ref{lem:topo})\\
the cross $\{|x_1|<1\}\cup\{|x_2|<1\}\subseteq\R^2$ & yes & star-shaped: $H(x,t)=(1-t)x$ stays inside\\
annulus minus a slit, $\{1<|x|<2\}\setminus\{x_2=0,\ x_1>0\}$ & yes & polar coordinates map it onto the rectangle $(1,2)\times(0,2\pi)$\\
two intervals $(-2,-1)\cup(1,2)$ & no & not path connected (Lemma~\ref{lem:topo}(3))\\
the annulus $\{1<|x|<2\}$ & no & a hole (Lemma~\ref{fact:circle})\\
the punctured plane $\R^2\setminus\{0\}$ & no & homotopy equivalent to the annulus\\
$GL_n(\R)$, invertible matrices & no & two pieces, $\det>0$ and $\det<0$\\
the set of Schur $n\times n$ matrices & yes & star-shaped (Example~\ref{ex:schurstar})\\\bottomrule
\end{tabular}
\end{center}
The cross and the slit annulus show that contractible sets need not be convex. For the punctured plane, the inclusion of the annulus $\{1<|x|<2\}$ and the map $x\mapsto\tfrac32x/|x|$ are inverse up to homotopy: $H(x,t)=(1-t)x+t\tfrac32x/|x|$ never passes through $0$. For $GL_n$, $\det$ is continuous and never zero, so no path joins a matrix with $\det>0$ to one with $\det<0$.
\end{example}

\subsection{Semialgebraic sets and functions}

A \emph{semialgebraic set} is a finite union of sets of the form $\{x\in\R^n:p_1(x)=0,\ q_1(x)>0,\dots,q_r(x)>0\}$ with polynomials $p_1,q_j$. A map is semialgebraic if its graph is. Examples: solution sets of LMIs; the set of Schur matrices (by Fact~\ref{fact:quant} below, since it is described by ``all roots of the characteristic polynomial lie in the unit disk'').

\begin{fact}[Tarski--Seidenberg~\cite{BCR98}]\label{fact:quant}
Any set defined by a formula built from polynomial equations and inequalities using ``and'', ``or'', ``not'', and quantifiers $\exists$, $\forall$ over real variables is semialgebraic. In particular, projections of semialgebraic sets are semialgebraic.
\end{fact}

A \emph{Nash function} is a semialgebraic function that is also real-analytic, for example $x\mapsto x/\sqrt{1-|x|^2}$ on the unit ball. A \emph{Nash diffeomorphism} is a bijection that is Nash and has a Nash inverse.

\section{The standard steps in detail}\label{sec:setting}

\subsection{Problems and solution sets}

A \emph{problem} is a continuous map $F:V\to\Sym^m$ defined on an open set $V\subseteq\R^n$. Its \emph{solution set} is
\[
\Sol(F)=\{x\in V:F(x)\succ0\}.
\]
It is open, because the set of positive definite matrices is open and $F$ is continuous. The problem is an \emph{LMI} if $V=\R^n$ and $F$ is affine, $F(x)=F_0+\sum_ix_iF_i$; its solution set is then convex. For state feedback, $x=(K,P)$, $V=\R^{m\times n}\times\{P\succ0\}$, and $F(K,P)=P-(A+BK)P(A+BK)^T$.

\subsection{The four operations}\label{sec:ops}

We allow the following operations and their reverses.

\begin{enumerate}
\item[(C)] \textbf{Congruence.} Replace $F$ by $T^TFT$, where $T:V\to\R^{m\times m}$ is continuous and $T(x)$ is invertible for every $x$. By Lemma~\ref{lem:cong} the solution set does not change.
\item[(S)] \textbf{Schur complement.} Replace the inequality $\left[\begin{smallmatrix}Q&S\\S^T&R\end{smallmatrix}\right]\succ0$ by the pair $R\succ0$, $Q-SR^{-1}S^T\succ0$, or the reverse. Evaluate the inverse only on the open subdomain $R\succ0$. By Lemma~\ref{lem:schur} the solution set does not change. (Two inequalities $F_1\succ0$, $F_2\succ0$ are the same as one block-diagonal inequality.)
\item[(V)] \textbf{Change of variables.} Replace $\Sol(F)$ by $\phi(\Sol(F))$, where $\phi$ is a homeomorphism from $\Sol(F)$ onto its image (continuous, one-to-one, with continuous inverse) and the image is again an open subset of a Euclidean space. By definition the target may be any problem with this solution set. No ambient extension of $\phi$ is required. We will later restrict $\phi$ to be semialgebraic, Nash, or rational.
\item[(E)] \textbf{Slack variables.} Replace $F(x)$ by a problem $G(x,w)$, with extra variables $w\in\R^k$, such that
\begin{enumerate}
\item $G$ is defined on $V\times\R^k$ (more generally, on an open set such that, for each $x$, the set of all $w$ with $(x,w)$ in the domain is convex), and for each fixed $x$, $G(x,w)$ is affine in $w$, and
\item $x\in\Sol(F)$ if and only if $G(x,w)\succ0$ for some $w$.
\end{enumerate}
The reverse operation eliminates $w$.
\end{enumerate}

\begin{example}[State feedback, revisited]\label{ex:sfsteps}
The derivation in the introduction uses only these operations. Start with the problem in $K$ alone: $\Sol=\{K:A+BK\text{ Schur}\}$. (E) adds $P$: by Lemma~\ref{fact:lyap}, $K$ is stabilizing if and only if $G(K,P)=\mathrm{diag}(P,\ P-(A+BK)P(A+BK)^T)\succ0$ for some $P$, and $G$ is affine in $P$ for fixed $K$. (V) is $(K,P)\mapsto(Y,P)=(KP,P)$, with inverse $(Y,P)\mapsto(YP^{-1},P)$. (S) produces the LMI~\eqref{eq:sflmi}.
\end{example}

Operation (E) covers Lyapunov matrices, Finsler multipliers, the extra variable of the projection lemma, S-procedure multipliers and the multiplier in the KYP lemma, whenever the step is an equivalence. Steps that only give a sufficient condition are not included. Affinity in $w$ on convex domain fibres ensures convexity of the feasible fibres. The homotopy argument needs only this latter convexity and openness of the lift.

\begin{definition}
A problem is \emph{reachable from an LMI} if a finite sequence of operations (C), (S), (V), (E) and their reverses turns it into an LMI.
\end{definition}

\begin{definition}\label{def:semialg}
A sequence of operations is \emph{semialgebraic} if all functions $G$ in the steps (E) and all homeomorphisms $\phi$ in the steps (V) are semialgebraic. The domain is part of each map, including when the step is traversed in reverse.
\end{definition}

The definition of reachability allows arbitrary continuous functions. This makes the negative results strong: a problem that is not reachable cannot be handled even with very complicated changes of variables. Many familiar steps use polynomials, inverses and square roots, so they are semialgebraic, and Definition~\ref{def:semialg} describes them better. The difference matters for switched systems (Appendix~\ref{sec:switch}).

\begin{remark}[Only the solution set matters]\label{rem:noinfo}
Suppose $F_1$ and $F_2$ have the same open solution set $M$. By (V) with $\phi=\mathrm{id}_M$ we can pass directly between the problems. In particular we can use the scalar $1$ on $M$. For matrices of equal size, $T=F_1^{-1/2}F_2^{1/2}$ gives $T^TF_1T=F_2$ on $M$, but need not extend as an invertible matrix to the original domain. For example, take
\[
V=\R,\qquad F_1(x)=x,\qquad F_2(x)=x^3,\qquad M=(0,\infty).
\]
Even after padding both sides with identity blocks, congruence on $V$ would imply $\det(T(x))^2=x^2$ for $x\ne0$. Continuity forces $\det T(0)=0$, contradicting (C). The equivalence rests on the scope of (V).
\end{remark}

\section{Details on the topological criterion}\label{sec:topo}

\subsection{Every operation preserves homotopy type}

For the projection step we spell out the local-section argument of stable equivalence~\cite[Sec.~5.3]{Boege22}. Openness of the graph ensures that a single slack remains admissible nearby. When the graph is semialgebraic the continuous section can even be chosen semialgebraic by~\cite[Thm.~2.2]{ST17}, since an open graph defines a lower semicontinuous correspondence with convex values.

The key step is operation (E). We first show that one can choose the slack variable continuously.

\begin{lemma}[Continuous choice of slack]\label{lem:section}
Let $M\subseteq\R^n$ and let $\tilde M\subseteq M\times\R^k$ be an open subset of $\R^{n+k}$ such that, for each $x\in M$, the fibre $\tilde M_x=\{w:(x,w)\in\tilde M\}$ is nonempty and convex. Then there is a continuous $s:M\to\R^k$ with $(x,s(x))\in\tilde M$ for all $x\in M$.
\end{lemma}
\begin{proof}
\emph{Step 1: local choices.} For each $x_0\in M$ pick $w_{x_0}\in\tilde M_{x_0}$. Since $\tilde M$ is open and contains $(x_0,w_{x_0})$, there is an open neighbourhood $U_{x_0}$ of $x_0$ in $M$ with $(x,w_{x_0})\in\tilde M$ for all $x\in U_{x_0}$. So the constant $w_{x_0}$ is a valid choice near $x_0$.

\emph{Step 2: gluing.} The sets $U_{x_0}$ cover $M$. Let $\phi_i$ be the weights of Lemma~\ref{lem:partition} for this cover, where $\phi_i$ vanishes outside $U_{x_i}$. Define
\[
s(x)=\sum_i\phi_i(x)\,w_{x_i}.
\]
Near each point this is a finite sum of continuous functions, so $s$ is continuous.

\emph{Step 3: validity.} Fix $x$. Every $i$ with $\phi_i(x)>0$ has $x\in U_{x_i}$, so $w_{x_i}\in\tilde M_x$. Thus $s(x)$ is a convex combination of points of the convex set $\tilde M_x$, and so $s(x)\in\tilde M_x$.
\end{proof}

\begin{proof}[Proof of Lemma~\ref{lem:proj}]
Let $s$ be as in Lemma~\ref{lem:section} and define $\sigma:M\to\tilde M$ by $\sigma(x)=(x,s(x))$. Let $\pi:\tilde M\to M$ be the projection. Then $\pi\circ\sigma=\mathrm{id}_M$. For the other composition, define
\[
H((x,w),t)=\bigl(x,\ (1-t)w+t\,s(x)\bigr),\qquad t\in[0,1].
\]
Both $w$ and $s(x)$ lie in the convex set $\tilde M_x$, so $H$ stays in $\tilde M$. It is continuous, $H(\cdot,0)=\mathrm{id}_{\tilde M}$ and $H(\cdot,1)=\sigma\circ\pi$. So $\sigma\circ\pi\simeq\mathrm{id}_{\tilde M}$, and $\pi$ is a homotopy equivalence.
\end{proof}

\begin{proof}[Proof of Theorem~\ref{thm:inv}]
It suffices to check one operation at a time, because homotopy equivalence is transitive. (C) and (S) do not change the solution set (Lemmas~\ref{lem:cong} and~\ref{lem:schur}). (V) replaces it by a homeomorphic set. For (E), let $M=\Sol(F)$ and $\tilde M=\Sol(G)$. Then:
\begin{itemize}
\item $\tilde M$ is open, because $G$ is continuous and the inequality is strict;
\item $\tilde M_x$ is nonempty for $x\in M$, by property (b) of (E);
\item $\tilde M_x=\{w:G(x,w)\succ0\}$ is convex, because the domain fibre is convex and $G(x,\cdot)$ is affine: if $G(x,w_1)\succ0$ and $G(x,w_2)\succ0$, then $(1-t)w_1+tw_2$ lies in the domain fibre and $G(x,(1-t)w_1+tw_2)=(1-t)G(x,w_1)+tG(x,w_2)\succ0$.
\end{itemize}
By Lemma~\ref{lem:proj}, $\tilde M\simeq M$. Finally, the solution set of an LMI is convex, hence empty or contractible (Lemma~\ref{lem:topo}(1)). By Lemma~\ref{lem:topo}(2), every set homotopy equivalent to it is empty or contractible.
\end{proof}

\begin{corollary}[A simple test]\label{cor:test}
If the solution set of a problem is nonempty and not path connected, or is homotopy equivalent to an annulus, the problem is not reachable from an LMI.
\end{corollary}
\begin{proof}
By Theorem~\ref{thm:inv}, the solution set would have to be contractible. In the first case this contradicts Lemma~\ref{lem:topo}(3). In the second case it contradicts Lemma~\ref{lem:topo}(2) and Lemma~\ref{fact:circle}(c).
\end{proof}

\begin{example}[The theorem at work for state feedback]\label{ex:sfchain}
For state feedback (Example~\ref{ex:sfsteps}), Theorem~\ref{thm:inv} follows the chain
\[
\{K\text{ stabilizing}\}\ \overset{\text{(E)}}{\simeq}\ \{(K,P):P\succ0,\ \eqref{eq:sfbilin}\}\ \overset{\text{(V)}}{\cong}\ \{(Y,P):\eqref{eq:sflmi}\}.
\]
The first step is Lemma~\ref{lem:proj}: for each stabilizing $K$, the set of valid $P$ is convex, since it is cut out by inequalities affine in $P$. The last set is convex. So the set of stabilizing $K$ is empty or contractible, without any computation on eigenvalues.
\end{example}

\begin{figure}[t]\centering
\begin{tikzpicture}[box/.style={draw,rounded corners,align=center,inner sep=4pt,font=\footnotesize},>={Stealth}]
\node[box](a){stabilizing $K$\\ (can be nonconvex)};
\node[box,right=1.24cm of a](b){pairs $(K,P)$\\ $P\succ0,\ P-XPX^T\succ0$};
\node[box,right=1.21cm of b](c){pairs $(Y,P)$\\ $Y=KP$};
\node[box,right=1.21cm of c](d){LMI~\eqref{eq:sflmi}\\ (convex)};
\draw[->](a)--node[above,font=\footnotesize,align=center]{(E)\\[-1pt] add $P$}(b);
\draw[->](b)--node[above,font=\footnotesize]{(V)}(c);
\draw[->](c)--node[above,font=\footnotesize]{(S)}(d);
\node[below=0.15cm of b,font=\footnotesize,text=gray]{convex fibres in $P$};
\node[below=0.15cm of c,font=\footnotesize,text=gray]{homeomorphic};
\end{tikzpicture}
\caption{The state-feedback chain of Example~\ref{ex:sfchain}. Each arrow preserves homotopy type (Theorem~\ref{thm:inv}), so the set on the left has the shape of the convex set on the right: empty or contractible.}\label{fig:chain}
\end{figure}
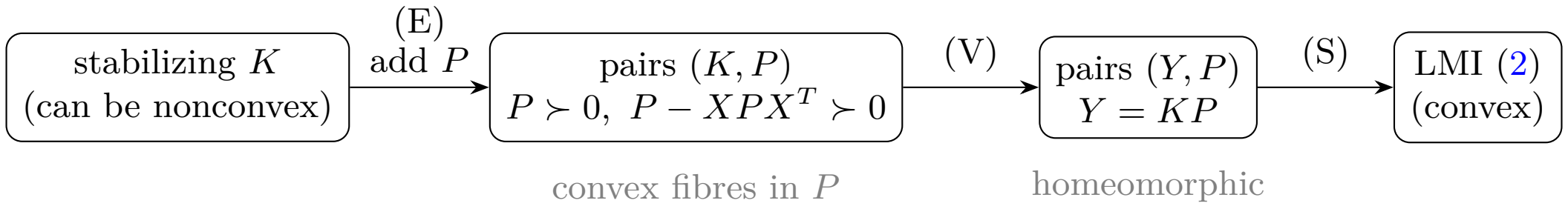

\begin{example}[What can fail without convex slack fibres]\label{ex:nonaffine}
Let $F(x)=1$ on $\R$, so $\Sol(F)=\R$, and let $G(x,w)=w^2-1$. Then $x\in\Sol(F)$ if and only if $G(x,w)>0$ for some $w$, so $G$ satisfies property (b) of (E) but not property (a). The lifted set $\Sol(G)=\R\times\bigl((-\infty,-1)\cup(1,\infty)\bigr)$ has two pieces, while $\Sol(F)$ has one. The two components of each feasible fibre prevent the interpolation in Lemma~\ref{lem:proj}. A nonlinear formulation with convex feasible fibres would still satisfy that lemma.
\end{example}

\subsection{Every contractible problem can be reached}

We first treat a common special case with an elementary, explicit map.

\begin{proposition}[Star-shaped sets]\label{prop:star}
Let $M\subseteq\R^n$ be nonempty, open and star-shaped about $0$, meaning $tx\in M$ whenever $x\in M$ and $t\in[0,1]$. For a unit vector $u$, let $\rho(u)=\sup\{r\ge0:ru\in M\}\in(0,\infty]$, and assume that $u\mapsto1/\rho(u)$ is continuous (with $1/\infty=0$). Then
\[
\phi(x)=\frac{x}{1-|x|/\rho(x/|x|)}\quad(x\neq0),\qquad\phi(0)=0,
\]
is a homeomorphism from $M$ onto $\R^n$. Hence $M$ is reachable from the LMI $1>0$ by a single change of variables. If $M$ is semialgebraic, $\phi$ is semialgebraic.
\end{proposition}
\begin{proof}
\emph{Description of $M$.} Since $M$ is open, $0\in M$ has a ball around it in $M$, so $\rho(u)>0$. We claim $M=\{ru:u\text{ unit},\ 0\le r<\rho(u)\}$. If $ru\in M$, then since $M$ is open, $r'u\in M$ for some $r'>r$, so $r<\rho(u)$. Conversely, if $r<\rho(u)$, there is $r'>r$ with $r'u\in M$, and then $ru=(r/r')r'u\in M$ by star-shapedness.

\emph{Bijectivity.} Write $x=ru$. Then $\phi(x)=s\,u$ with $s=r/(1-r/\rho(u))$. For fixed $u$, the map $r\mapsto r/(1-r/\rho)$ is continuous and strictly increasing from $[0,\rho)$ onto $[0,\infty)$, with inverse $s\mapsto s/(1+s/\rho)$. So $\phi$ maps the ray segment $\{ru:0\le r<\rho(u)\}$ bijectively onto the full ray $\{su:s\ge0\}$, and $\phi$ is a bijection $M\to\R^n$ with inverse
\[
\psi(y)=\frac{y}{1+|y|/\rho(y/|y|)}\quad(y\neq0),\qquad\psi(0)=0.
\]

\emph{Continuity.} Away from $0$, $\phi$ and $\psi$ are built from continuous functions ($x\mapsto|x|$, $x\mapsto x/|x|$, and $1/\rho$). At $0$: $1/\rho$ is continuous on the compact unit sphere, hence bounded by some $c>0$. For $|x|\le1/(2c)$ we have $|x|/\rho\le1/2$, so $|\phi(x)|\le2|x|\to0$. Also $|\psi(y)|\le|y|$. So both are continuous at $0$.

\emph{Reachability.} Using $\phi$ as (V) maps $M$ onto $\R^n$, the solution set of the LMI $1>0$. If $M$ is semialgebraic, $1/\rho$ (zero on unbounded rays) is semialgebraic by Fact~\ref{fact:quant}, and hence so is $\phi$.
\end{proof}

\begin{example}[Schur matrices]\label{ex:schurstar}
The set $M$ of Schur $n\times n$ matrices is star-shaped about $0$, since the eigenvalues of $tX$ are $t$ times those of $X$. For a unit matrix $U$, $\rho(U)=1/r(U)$, where $r(U)$ is the spectral radius, so $1/\rho=r$ is continuous. (If $r(U)=0$, then $1/\rho(U)=0$.) By Proposition~\ref{prop:star}, $M$ is homeomorphic to $\R^{n^2}$ by an explicit semialgebraic map. In particular, the stabilizing set of state feedback with $B=I$ is reachable even without the $Y=KP$ trick.
\end{example}

Not every contractible set is star-shaped. The general case is Theorem~\ref{thm:nash}, which needs deep tools from topology. With the background above it can be stated as follows: $M\times\R^k$ is Nash diffeomorphic to $\R^{n+k}$ whenever $M\subseteq\R^n$ is a contractible open semialgebraic set, $k\ge1$ and $n+k\ge6$.

\emph{The idea in plain words.} We attach a boundary to $M\times\R^k$, so that it becomes a compact body $W$. If the body is contractible and its boundary surface has no holes that a loop could detect, a deep theorem says that the body is a ball. The interior of a ball is $\R^{n+k}$. The extra factor $\R^k$ is what makes the boundary simple. The terms are: a \emph{compact manifold with boundary} is a compact set that looks locally like a half-space; a \emph{collar} is a neighbourhood of the boundary of the form $\partial W\times[0,1)$; a set is \emph{simply connected} if it is path connected and every closed loop in it can be shrunk to a point; and $H_i$, $H^i$ denote the usual homology and cohomology groups with integer coefficients, which vanish for $i\ge1$ if the set is contractible.

Here are the five facts used in the compactification argument. Remark~\ref{rem:sources} gives a shorter proof.

\begin{fact}\label{fact:deep}\leavevmode
\begin{enumerate}
\item[(N1)] Every affine Nash manifold (for example, an open semialgebraic subset of $\R^N$) is Nash diffeomorphic to the interior of a compact Nash manifold with boundary~\cite[Theorem~1]{Shi83},~\cite[\S2]{Cos},~\cite{Shi87}.
\item[(N2)] (Stallings~\cite[Prop.~2.4]{Sta62}) If $X$ and $Y$ are contractible smooth manifolds without boundary, neither a point, and $\dim X+\dim Y>3$, then $X\times Y$ is simply connected at infinity: every compact set is contained in a compact set whose complement is connected and simply connected.
\item[(N3)] (Lefschetz duality) If $W$ is a compact orientable $N$-manifold with boundary, then with integer coefficients $H_1(W,\partial W)\cong H^{N-1}(W)$.
\item[(N4)] (h-cobordism theorem~\cite{Mil65}) A compact contractible smooth manifold of dimension $N\ge6$ whose boundary is simply connected is diffeomorphic to the closed ball $D^N$.
\item[(N5)] (Shiota~\cite[Thm.~VI.2.2]{Shi87}, quoted in~\cite[Thm.~5.3]{Dem09}) If two compact Nash manifolds with boundary are $C^1$-diffeomorphic, their interiors are Nash diffeomorphic.
\end{enumerate}
\end{fact}

\begin{proof}[Proof of Theorem~\ref{thm:nash}]
Let $N=n+k$ and $M_k=M\times\R^k$. It is an open semialgebraic subset of $\R^N$, hence a Nash manifold, and it is contractible (shrink each factor). The labels (N1)--(N5) refer to Fact~\ref{fact:deep}.

\emph{Step 1 (compactify).} By (N1), $M_k$ is Nash diffeomorphic to $\operatorname{int}W$ for a compact Nash manifold $W$ with boundary. Near $\partial W$, $W$ looks like $\partial W\times[0,1)$ (a collar), and pushing along the collar shows $W\simeq\operatorname{int}W$. So $W$ is contractible (Lemma~\ref{lem:topo}(2)).

\emph{Step 2 ($\partial W$ is connected).} The boundary is nonempty because $\operatorname{int}W\cong M_k$ is noncompact. Also $W$ is orientable, being contractible. By (N3) and contractibility, $H_1(W,\partial W)\cong H^{N-1}(W)=0$ (as $N-1\ge1$). The exact sequence of the pair $(W,\partial W)$ contains $H_1(W,\partial W)\to\tilde H_0(\partial W)\to\tilde H_0(W)$, whose outer terms are zero. So $\tilde H_0(\partial W)=0$; that is, $\partial W$ is connected.

\emph{Step 3 ($\partial W$ is simply connected).} $M_k=M_{k-1}\times\R$, both factors contractible and not points, of total dimension $N>3$. By (N2), $M_k$, and hence $\operatorname{int}W$, is simply connected at infinity. Identify a collar of $\partial W$ with $\partial W\times[0,\varepsilon)$ and let $C=W\setminus(\partial W\times[0,\varepsilon))$, a compact subset of $\operatorname{int}W$. Choose a compact $D\supseteq C$ in $\operatorname{int}W$ as in (N2), so that $\operatorname{int}W\setminus D$ is connected and simply connected, and choose $\delta>0$ with $(\partial W\times(0,\delta])\cap D=\emptyset$. A loop in $\partial W\times\{\delta\}$ is null-homotopic in $\operatorname{int}W\setminus D$, which lies in $\partial W\times(0,\varepsilon)$. Projecting this null-homotopy to $\partial W$ shows that the loop is null-homotopic in $\partial W$. With Step 2, $\pi_1(\partial W)=1$.

\emph{Step 4 (identify $W$).} By (N4), $W$ is diffeomorphic to $D^N$.

\emph{Step 5 (make it Nash).} By (N5), $\operatorname{int}W$ is Nash diffeomorphic to $\operatorname{int}D^N$, the open unit ball, which is Nash diffeomorphic to $\R^N$ via $x\mapsto x/\sqrt{1-|x|^2}$. Composing, $M_k$ is Nash diffeomorphic to $\R^N$.

\emph{Reachability.} By the identity in (V), use the constant $1$ on $M$ (Remark~\ref{rem:noinfo}). Add $w\in\R^k$ by (E) with $G=1$ on $M_k$, and use the Nash diffeomorphism as (V) with target $1>0$ on $\R^N$. For an empty solution set use (V) with target $-1>0$ directly.
\end{proof}

\begin{proof}[Proof of Corollary~\ref{cor:semialg}]
(Only if) The solution set is empty or contractible by Theorem~\ref{thm:inv}. To see that it is semialgebraic, follow the sequence from the LMI to the problem. The solution set of an LMI is semialgebraic (Fact~\ref{fact:quant}). (C) and (S) do not change the solution set (Lemmas~\ref{lem:cong} and~\ref{lem:schur}). (V), in either direction, replaces it by its image or preimage under a semialgebraic map, which is semialgebraic by Fact~\ref{fact:quant}. Adding a slack variable leads to $\Sol(G)$ with $G$ semialgebraic, which is a semialgebraic set (Fact~\ref{fact:quant}). Eliminating a slack variable is a projection, and projections of semialgebraic sets are semialgebraic (Fact~\ref{fact:quant}).

(If) Let $M=\Sol(F)$ be semialgebraic; it is open. If $M$ is empty, it is the solution set of the LMI $-1>0$. If $M$ is contractible, replace $F$ on $M$ by the constant $1$, using the identity in (V) and Remark~\ref{rem:noinfo}. Then Theorem~\ref{thm:nash} applies, and its two steps are semialgebraic: the slack step uses $G=1$ on $M\times\R^k$, and a Nash diffeomorphism is semialgebraic.
\end{proof}

\begin{remark}[A direct proof and sources]\label{rem:sources}
Write $M_k=(M\times\R^{k-1})\times\R$. These two smooth manifolds without boundary are contractible and have positive dimensions summing to $N\ge6$. Stallings~\cite[Corollary~5.3]{Sta62} gives a smooth diffeomorphism with $\R^N$. Apply Shiota~\cite[Corollary~3]{Shi83} with first Nash manifold $\R^N$ and second $M_k$. Every compact subset of $\R^N$ is contained in a closed ball with simply connected complement. The dimension and end conditions therefore hold, yielding a Nash diffeomorphism. For the longer proof above, (N5) is also recorded in~\cite[Theorem~5.3]{Dem09}.
\end{remark}

\begin{remark}[A limitation of a single rational change]\label{rem:rational}
There is no bijection $\phi:(-1,1)\times\R^k\to\R^{k+1}$ given by rational functions with a rational inverse $\psi$, for any $k\ge0$. The identity $\psi(\phi(x))=x$ holds on the open slab and hence as a rational identity after clearing denominators. Choose a point with first coordinate larger than $1$ avoiding the zeros of the finitely many nonzero denominators in this composition. The same identity then places that point in the image of $\psi$, a contradiction. This only rules out a direct map to the full space. Indeed $(-1,1)$ itself has the LMI $\left[\begin{smallmatrix}1&x\\x&1\end{smallmatrix}\right]\succ0$. The next construction exploits the freedom in the domains of (E).
\end{remark}

\subsection{Symmetries}

Sometimes the solution set is not contractible only because of a symmetry. The following variant of Theorem~\ref{thm:inv} handles this.

\begin{corollary}[Invariance up to a symmetry]\label{cor:sym}
If $\Sol(F)$ is reachable by (C), (S), (V), (E) from $G\times\Sol(L)$, where $L$ is an LMI with nonempty solution set and $G\subseteq\R^p$ is open, then $\Sol(F)$ is homotopy equivalent to $G$.
\end{corollary}
\begin{proof}
By the proof of Theorem~\ref{thm:inv}, $\Sol(F)\simeq G\times\Sol(L)$. Since $\Sol(L)$ is convex and nonempty, fix $y_0\in\Sol(L)$. The homotopy $((g,y),t)\mapsto(g,(1-t)y+ty_0)$ shows $G\times\Sol(L)\simeq G$.
\end{proof}

Without restrictions on $G$ this says nothing: two disjoint intervals are homeomorphic to $G=(-2,-1)\cup(1,2)$, and one free slack variable turns this into $G\times\R=G\times\Sol(L)$ with $L$ the LMI $1>0$. In applications $G$ must come from a genuine symmetry of the problem, such as the choice of controller coordinates (Example~\ref{ex:dof}).

\subsection{Rational coordinate changes with general slack domains}
\begin{proposition}\label{prop:rationaltube}
Consider semialgebraic sequences in the sense of Definition~\ref{def:semialg}. Require (V) to use rational maps with rational inverses defined throughout their respective feasible sets. The lifted map $G$ in (E) remains semialgebraic on a general open semialgebraic domain with convex slack fibres. Under these rules the criterion in Corollary~\ref{cor:semialg} still holds. In fact the only changes of coordinates needed are identities and a permutation.
\end{proposition}
\begin{proof}
Necessity is unchanged, and the empty case uses the identity on the empty set. Suppose $M$ is nonempty, open, contractible and semialgebraic. Choose $k\ge1$ with $d=n+k\ge6$. Write $U=M\times\R^k$ and take a Nash diffeomorphism $f:U\to\R^d$ with inverse $g$ by Theorem~\ref{thm:nash}. We will use $f$ only to define a domain. Put $F_y(x)=|f(x)-y|^2$.

\emph{Small sublevel sets in $x$.} For each $R\ge0$, there is a common $a>0$ such that for every $|y|\le R$ and $0<t<a$ the set
\[
S(y,t)=\{x\in U:F_y(x)<t\}
\]
is convex. Indeed $\nabla_x^2F_y(g(y))=2Df(g(y))^TDf(g(y))\succ0$. By continuity and compactness of the graph of $g$ over the closed radius-$R$ ball, there is a common $\delta>0$ such that $B(g(y),\delta)\subset U$ and this Hessian remains positive definite throughout that ball for each such $y$. Uniform continuity of $g$ on the closed radius-$(R+1)$ ball gives $0<a\le1$ with $|g(z)-g(y)|<\delta$ whenever $|y|\le R$ and $|z-y|<\sqrt a$. Taking $z=f(x)$ shows that $S(y,t)$ is contained in the ball where $F_y$ is convex, as required.

\emph{A common semialgebraic bound.} Let $b(R)$ be the supremum of all $a\in(0,1]$ with the preceding convexity property. It is positive, nonincreasing and semialgebraic. Indeed, convexity is expressed by quantifying over two points and their interpolation parameter, and the least-upper-bound property is also a formula over the reals (Fact~\ref{fact:quant}). We claim that some integer $q\ge1$ and $\varepsilon>0$ give
\[
0<h(y):=\varepsilon(1+|y|^2)^{-q}<b(|y|)\qquad(y\in\R^d).
\]
To see this, partition the graph of $b$ into finitely many sign conditions on nonzero polynomials. Each nonempty part requires a polynomial equality, since strict signs alone define an open set and the graph has empty interior. A product of these polynomials vanishes on the graph. Remove all factors of the second variable, using $b>0$, to get $\sum_{j=0}^\ell a_j(R)b(R)^j=0$ with polynomial coefficients and $a_0$ not identically zero. For all large $R$,
\[
 b(R)\ \ge\ \frac{|a_0(R)|}{\sum_{j=1}^\ell|a_j(R)|}.
\]
Here $b\le1$, and the denominator is eventually positive. The right side is bounded below by a positive constant times $(1+R)^{-m}$ for some nonnegative integer $m$, by the leading terms. Choose $2q>m$ and then take $\varepsilon$ small enough, using monotonicity and positivity on bounded intervals.

\emph{Two convex projections.} Decrease $\varepsilon$ further so that $\|\nabla^2 h(y)\|_2<2$ everywhere. This is possible since the second derivatives of $(1+|y|^2)^{-q}$ are bounded. The open semialgebraic domain
\[
 W=\{(x,y)\in U\times\R^d:F_y(x)<h(y)\}
\]
has convex $x$-sections by the bound just proved. Its $y$-sections are convex since the Hessian in $y$ of $F_y(x)-h(y)$ is $2I-\nabla^2h(y)\succ0$. Both projections are onto their respective factors because $(x,f(x))$ and $(g(y),y)$ belong to $W$.

Use (V) to take the constant $1$ on $M$, then (E) to pass to $U$ and again to the constant $1$ on $W$ with slack $y$. Swap $x,y$ by (V), and use the reverse of (E) with slack $x$ to reach $1>0$ on $\R^d$. The constant matrix is affine in either slack variable. The complexity of $f$ is carried by the domain of (E), so this is an existence result and supplies no algorithm for finding a tractable lift from plant matrices.
\end{proof}

\section{Details on design for one plant}\label{sec:control}

Throughout, systems are in discrete time, and ``stabilizing'' means that the closed-loop matrix is Schur.

\subsection{State feedback}

\begin{example}[State feedback]\label{ex:sf}
By Example~\ref{ex:sfsteps}, state feedback is reachable from an LMI, so its stabilizing set is empty or contractible (as also shown in~\cite{BMM19a} for one input and in~\cite{BMM19b} in general). The stabilizing set need not be convex. Take $A=0$, $B=I_2$, $K_1=\left[\begin{smallmatrix}0&2\\0&0\end{smallmatrix}\right]$ and $K_2=K_1^T$. Both satisfy $K_i^2=0$, so both have only the eigenvalue $0$ and are stabilizing. Their midpoint $\left[\begin{smallmatrix}0&1\\1&0\end{smallmatrix}\right]$ has eigenvalues $\pm1$ and is not. So the change of variables cannot be avoided: an LMI in $K$ and additional variables would describe a convex set of gains $K$, because the projection of a convex set is convex.
\end{example}

\subsection{Static output feedback}

\begin{proof}[Proof of Theorem~\ref{thm:sof}]
(a) \emph{Case $n=1$.} The closed loop is the scalar $a+bKc$, and the condition $|a+bKc|<1$ defines a convex set of $K$, which is empty or contractible (Lemma~\ref{lem:topo}(1)).

\emph{Case $n=2$, $\rank B\le1$.} Write $B=bu^T$ with $b\in\R^2$, $u\in\R^m$ (if $B=0$, the set is all or nothing). Then $BKC=b\,v$ with the row vector $v=u^TKC$, which depends linearly on $K$. The trace $\tr(A+bv)=\tr A+vb$ is affine in $v$. The determinant is also affine in $v$: by Lemma~\ref{lem:det}, $\det(A+bv)=\det A+v\,\adj(A)\,b$. (This is Proposition~\ref{prop:rankone} for $n=2$.) So the three conditions of Lemma~\ref{lem:2x2} are linear inequalities in $K$, and the stabilizing set is convex, hence empty or contractible (Lemma~\ref{lem:topo}(1)).

\emph{Case $n=2$, $\rank C\le1$.} Same argument with $C=wc^T$.

\emph{Case $n=2$, $\rank B=\rank C=2$.} Then $B$ has a right inverse $B^+$ ($BB^+=I$) and $C$ has a left inverse $C^+$ ($C^+C=I$). The linear map $L(K)=BKC$ is onto $\R^{2\times2}$: any $X$ equals $L(B^+XC^+)$. So $K\mapsto A+BKC$ is an affine map onto $\R^{2\times2}$, and the stabilizing set is the preimage of the set of Schur $2\times2$ matrices. The map $(X,z)\mapsto B^+(X-A)C^+ +z$ is a homeomorphism from $\{\text{Schur }X\}\times\ker L$ onto the stabilizing set, with inverse $K\mapsto(A+BKC,\ K-B^+BKCC^+)$. (Here $K-B^+BKCC^+\in\ker L$, since $B(K-B^+BKCC^+)C=BKC-BKC=0$.) The Schur set is contractible by Example~\ref{ex:schurstar} and Lemma~\ref{lem:topo}, and $\ker L$ is a linear space, so the product is contractible, and so is the stabilizing set (Lemma~\ref{lem:topo}(2)).

(b) The closed loop is $A+kBC$, whose last row is $(-\tfrac{64}{125}k,\ -\tfrac{48}{25},\ -\tfrac{12}{5}k)$, the first two rows being those of $A$. This is a companion matrix, so its characteristic polynomial is
\[
p_k(z)=z^3+\tfrac{12}{5}k\,z^2+\tfrac{48}{25}z+\tfrac{64}{125}k .
\]
With $a=\tfrac{12}{5}k$, $b=\tfrac{48}{25}$, $c=\tfrac{64}{125}k$, the four conditions of Lemma~\ref{fact:jury3} become six linear or quadratic inequalities in $k$:
\begin{center}\small
\begin{tabular}{@{}lll@{}}\toprule
condition & as a polynomial in $k$ & solution\\\midrule
$1+a+b+c>0$ & $(364k+365)/125>0$ & $k>-365/364$\\
$1-a+b-c>0$ & $(365-364k)/125>0$ & $k<365/364$\\
$1-c>0$, $1+c>0$ & $(125\mp64k)/125>0$ & $|k|<125/64$\\
$1-c^2-(b-ac)>0$ & $(15104k^2-14375)/15625>0$ & $|k|>25\sqrt{1357}/944\approx0.97557$\\
$1-c^2+(b-ac)>0$ & $(45625-23296k^2)/15625>0$ & $|k|<25\sqrt{6643}/1456\approx1.39946$\\\bottomrule
\end{tabular}
\end{center}
The intersection is \[\Bigl(-\tfrac{365}{364},\ -\tfrac{25\sqrt{1357}}{944}\Bigr)\ \cup\ \Bigl(\tfrac{25\sqrt{1357}}{944},\ \tfrac{365}{364}\Bigr)\approx(-1.00275,-0.97557)\cup(0.97557,1.00275).\] As a sanity check, $p_{\pm1}(z)=(z\pm\tfrac45)^3$ is stable, while $p_0(z)=z(z^2+\tfrac{48}{25})$ has roots of modulus $\sqrt{48}/5>1$. The set is not path connected, so by Corollary~\ref{cor:test} the problem is not reachable from an LMI.

For $n>3$, use $\mathrm{diag}(A,0)$, $\left[\begin{smallmatrix}B\\0\end{smallmatrix}\right]$, $\left[\begin{smallmatrix}C&0\end{smallmatrix}\right]$. The added modes have eigenvalue $0$ for every gain, so the stabilizing set is unchanged.
\end{proof}

\begin{figure}[t]\centering
\includegraphics[width=\textwidth]{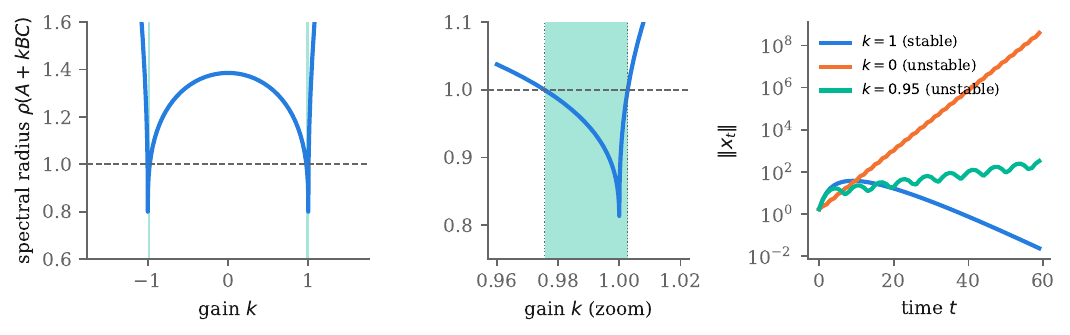}
\caption{The third-order example of Theorem~\ref{thm:sof}(b). Left: the spectral radius of $A+kBC$ is below one only on two narrow intervals near $k=\pm1$ (shaded). Middle: zoom on the right interval; the dotted lines are the exact endpoints $25\sqrt{1357}/944$ and $365/364$, and the curve crosses one exactly there. Right: simulated $\|x_t\|$ from $x_0=(1,1,1)$; $k=1$ converges, while $k=0$ and $k=0.95$ (just outside the interval) diverge.}\label{fig:sof3}
\end{figure}

Figure~\ref{fig:sof3} shows the two intervals and simulated trajectories.

\begin{remark}[This is a statement about design, not about decision]\label{rem:decide}
The words ``while keeping all stabilizing gains'' matter. Theorem~\ref{thm:sof} does not exclude an LMI that only decides \emph{whether} a stabilizing gain exists. For fixed dimensions such an LMI does exist, because the set of stabilizable $(A,B,C)$ is open and semialgebraic~\cite{LeeDec}. Its variables are not related to $K$, and a feasible point does not give a stabilizing gain.
\end{remark}

\begin{example}[A second-order instance]\label{ex:sof2num}
For comparison, take $n=2$, $A=\left[\begin{smallmatrix}0&1\\-6/5&1\end{smallmatrix}\right]$ (eigenvalues of modulus $\sqrt{6/5}>1$), $B=e_2$, $C=[1\ 0]$. The closed loop $A+kBC$ has characteristic polynomial $z^2-z+(\tfrac65-k)$, so $\tr=1$ and $\det=\tfrac65-k$. Lemma~\ref{lem:2x2} gives $k>\tfrac15$, $k<\tfrac65$ and $k<\tfrac{16}5$: the stabilizing set is the interval $(\tfrac15,\tfrac65)$, which is convex by the rank-one case of Corollary~\ref{cor:sof2}. Theorem~\ref{thm:sof}(a) alone guarantees only contractibility when nonempty. For $n=3$ the analogous computation (Theorem~\ref{thm:sof}(b)) involves the quadratic condition $1-c^2>|b-ac|$, and this is what splits the set.
\end{example}

\subsection{A connected set with a hole}

\begin{example}[An annulus of gains]\label{ex:annulus}
Let $B=I_2$ and restrict the gain to the form $K=\left[\begin{smallmatrix}k_1&k_2\\k_2&-k_1\end{smallmatrix}\right]$. With $A=\left[\begin{smallmatrix}0&-2\\2&0\end{smallmatrix}\right]$,
\[
A+K=\begin{bmatrix}k_1&k_2-2\\k_2+2&-k_1\end{bmatrix},\qquad \tr(A+K)=0,\qquad \det(A+K)=-k_1^2-(k_2^2-4)=4-k_1^2-k_2^2 .
\]
With $\tr=0$, Lemma~\ref{lem:2x2} reduces to $-1<\det<1$, that is,
\[
3<k_1^2+k_2^2<5 .
\]
This is an annulus. It is connected, so a test based on connectedness alone would not reject it, but it is not contractible (Lemma~\ref{fact:circle}). By Corollary~\ref{cor:test}, the problem is not reachable from an LMI.

The hole comes from a symmetry. Let $R_\theta$ be the rotation by $\theta$. Since $A$ commutes with $R_\theta$, the similarity $X\mapsto R_\theta XR_\theta^T$ maps $A+K$ to $A+K'$, where a direct computation shows that $(k_1',k_2')$ is $(k_1,k_2)$ rotated by $2\theta$. Stability is preserved by similarity, so the stabilizing set is invariant under rotation. In terms of the invariant $s=k_1^2+k_2^2$, the problem is the LMI $3<s<5$.
\end{example}

\begin{figure}[t]\centering
\includegraphics[width=0.45\textwidth]{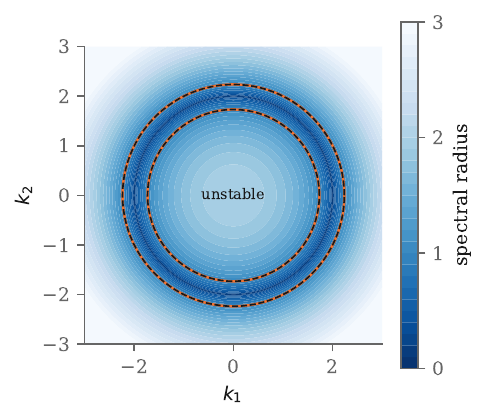}
\caption{Spectral radius of $A+K$ in Example~\ref{ex:annulus}. The level set $\rho=1$ (solid) coincides with the circles $k_1^2+k_2^2=3$ and $5$ (dashed), computed exactly. The stabilizing set is the ring between them: connected, but with a hole.}\label{fig:annulus}
\end{figure}

\subsection{Decentralized state feedback}

Decentralized control, where each actuator may use only its own measurement, is a classical source of difficulty. Feng and Lavaei~\cite{FL19,FL20} proved that the stabilizing decentralized gains can form exponentially many pieces (in continuous time). In discrete time, Bu, Mesbahi and Mesbahi~\cite[Lemma~4.11]{BMM19b} gave structured state feedback with $2^{n/2}$ pieces. For the diagonal case we can also identify each component and include the threshold $\beta=-1$.

\begin{proof}[Proof of Proposition~\ref{prop:decentral}]
Put $u=a_{11}+k_1$, $v=a_{22}+k_2$, $\beta=a_{12}a_{21}$. Then $\tr(A+K)=u+v$ and $\det(A+K)=uv-\beta$. Lemma~\ref{lem:2x2} says $A+K$ is Schur if and only if
\[
uv<1+\beta,\qquad (1-u)(1-v)>\beta,\qquad (1+u)(1+v)>\beta .
\]
Set $t=u+v$, $d=uv-\beta$. The three inequalities reduce to $|t|-1<d<1$. Throughout this open triangle $d+\beta<0$, including when $\beta=-1$. The roots of $z^2-tz+d+\beta=0$ have opposite signs. The inverse branch
\[
 (u,v)=\tfrac12\big(t+\sqrt{t^2-4(d+\beta)},\,t-\sqrt{t^2-4(d+\beta)}\big)
\]
and its transpose $(v,u)$ map the triangle homeomorphically onto the two sign classes. They are disjoint and relatively open, and both are connected. Translating to $(k_1,k_2)$ proves the claim. Corollary~\ref{cor:test} rules out reachability.
\end{proof}

For a concrete instance take $A=\left[\begin{smallmatrix}0&3/2\\-1&0\end{smallmatrix}\right]$ ($\beta=-\tfrac32$). The gains $(k_1,k_2)=(1,-1)$ and $(-1,1)$ both stabilize (eigenvalues $\pm i/\sqrt2$), but no path of stabilizing diagonal gains joins them.

The condition $a_{12}a_{21}\le-1$ matters. For example, if $0\le\beta<1$, the stabilizing set in $(u,v)$ is a single convex region. If $u,v>1$, the condition $(1-u)(1-v)>\beta$ gives $(u-1)(v-1)>\beta$, and the inequality of arithmetic and geometric means gives $uv=(u-1)(v-1)+(u-1)+(v-1)+1>\beta+2\sqrt\beta+1=(1+\sqrt\beta)^2\ge1+\beta$, contradicting $uv<1+\beta$. The case $u,v<-1$ is the same with $(1+u)(1+v)>\beta$. Since the products $(1-u)(1-v)$ and $(1+u)(1+v)$ must both exceed $\beta\ge0$, the only remaining case is $|u|<1$, $|v|<1$, where the conditions $(1-u)(1-v)>\beta$ and $(1+u)(1+v)>\beta$ each define a convex set (a superlevel set of a product of two positive affine functions), and $uv<1+\beta$ is then automatic because $uv<1\le1+\beta$.

\begin{figure}[t]\centering
\includegraphics[width=\textwidth]{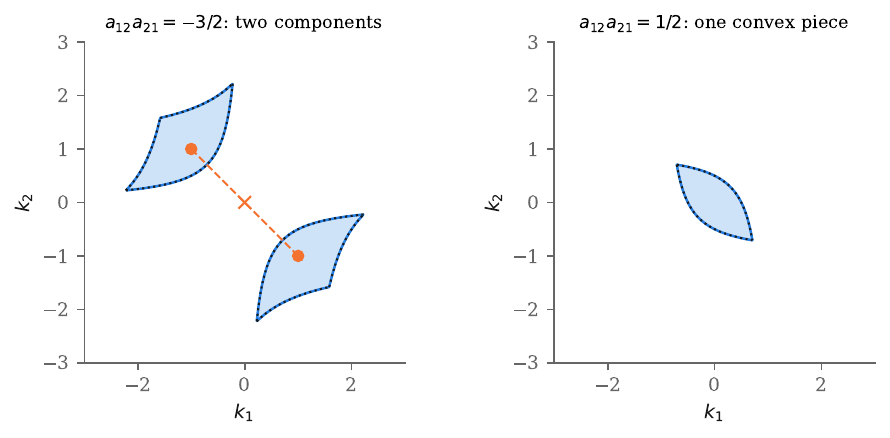}
\caption{Stabilizing diagonal gains $(k_1,k_2)$ (shaded) for $A=\left[\begin{smallmatrix}0&3/2\\-1&0\end{smallmatrix}\right]$ (left) and $A=\left[\begin{smallmatrix}0&1/2\\1&0\end{smallmatrix}\right]$ (right). The shading is computed from eigenvalues on a $1201\times1201$ grid; the dotted arcs show the parts of the Jury equality curves $uv=1+\beta$, $(1-u)(1-v)=\beta$, $(1+u)(1+v)=\beta$ that satisfy the other two weak inequalities. For instance, on the right $u=v=\sqrt{3/2}$ satisfies the first equality but violates $(1-u)(1-v)\ge\beta$, so it lies outside the closure. Left: two pieces, separated by the axes $k_1=0$ and $k_2=0$; the two marked gains stabilize, but their midpoint ($\times$) does not. Right: one convex piece, as shown after the proposition.}\label{fig:decentral}
\end{figure}

\begin{figure}[t]\centering
\includegraphics[width=\textwidth]{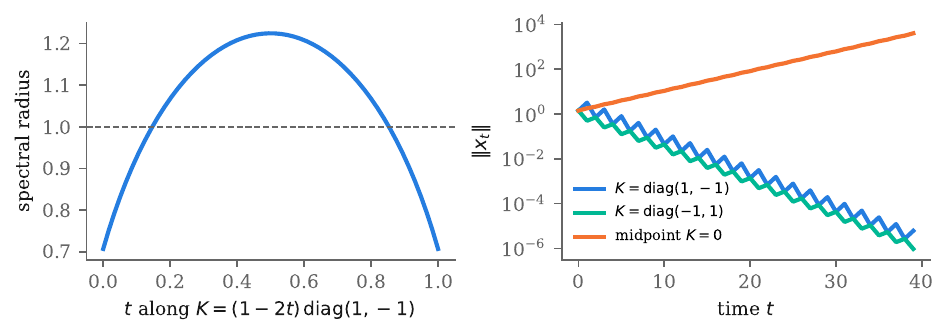}
\caption{Left: spectral radius along the straight segment between the stabilizing gains $\mathrm{diag}(1,-1)$ and $\mathrm{diag}(-1,1)$ of Figure~\ref{fig:decentral}; it exceeds one in the middle. Right: simulated $\|x_t\|$ from $x_0=(1,1)$. Both end gains converge; the midpoint gain $K=0$ diverges.}\label{fig:decentralsim}
\end{figure}

Figure~\ref{fig:decentral} shows the stabilizing sets for $a_{12}a_{21}=-\tfrac32$ and $a_{12}a_{21}=\tfrac12$, and Figure~\ref{fig:decentralsim} shows what happens between the two pieces.

\begin{remark}[What a diagonal-$P$ LMI can and cannot do]\label{rem:diagP}
Diagonal $K$ and diagonal $P$ satisfy the module condition in Table~\ref{tab:module}. However, for $X=A+K$ and $P=\mathrm{diag}(p_1,p_2)\succ0$, the diagonal entries of $P-XPX^T\succ0$ require
\[
p_1>a_{12}^2p_2,\qquad p_2>a_{21}^2p_1.
\]
Multiplication gives $|a_{12}a_{21}|<1$, contradicting Proposition~\ref{prop:decentral}'s hypothesis. The diagonal LMI therefore certifies no gain in this example. More generally a continuous map from a nonempty convex set into the stabilizing set can meet at most one component.
\end{remark}

\subsection{Dynamic output feedback}

Full-order dynamic output feedback is the most famous LMI success story~\cite{SGC97}. Yet its set of stabilizing strictly proper controllers ($D_K=0$) can have two pieces (in continuous time this is~\cite[Thms.~3.1--3.3]{TZL21}; the example below is discrete time). This does not contradict Theorem~\ref{thm:inv}: the standard method uses controller--Lyapunov pairs with an invertible cross block and fixes the controller coordinates, a symmetry in the sense of Corollary~\ref{cor:sym}; see the discussion after the example. We show this in the simplest case.

\begin{example}[First-order plant and controller]\label{ex:dof}
Let $x_{t+1}=2x_t+u_t$, $y_t=x_t$, and use the controller $\xi_{t+1}=a_K\xi_t+b_Ky_t$, $u_t=c_K\xi_t$. The closed-loop matrix is
\[
X=\begin{bmatrix}2&c_K\\b_K&a_K\end{bmatrix},\qquad \tr X=2+a_K,\qquad \det X=2a_K-q,\quad q:=b_Kc_K .
\]
By Lemma~\ref{lem:2x2}, $X$ is Schur if and only if
\[
2a_K-q<1,\qquad a_K>1+q,\qquad 3+3a_K-q>0,
\]
where the second and third conditions are $1-\tr X+\det X=a_K-1-q>0$ and $1+\tr X+\det X=3+3a_K-q>0$.
The first two give $2(1+q)<2a_K<1+q$, which forces $q<-1$, so $b_K\neq0$. Let $\Omega\subseteq\R^2$ be the set of $(a_K,q)$ satisfying the three inequalities; it is convex, as an intersection of half-planes, and nonempty (e.g.\ $q=-\tfrac32$, $a_K=-\tfrac25$). The map
\[
(a_K,b_K,c_K)\mapsto(b_K,\ (a_K,\ b_Kc_K))
\]
is a homeomorphism from the stabilizing set onto $(\R\setminus\{0\})\times\Omega$, with inverse $(b,(a,q))\mapsto(a,b,q/b)$. So the stabilizing set has exactly two pieces, $b_K>0$ and $b_K<0$, and is homotopy equivalent to $\R\setminus\{0\}=GL_1$.

The restriction $D_K=0$ matters here. With a feedthrough term, $u_t=c_K\xi_t+d_Ky_t$, the closed-loop matrix is $\left[\begin{smallmatrix}2+d_K&c_K\\b_K&a_K\end{smallmatrix}\right]$, which can be any $2\times2$ matrix. The stabilizing set is then a translate of the set of Schur matrices, which is contractible (Example~\ref{ex:schurstar}).
\end{example}

For unstructured full-order controllers with $D_K=0$, write the Lyapunov matrix for $P-A_{\rm cl}^TPA_{\rm cl}\succ0$ as $P=\left[\begin{smallmatrix}Y&N\\N^T&Z_0\end{smallmatrix}\right]$. Restrict to $\det N\ne0$. The change $\eta=N\xi$ gives a normalized controller and a matrix $P'$ with cross block $I$ (Remark~\ref{rem:dofsurvive}). In the notation of Proposition~\ref{prop:dofuniform}, $X$ is the upper-left block of $(P')^{-1}$. Thus, from a normalized LMI solution one recovers the normalized controller by~\eqref{eq:sgcinv} and
\[
 P'=\begin{bmatrix}Y&I\\ I&(Y-X^{-1})^{-1}\end{bmatrix}.
\]
Keeping $N$ as a separate coordinate makes the transformation invertible. Undo $\eta=N\xi$ on the controller and set $P=\mathrm{diag}(I,N)^TP'\mathrm{diag}(I,N)$. All operations are continuous on the specified domains. The restricted pair set is therefore homeomorphic to $GL_n$ times the normalized LMI set. When nonempty it has the homotopy type of $GL_n$.

The fibre of admissible $P$ with $\det N\ne0$ need not be convex. For instance, take the stable scalar plant below and the zero controller. Both $P_\pm=\left[\begin{smallmatrix}1&\pm1/2\\\pm1/2&1\end{smallmatrix}\right]$ are strict Lyapunov certificates, whereas their midpoint has $N=0$. Thus removal of this variable is not generally justified by (E). Indeed, in continuous time the stabilizing strictly proper controllers form at most two pieces, and one when a reduced-order stabilizing controller exists~\cite[Thms.~3.1--3.3]{TZL21}; in discrete time they may also form one. For example, for $x_{t+1}=\tfrac12x_t+u_t$, $y_t=x_t$, Lemma~\ref{lem:2x2} shows that $(a_K,b_K,c_K)$ is stabilizing if and only if $(a_K,b_Kc_K)$ lies in the open triangle $\Omega'=\{(a,q):q>\tfrac a2-1,\ q<\tfrac{1-a}2,\ q<\tfrac{3(1+a)}2\}$. Unlike in Example~\ref{ex:dof}, $q=0$ is allowed, and the controller $a_K=b_K=c_K=0$ joins the parts $b_K>0$ and $b_K<0$. In fact the stabilizing set is contractible: the map $((a_K,b_K,c_K),t)\mapsto(ta_K,\sqrt t\,b_K,\sqrt t\,c_K)$, $0\le t\le1$, sends $(a_K,b_Kc_K)$ to $t(a_K,b_Kc_K)$, which stays in $\Omega'$ because $\Omega'$ is convex and contains $(0,0)$. So it contracts the stabilizing set to the zero controller. The unrestricted set of controller--Lyapunov pairs in this example is also contractible by Lemma~\ref{lem:proj}, since all strict Lyapunov certificates for a fixed controller form a nonempty convex fibre. It cannot have the homotopy type of $GL_1$.

\begin{figure}[t]\centering
\includegraphics[width=0.45\textwidth]{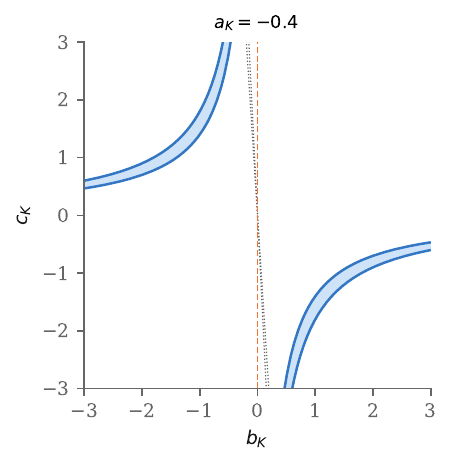}
\caption{Stabilizing first-order controllers of Example~\ref{ex:dof} in the $(b_K,c_K)$ plane for fixed $a_K=-0.4$ (shaded, from eigenvalues). The exact description is $-1.8<b_Kc_K<-1.4$ (dotted hyperbolas). The line $b_K=0$ (dashed) separates the two pieces; a change of controller coordinate $\xi\mapsto-\xi$ maps one piece onto the other.}\label{fig:dof}
\end{figure}

\subsection{Triangular gains and net-flow measurements}\label{sec:structured}

Bu et al.~\cite[Lemma~4.8]{BMM19b} treat $B=I$ with $A$ in the gain space. Their straight-line argument gives a contraction in this case. Scherer~\cite{Sch13} considers nested $H_\infty$ synthesis with compatible triangular structure on both the plant channel and the controller. Here triangularity is imposed only on the gain. In particular, the strictly lower part of $A$ can be arbitrary.

\begin{proposition}[Triangular feedback with identity actuation]\label{prop:triangle}
For every real $n\times n$ matrix $A$, the upper triangular $K$ for which $A+K$ is Schur form a nonempty contractible set. Thus for each such $A$ the problem is reachable by semialgebraic steps.
\end{proposition}
\begin{proof}
\emph{Coordinates.} Write $X=A+K$. The constraint on $X$ fixes precisely its strictly lower triangular part, denoted by $\slo(X)=\slo(A)$. In particular $\slo(A)$ is a feasible closed loop since it is nilpotent. Solve $P-XPX^T=I$ and factor $P=RR^T$ with $R$ upper triangular and positive on the diagonal. This factor is obtained by reversing the order of coordinates in the ordinary Cholesky factorization. It depends continuously on $X$. Set $H=R^{-1}XR$. Then
\[
 I-HH^T=R^{-1}R^{-T}\succ0,\qquad \|H\|_2<1 .
\]

\emph{First path.} For $s$ decreasing from $1$ to $0$, put
\[
 (J_s)_{ij}=\begin{cases}h_{ij}&i\ge j,\\
 s^{2(j-i)}h_{ij}&i<j,\end{cases}
 \qquad X_s=RJ_sR^{-1}.
\]
The difference $X_s-X=R(J_s-H)R^{-1}$ is upper triangular because $J_s-H$ is strictly upper triangular. To see stability for $s>0$, let $C_s=(s^{|i-j|})_{ij}$ and $D_s=\mathrm{diag}(s^{-1},\ldots,s^{-n})$. Then $J_s=D_s(C_s\circ H)D_s^{-1}$, where $\circ$ is entrywise multiplication. For each cut $j=1,\dots,n-1$, let $U_j=\mathrm{diag}(I_j,-I_{n-j})$. The operation
\[
 Z\longmapsto \tfrac{1+s}{2}Z+\tfrac{1-s}{2}U_jZU_j
\]
does not increase the spectral norm and multiplies entries crossing that cut by $s$. The composition over all cuts takes $H$ to $C_s\circ H$. Hence $\rho(J_s)\le\|H\|_2<1$. At $s=0$ the matrix $J_0$ is lower triangular with $|h_{ii}|<1$.

\emph{Second and third paths.} Shrink the diagonal of $J_0$ linearly to zero, still conjugating by $R$. Stability and the required lower entries are preserved. Since $R^{-1}KR$ is upper triangular, the result is $R\slo(R^{-1}AR)R^{-1}$. Now take
\[
 R_u=(1-u)R+uI,\qquad X'_u=R_u\slo(R_u^{-1}AR_u)R_u^{-1},
 \qquad 0\le u\le1 .
\]
Each $R_u$ is invertible upper triangular. Each $X'_u$ is nilpotent. Its difference from $A$ is upper triangular because
\[
 X'_u-A=R_u\big(\slo(R_u^{-1}AR_u)-R_u^{-1}AR_u\big)R_u^{-1}.
\] The last point is $\slo(A)$ independently of the original $K$. Concatenate these three paths and subtract $A$. All choices are continuous in the initial gain. The gain set is open in the triangular coordinates and semialgebraic by the Schur test with an existential Lyapunov matrix. Apply Corollary~\ref{cor:semialg}.
\end{proof}

Coordinate reversal gives the lower triangular case. More generally, if $B$ is invertible upper triangular then $K\mapsto BK$ is a linear automorphism of the upper triangular space. This proof gives no claim of exactness for the particular certificate in Corollary~\ref{cor:poset}.

\paragraph{A known line inside the permutation example.}
At $a=4$ the closed loops of~\cite[Prop.~4.10]{BMM19b} are $M(t)$ below. Direct multiplication gives
\[
 M(t)=\begin{bmatrix}0&16(1-t)\\ t&0\end{bmatrix},\quad
 S=\begin{bmatrix}4&8\\1&-2\end{bmatrix},\quad
 S^{-1}M(t)S=\begin{bmatrix}2&-4(1-2t)\\1-2t&-2\end{bmatrix}.
\]
This is precisely $x=1-2t$, $y=-2$, $z=-4x$ in Section~\ref{sec:Mconseq}. A disconnected line section alone would leave open the possibility of joining its pieces off the line. The determinant sign test excludes every such path.

\begin{example}[Net flows with unrestricted plant matrices]\label{ex:netcounter}
In Proposition~\ref{prop:tie} take $N=3$, $\xi_i\in\R$, $f\in\R^2$, $\tau_1=(1,0)$, $\tau_2=(0,1)$ and $\tau_3=(-1,-1)$. Write $g_i$ for the scalar gain on $\xi_i$. With $T_f$ the matrix of these three rows, set
\[
 A_0=\begin{bmatrix}0&3/2\\-1&0\end{bmatrix},\quad
 A=\mathrm{diag}(A_0,0,0_2),\quad
 B=\begin{bmatrix}I_3\\0_{2\times3}\end{bmatrix},
\]
\[
 K=[\,\mathrm{diag}(g_1,g_2,g_3)\quad\mathrm{diag}(\kappa_1,\kappa_2,\kappa_3)T_f\,].
\]
Here $0_2$ denotes a $2\times2$ zero block. The closed loop is block upper triangular, so its eigenvalues are those of $A_0+\mathrm{diag}(g_1,g_2)$ together with $g_3,0,0$. The stabilizing set is exactly
\[
 \mathcal D_{-3/2}\times(-1,1)\times\R^3,
\]
where $\mathcal D_{-3/2}$ is the two-component diagonal set of Proposition~\ref{prop:decentral}. Extra own states, if needed, may be added with zero dynamics and no actuation. The result concerns the information pattern with arbitrary plant matrices. It does not decide reachability for the physical differential equations of Section~\ref{sec:Mlfc}.
\end{example}

\section{Details on uncertain and switched systems}\label{sec:robust}

The criterion applies to any solution set, not only to those of a single LTI plant. This section treats a finite family of pairs $(A_i,B_i)$, $i=1,\dots,N$, with $A_i\in\R^{n\times n}$ and $B_i\in\R^{n\times m}$, which appears in two ways.
\begin{itemize}
\item \emph{Polytopic uncertainty:} $x_{t+1}=A(\alpha)x_t+B(\alpha)u_t$ with $A(\alpha)=\sum_i\alpha_iA_i$, $B(\alpha)=\sum_i\alpha_iB_i$ and an unknown constant $\alpha\in\Delta=\{\alpha\ge0,\ \sum_i\alpha_i=1\}$.
\item \emph{Switching:} $x_{t+1}=A_{\sigma(t)}x_t+B_{\sigma(t)}u_t$ with an arbitrary switching signal $\sigma(t)\in\{1,\dots,N\}$.
\end{itemize}

\subsection{Quadratic stabilization is reachable}

We repeat Proposition~\ref{prop:quad} with the LMIs. They are well known; the point here is that every step is one of the four operations.

\begin{restated}[Proposition~\ref{prop:quad}, with the LMIs]
Each of the following sets of gains is reachable from an LMI by a semialgebraic sequence. In particular, each is empty or contractible.
\begin{enumerate}[label=(\alph*)]
\item \emph{Common Lyapunov matrix.} The gains $K$ for which there is one $P\succ0$ with $P-(A_i+B_iK)P(A_i+B_iK)^T\succ0$ for all $i$. The LMI is
\[
\begin{bmatrix}P&A_iP+B_iY\\(A_iP+B_iY)^T&P\end{bmatrix}\succ0\quad(i=1,\dots,N),\qquad K=YP^{-1}.
\]
The same holds for mode-dependent gains $(K_1,\dots,K_N)$, with $Y_i=K_iP$ in place of $Y$.
\item \emph{Mode-dependent Lyapunov matrices}~\cite{DRI02}. The mode-dependent gains $(K_1,\dots,K_N)$ for which there are $S_1,\dots,S_N\succ0$ with $S_j-X_iS_iX_i^T\succ0$ for all $i,j$, where $X_i=A_i+B_iK_i$. The LMI is
\[
\begin{bmatrix}S_j&A_iS_i+B_iY_i\\(A_iS_i+B_iY_i)^T&S_i\end{bmatrix}\succ0\quad(i,j=1,\dots,N),\qquad K_i=Y_iS_i^{-1}.
\]
\item \emph{Norm-bounded uncertainty.} The gains $K$ for which there is one $P\succ0$ with $P-X_\Theta PX_\Theta^T\succ0$ for every full real block $\Theta$ of compatible dimensions with $\|\Theta\|_2\le1$, where $X_\Theta=A+BK+E\Theta(F_1+F_2K)$. The LMI is
\[
\begin{bmatrix}P-\varepsilon EE^T&AP+BY&0\\(AP+BY)^T&P&(F_1P+F_2Y)^T\\0&F_1P+F_2Y&\varepsilon I\end{bmatrix}\succ0,\qquad K=YP^{-1}.
\]
\end{enumerate}
\end{restated}
\begin{proof}
The operations are those of Appendix~\ref{sec:ops}. The last claim, ``empty or contractible'', is Theorem~\ref{thm:inv}.

(a) For fixed $K$, the conditions are affine in $P$, so adding $P$ is an operation (E). The map $(K,P)\mapsto(KP,P)$ is an operation (V), with inverse $(Y,P)\mapsto(YP^{-1},P)$, and the Schur complement (Lemma~\ref{lem:schur}) gives the LMI, as in Example~\ref{ex:sfsteps}. For mode-dependent gains, use $(K_1,\dots,K_N,P)\mapsto(K_1P,\dots,K_NP,P)$.

(b) For fixed $(K_1,\dots,K_N)$, the conditions are affine in $(S_1,\dots,S_N)$, so adding the $S_i$ is an operation (E). The change of variables is $(K_i,S_i)_i\mapsto(K_iS_i,S_i)_i$. Since $X_iS_iX_i^T=(X_iS_i)S_i^{-1}(X_iS_i)^T$ and $X_iS_i=A_iS_i+B_iY_i$, the Schur complement (Lemma~\ref{lem:schur}) gives the LMI.

(c) By~\eqref{eq:lyapforms}, the condition for a given $\Theta$ is
\[
\begin{bmatrix}P&XP\\PX^T&P\end{bmatrix}+\begin{bmatrix}E\\0\end{bmatrix}\Theta\begin{bmatrix}0&N\end{bmatrix}+\Bigl(\begin{bmatrix}E\\0\end{bmatrix}\Theta\begin{bmatrix}0&N\end{bmatrix}\Bigr)^T\succ0,\qquad X=A+BK,\quad N=(F_1+F_2K)P .
\]
By Lemma~\ref{lem:petersen} with $D=\left[\begin{smallmatrix}E\\0\end{smallmatrix}\right]$ and $F=[0\ \ N]$, this holds for all $\|\Theta\|_2\le1$ if and only if there is $\varepsilon>0$ with
\[
\begin{bmatrix}P-\varepsilon EE^T&XP\\PX^T&P-\varepsilon^{-1}N^TN\end{bmatrix}\succ0 .
\]
A Schur complement (Lemma~\ref{lem:schur}) with respect to the block $\varepsilon I$ turns this into the $3\times3$ block inequality of the statement, with $AP+BY$ and $F_1P+F_2Y$ written as $XP$ and $N$. For fixed $K$ it is affine in $(P,\varepsilon)$, so adding $(P,\varepsilon)$ is an operation (E). The change of variables is $(K,P,\varepsilon)\mapsto(KP,P,\varepsilon)$.
\end{proof}

The conditions in (a) carry over from the vertices to the whole polytope, because by~\eqref{eq:lyapforms} they are affine in the closed-loop matrix for fixed $P$. So (a) with a common gain gives stability for every constant $\alpha\in\Delta$, and even for every time-varying $\alpha(t)\in\Delta$. The conditions in (b) give stability under arbitrary switching: by Lemma~\ref{lem:schur} they are equivalent to $S_i^{-1}-X_i^TS_j^{-1}X_i\succ0$ for all $i,j$, so $x_t^TS_{\sigma(t)}^{-1}x_t$ decreases along every trajectory.

These sets are therefore handled exactly. But they are the sets of gains that admit a Lyapunov function \emph{of the chosen type}. In general they are smaller than the sets of all robustly stabilizing gains, or of all gains that stabilize under arbitrary switching. The next two subsections ask about the full sets.

\subsection{Exact robust state feedback is not reachable}

For example, in Theorem~\ref{thm:ring} with $s=\tfrac65$ the gain $K=\mathrm{diag}(\tfrac45,-\tfrac45)$ is robustly stabilizing, since $(\tfrac45)^2=0.64$ lies between $s^2-1=0.44$ and $1$. This is a symmetric gain. In particular, all gains invariant under planar rotations are excluded. They are precisely $K=\alpha I+\beta J$, for which $p=q=0$. In fact averaging a feasible endpoint LMI pair $(Y,P)$ with $(JYJ^T,JPJ^T)$ would give another feasible pair with scalar $P$ and rotation-invariant $Y$. Its gain would violate the lower bound in~\eqref{eq:ringbound}.

\begin{remark}[Two plants, and the range of $s$]\label{rem:ringsharp}
(i) The lower bound in~\eqref{eq:ringbound} uses only the endpoints. For every $s\ge1$ it implies $r>0$ for every gain stabilizing the two endpoints. Fix $r_0>0$ with $s^2-1<r_0^2<s^2+1$. For $a=b=0$ and $(p,q)=r_0u$, $u\in S^1$, the endpoint traces are zero and both determinants are $s^2-r_0^2\in(-1,1)$. This embeds $S^1$ into the endpoint gain set. The continuous map $K\mapsto(p,q)/r$ composed with the embedding is the identity on $S^1$, so the endpoint gain set is not contractible (Lemma~\ref{fact:circle}(b)).

(ii) The full-segment calculation in the proof of Theorem~\ref{thm:ring} excludes $|b|>s$ for every $s\ge1$. In the remaining case $2|a|+(s+|b|)^2<2$ is necessary, which is impossible for $s\ge\sqrt2$. Thus the upper bound is sharp.
\end{remark}

That common gains for several plants can form a disconnected set was observed by Ackermann~\cite{Ack80}, and it is well known that robust stability does not imply quadratic stability. What we did not find in the literature we could access is a hole in the set of robust gains, and its use to show that no LMI obtained by the standard steps keeps all of them. An LMI that only decides whether a robustly stabilizing gain exists does exist in fixed dimensions~\cite{LeeDec}.

\subsection{The set of stable switched systems}\label{sec:switch}

For matrices $\mathbf A=(A_1,\dots,A_N)$, the \emph{joint spectral radius} is
\[
\mathrm{JSR}(\mathbf A)=\lim_{L\to\infty}\max\|A_{i_1}\cdots A_{i_L}\|^{1/L},
\]
the maximum taken over all products of length $L$. The switched system $x_{t+1}=A_{\sigma(t)}x_t$ is stable for every switching signal exactly when $\mathrm{JSR}(\mathbf A)<1$. For $L\ge1$ let $\bar\rho_L$ be the maximum of $\rho(\Pi)^{1/L}$ and $\hat\rho_L$ the maximum of $\|\Pi\|^{1/L}$ over all products $\Pi$ of length $L$.

\begin{fact}[Berger and Wang~\cite{BW92}]\label{fact:bw}
$\sup_L\bar\rho_L(\mathbf A)=\mathrm{JSR}(\mathbf A)=\inf_L\hat\rho_L(\mathbf A)$. Consequently, $\mathrm{JSR}$ is continuous: it is a supremum of continuous functions, hence lower semicontinuous, and an infimum of continuous functions, hence upper semicontinuous.
\end{fact}

We regard the matrices themselves as the unknowns. This is the design problem in which every mode is fully actuated: for $B_i=I$, the gains $(K_1,\dots,K_N)$ that stabilize under arbitrary switching are the translate of the set $\mathcal M=\{\mathbf X:\mathrm{JSR}(\mathbf X)<1\}$ by $-(A_1,\dots,A_N)$. For comparison, consider the robust version $\mathcal R=\{\mathbf X:\sum_i\alpha_iX_i\text{ is Schur for all }\alpha\in\Delta\}$.

\begin{proof}[Proof of Proposition~\ref{prop:jsrshape}]
(a) $\mathcal M$ is open because $\mathrm{JSR}$ is continuous (Fact~\ref{fact:bw}), and it is star-shaped about $0$ because $\mathrm{JSR}(t\mathbf X)=t\,\mathrm{JSR}(\mathbf X)$ for $t\ge0$. Let $r(\mathbf U)$ be the radial function of Proposition~\ref{prop:star} (called $\rho$ there). Then $1/r(\mathbf U)=\mathrm{JSR}(\mathbf U)$ for unit $\mathbf U$, which is continuous, and $|\mathbf X|/r(\mathbf X/|\mathbf X|)=\mathrm{JSR}(\mathbf X)$. So Proposition~\ref{prop:star} gives the stated homeomorphism, and $\mathcal M$ is contractible because $(\R^{n\times n})^N$ is (Lemma~\ref{lem:topo}).

(b) For $n=N=2$, $\mathcal M$ is not semialgebraic; this is a theorem of Kozyakin~\cite{Koz90,Koz13}, and~\cite{LeeDec} gives another proof. For larger $n$ and $N$, restrict $\mathcal M$ to the linear subspace in which $X_1$ and $X_2$ vanish outside their upper left $2\times2$ blocks and $X_3=\dots=X_N=0$. On this subspace $\mathrm{JSR}(\mathbf X)$ is the joint spectral radius of the two $2\times2$ blocks. If $\mathcal M$ were semialgebraic, so would be this restriction, which is false. Apply Corollary~\ref{cor:semialg}.

(c) The argument of (a), with Proposition~\ref{prop:star}, applies with $\max_{\alpha\in\Delta}\rho(\sum_i\alpha_iX_i)$ in place of $\mathrm{JSR}(\mathbf X)$. This function is continuous because $\Delta$ is compact and the spectral radius is continuous, and it is semialgebraic by Fact~\ref{fact:quant}. So the homeomorphism of Proposition~\ref{prop:star} is semialgebraic, and it is one operation (V) onto the solution set of the LMI $1>0$.
\end{proof}

The map in (a) requires evaluation of the joint spectral radius. Part (b) rules out any semialgebraic sequence of the four operations even though a continuous homeomorphism exists. Part (c) concerns constant mixtures, for which the spectral-radius maximum over the simplex is semialgebraic.

\section{Details on uniform reformulations}\label{sec:uniform}

In practice, a reformulation is a formula that works for all plant data at once. We make this precise. Let $D\subseteq\R^\ell$ be open and semialgebraic. Let $d\in D$ denote the data (e.g.\ $d=(A,B,C)$), let $E=\{(d,x):x\in\Sol(d)\}$ be the set of all pairs (data, solution), and let $D_\feas=\{d:\Sol(d)\neq\emptyset\}$.

\begin{definition}\label{def:uniform}
A \emph{uniform semialgebraic reformulation} consists of
\begin{itemize}
\item an open semialgebraic set $\tilde E\subseteq D\times\R^n\times\R^k$ of (data, solution, slack) whose projection onto $(d,x)$ is $E$, such that for each $(d,x)\in E$ the set of admissible $w$ is convex; and
\item a semialgebraic homeomorphism $\Phi:\tilde E\to G=\{(d,y)\in D\times\R^r:F(d,y)\succ0\}$ of the form $\Phi(d,x,w)=(d,\phi_d(x,w))$, where $F$ is polynomial in $d$ and affine in $y$.
\end{itemize}
\end{definition}

The form of $\Phi$ means that the data are not changed, only the decision variables. Operations (C) and (S) do not change sets, so they are allowed implicitly. The data space is open in its ambient Euclidean space here. On a fixed lower-dimensional stratum one may instead consider a relative formulation, with openness understood in that stratum. This does not imply an ambient uniform formula.

\begin{proof}[Proof of Theorem~\ref{thm:uniform}]
(1) Fix $d$. By Lemma~\ref{lem:proj}, $\Sol(d)\simeq\tilde E_d=\{(x,w):(d,x,w)\in\tilde E\}$, which $\phi_d$ maps homeomorphically onto the convex set $G_d$. So $\Sol(d)$ is empty or contractible (Lemma~\ref{lem:topo}).

(2) For $d\in D_\feas$, the set $G_d=\{y:F(d,y)\succ0\}$ is nonempty, open and convex. Write $F(d,y)=F_0(d)+\sum_iy_iF_i(d)$ and consider
\[
f_d(y)=\log\det F(d,y)-|y|^2\qquad(y\in G_d).
\]
\emph{Existence and uniqueness of a maximizer.} As $y$ tends to any finite boundary point of $G_d$, $\det F(d,y)\to0$, so $f_d\to-\infty$. As $|y|\to\infty$ within $G_d$, $\log\det F(d,y)$ grows at most like $m\log(1+|y|)$ while $-|y|^2$ dominates, so again $f_d\to-\infty$. Hence the superlevel sets of $f_d$ are compact and a maximizer exists. The function $\log\det$ is concave on positive definite matrices (Lemma~\ref{lem:logdet}), so $f_d$ is strictly concave (because of $-|y|^2$), and the maximizer $y^*(d)$ is unique.

\emph{Regularity.} The maximizer is the unique solution in $G_d$ of $\nabla_yf_d=0$, i.e.
\[
\tr\bigl(F(d,y)^{-1}F_i(d)\bigr)=2y_i\qquad(i=1,\dots,r).
\]
These equations are rational in $(d,y)$, so the graph of $y^*$ is semialgebraic (Fact~\ref{fact:quant}). The Hessian of $f_d$ is $-[\tr(F^{-1}F_iF^{-1}F_j)]_{ij}-2I$, which is negative definite. By the implicit function theorem, $y^*$ is real-analytic in $d$; in particular, continuous. ($y^*(d)$ is the ``analytic centre'' of the regularized LMI.)

\emph{The choice of solution.} Let $\sigma(d)$ be the $x$-component of $\Phi^{-1}(d,y^*(d))$. This is continuous and semialgebraic, and $\sigma(d)\in\Sol(d)$. Finally, $D_\feas$ is the projection of the open semialgebraic set $G$, so it is open and semialgebraic (Fact~\ref{fact:quant}). Likewise $E$ is the projection of the open semialgebraic set $\tilde E$, so it too is open and semialgebraic.

(3) The map $G\to D_\feas$ is a homotopy equivalence: with $s(d)=(d,y^*(d))$, the homotopy $((d,y),t)\mapsto(d,(1-t)y+ty^*(d))$ stays in $G$ by convexity of $G_d$, and connects the identity with $s\circ$projection. The map $\tilde E\to E$ is a homotopy equivalence by Lemma~\ref{lem:proj} (applied with $x$ replaced by $(d,x)$). Since $\Phi$ is a homeomorphism and all maps keep $d$ fixed, $E\simeq\tilde E\cong G\simeq D_\feas$, and the resulting map $E\to D_\feas$ is the projection.
\end{proof}

\paragraph{Interpretation.} A uniform reformulation in this sense supplies a continuous semialgebraic choice through a quadratically regularized analytic centre. The centre is real-analytic, although the inverse homeomorphism need only be continuous. If no continuous choice exists, the class has no such reformulation.

The joint semialgebraicity condition on $E$ cannot be discarded. For data $d\in\R$, consider the scalar plant $x_{t+1}=(\tfrac12\sin d)x_t+u_t$. The gain interval $|K+\tfrac12\sin d|<1$ contains $0$ for every $d$. The constant section $K=0$ and straight-line contraction in each fibre give all the conclusions of Theorem~\ref{thm:uniform} except semialgebraicity of $E$. Indeed the slice $K=1$ is $\{d:\sin d<0\}$, which has infinitely many components. This example uses nonalgebraic dependence on the data. It leaves Question~\ref{q:uniform} for jointly semialgebraic families open.

\begin{example}[A continuous choice for scalar state feedback]\label{ex:scalarsel}
For $x_{t+1}=ax_t+bu_t$, the solvable data are $D_\feas=\{(a,b):b\neq0\text{ or }|a|<1\}$. Theorem~\ref{thm:uniform}(2) predicts a continuous choice of stabilizing gain. One is
\[
k(a,b)=-\frac{ab}{b^2+\varphi(a)},\qquad\varphi(a)=\max(0,\ 1-a^2).
\]
The denominator is positive on $D_\feas$ (either $b\neq0$ or $|a|<1$), so $k$ is continuous there. The closed loop is $a+bk=a\varphi/(b^2+\varphi)$. If $|a|\ge1$, then $\varphi=0$ and the closed loop is $0$. If $|a|<1$, its modulus is at most $|a|<1$. Every choice of stabilizing gains is unbounded near the points $(a,0)$ with $|a|\ge1$, which are not in $D_\feas$: $|a+bk|<1$ forces $|k|>(|a|-1)/|b|$. For $|a|>1$ fix $a$ and let $b\to0$ through nonzero values. At either endpoint $a=\pm1$ take $a_j=\pm(1+1/j)$ and $b_j=1/j^2$. Then every stabilizing choice satisfies $|k_j|>j$, proving unboundedness in each neighbourhood.
\end{example}

For full-order strictly proper dynamic output feedback, Proposition~\ref{prop:dofuniform} gives a single rational recovery map from LMI solutions to stabilizing controllers for all plant data.

This map is not a uniform reformulation in the sense of the definition above, which would force every stabilizing set to be contractible by Theorem~\ref{thm:uniform}(1), contradicting Example~\ref{ex:dof}. Normalizing $N=I$ selects coordinates for a pair, and the representative may depend on its certificate. Composed with the regularized analytic centre of the proof of Theorem~\ref{thm:uniform}(2), the formula gives a real-analytic choice of a stabilizing controller as a function of the plant data. State feedback ($K=YP^{-1}$) is also uniform. For $n=2$ static output feedback, Corollary~\ref{cor:sof2} gives formulas on separate rank strata. Their relative domains and rank-dependent inverses do not by themselves give one formula on the ambient data space.

\subsection{One formula across all ranks in order two}\label{sec:sofproof}
\begin{proof}[Proof of Theorem~\ref{thm:uniformsof}]
Let $d=(A,B,C)$, $K\in\R^{m\times p}$, $X=A+BKC$, $E_d=\{K:\rho(X)<1\}$. For a second gain $L$, define
\[
 \begin{split}
 a(L)&=\tr(A+BLC),\qquad b(L)=\det A+\tr(\adj(A)BLC),\\
 \ell(L)&=(1-b(L),\ 1-a(L)+b(L),\ 1+a(L)+b(L)),\\
 e&=\det(BB^T)\det(C^TC)\ge0,\qquad \delta=e/(1+e).
 \end{split}
\]
Let $\mathbf{1}$ denote the three-vector of ones. The strict diagonal LMI is written componentwise as
\[
 G_d=\{(L,t):\ell(L)+et\mathbf 1>0\},\qquad t\in\R .
\]
Its coefficients are polynomial in the data. For $e=0$ the determinant of $BLC$ vanishes identically, so $G_d=E_d\times\R$ by the second-order Schur test. For $e>0$ any $L$ works with sufficiently large $t$, and $K=-B^+AC^+$ makes $X=0$. Hence $G_d$ is nonempty exactly when $E_d$ is. Take as lift the family with fibre $E_d\times G_d$, an open semialgebraic family with convex slack fibres. The target fibre in Definition~\ref{def:uniform} is the product $G_d\times\R^{m\times p}$, leaving the last matrix free. When $E_d$ is empty both sides are empty.

\emph{First map.} For $e=0$ let $U_d(K)=K$. For $e>0$ set
\[
 \alpha=\max\{1,\delta/(1-\rho(X))\},\qquad
 U_d(K)=K+(\alpha-1)B^+XC^+ .
\]
The map is continuous jointly in $(d,K)$ on the feasible graph. Indeed near each feasible point with $e=0$, the positive gap $1-\rho(X)$ stays bounded away from zero and $\delta$ tends to zero. Thus the formula there is exactly the identity. For $e>0$, the identities $BB^+=C^+C=I_2$ make the new closed loop $\alpha X$, keeping the kernel component $K-B^+BKCC^+$ fixed. On a ray of matrices with positive spectral radius the radius $r$ goes to $\max\{r,\delta r/(1-r)\}$, strictly increasingly from $0$ to infinity. Nilpotent matrices are unchanged. Consequently the gain map is onto the full gain space and injective in this case. Its inverse at $Z$ for $e>0$ is
\[
 X'=A+BZC,\qquad \beta=\min\{1,1/(\delta+\rho(X'))\},\qquad
 U_d^{-1}(Z)=Z+(\beta-1)B^+X'C^+.
\]
For $e=0$ the inverse is the identity on $E_d$. Near any such inverse input with $\rho(X')<1$, continuity gives $\delta+\rho(X')<1$ and hence $\beta=1$ on nearby full-rank data. The inverse is therefore jointly continuous on its domain.

\emph{Second map.} Retain $(d,L,t)$. For $K\in E_d$ let $v=U_d(K)-L$ and set
\[
 q(v)=\max\{\delta,\min(1,\min_i\ell_i(L),\min_i\ell_i(L+v))\},
 \qquad w=v/q(v).
\]
For $e>0$ the domain in $v$ is the whole space and $q\ge\delta>0$. For $e=0$, $L$ is strictly feasible and the domain is $E_d-L$, an open convex set containing zero. There $q>0$ as well.

To check monotonicity, for any unit direction $u$ write $b_i=\ell_i(L)$ and $a_i(u)=\ell_i(L+u)-\ell_i(L)$. Along $v=ru$ with $r\ge0$,
\[
 q(ru)=\max\{\delta,\min(1,\min_i[b_i-r\max\{0,-a_i(u)\}])\}.
\]
It is continuous, nonincreasing and at most one. Thus $r/q(ru)$ increases strictly. At an infinite endpoint it tends to infinity. At a finite endpoint necessarily $e=0$, and at least one strict affine margin tends to zero, so the ratio again tends to infinity. Every ray is mapped bijectively to the entire corresponding ray.

\emph{Explicit inverse.} At the output $w$, write $a_i=\ell_i(L+w)-\ell_i(L)$. The unique scale $\lambda$ with $\lambda=q(\lambda w)$ is
\[
 \lambda=\max\left\{\delta,\ \min\left(1,\min_i
 \frac{\ell_i(L)}{1+\max(0,-a_i)}\right)\right\}.
\]
Indeed for $\lambda>\delta$ the inequalities $\lambda\le1$ and
$\lambda\le b_i-\lambda\max(0,-a_i)$ give precisely the upper bounds inside the minimum. If their smallest bound is at most $\delta$, then $\lambda=\delta$ satisfies the fixed-point equation. Otherwise the smallest bound is attained and gives equality. For $\delta=0$, positivity of all $b_i$ ensures $\lambda>0$ and $\ell_i(L+\lambda w)\ge\lambda>0$. Hence $v=\lambda w$ is in the domain in both cases, and one recovers
\[
 K=U_d^{-1}(L+\lambda w).
\]
In particular $q(0)>0$ for each feasible input. All formulas are jointly continuous on their respective domains, including at rank changes. The spectral radius is semialgebraic by real quantification of root conditions. The inverses of the two full-rank Gram matrices are rational where used. Thus
\[
 (d,K,L,t)\longmapsto(d,L,t,w)
\]
is a data-preserving semialgebraic homeomorphism of the lift onto a strict LMI family, as required.
\end{proof}

The only inverses of Gram matrices used above are $(BB^T)^{-1}$ and $(C^TC)^{-1}$ on $e>0$. The semialgebraic formula also uses $\rho$, minima and maxima. The single rational formula asked about in Appendix~\ref{sec:class} is a stronger requirement.

\subsection{Selection for contractible fibres}
For ordinary continuous selection, Uspenskij's theorem~\cite{Usp98} applies. An open graph gives lower local constancy since a compact subset of a fibre stays in nearby fibres by a finite subcover. The base is finite-dimensional metrizable and hence a paracompact $C$-space, and contractible fibres are aspherical. The ordinary homotopy conclusion also follows from the microfibration lemma of Weiss~\cite[Lemma~2.2]{Weiss05}: an open restriction of a product projection is a Serre microfibration~\cite[Example~1.2]{Raptis17}, and open Euclidean sets have CW type. We give a direct semialgebraic construction that permits prescribed boundary data. The convex-valued case also follows from~\cite[Thm.~2.2]{ST17} for the selection itself.

\begin{proposition}[Relative semialgebraic selection]\label{prop:selection}
Let $B$ be a locally closed semialgebraic base and $V\subset B\times\R^n$ relatively open semialgebraic with nonempty, open, contractible fibres. A continuous semialgebraic section prescribed on a relatively closed semialgebraic subset $B_0$ extends over $B$.
Consequently, if $E$ in Definition~\ref{def:uniform} is open and semialgebraic with all nonempty fibres contractible, there is a continuous semialgebraic section over $D_\feas$. The projection $E\to D_\feas$ is a homotopy equivalence through a data-preserving semialgebraic homotopy.
\end{proposition}
\begin{proof}
Make the base bounded via $b\mapsto b/\sqrt{1+|b|^2}$. Apply Hardt triviality to the projection $V\to B$ and triangulate the compact closure of $B$ compatibly with $B,B_0$ and the finitely many triviality pieces~\cite[Thms.~4.1 and~3.12]{Coste02}. Work in triangulation coordinates. On each open simplex $S\subset B$ there is a product chart over $S$ with model fibre an actual fibre $F$. It has a continuous semialgebraic contraction to a point $c$. Choose $k\ge1$ with $n+k\ge6$, apply Theorem~\ref{thm:nash} to $F$ with $k$ extra coordinates, include $x\mapsto(x,0)$, contract in Euclidean coordinates, and project back to $F$.

Proceed in increasing simplex dimension, retaining prescribed values. For a new open simplex $S$ put $A=\partial S\cap B$, $Z=S\cup A$. If $A$ is empty use the constant $c$ in the chart. Otherwise $A$ is relatively open in $\partial S$ since $B$ is open in its closure. Radial projection from the barycentre to $\partial S$ is a retraction near $A$. Composing the given boundary section's value with this projection gives candidate values on a relative neighbourhood of $A$. Relative openness of $V$ makes them valid on a relatively open semialgebraic neighbourhood $U$ of $A$ in $Z$.

If $U=Z$ retain the candidate on $Z$. Otherwise put $a(z)=\mathrm{dist}(z,A)$, $b(z)=\mathrm{dist}(z,Z\setminus U)$, and use the cutoff $\tau=\min(1,\max(0,3a/(a+b)-1))$. The denominator is positive on $Z$ since the two sets are disjoint and closed in $Z$. Both distances are semialgebraic by real quantifier elimination. On $S\cap U$ contract the candidate in the chart for time $\tau$. Outside $U$ use $c$ in the chart. The formula agrees with the candidate near $A$ and with $c$ near $Z\setminus U$. It therefore glues continuously without requiring boundary limits of the chart. Finite gluing over the simplex closures relative to $B$ completes the extension.

Apply the extension first to $B=D_\feas$, $B_0=\varnothing$ and $V=E$, giving $d\mapsto(d,\sigma(d))$. Next use $B=E\times[0,1]$ and
\[
 V=\{((d,x,t),y):(d,x)\in E,\ 0\le t\le1,\ (d,y)\in E\}.
\]
This set is relatively open in $B\times\R^n$. Prescribe $y=x$ at $t=0$ and $y=\sigma(d)$ at $t=1$. The extension gives the required fibrewise homotopy. We may prescribe $y=x$ also on the relatively closed set $x=\sigma(d)$, so the homotopy fixes the section.
\end{proof}

\section{Numerical verification}\label{sec:numerics}

The original symbolic checks use SymPy. The additional independent checks use NumPy and rational arithmetic. The SDP experiments use Clarabel, either directly or through CVXPY. The table summarizes numerical evidence at the indicated tolerances. Finite sampling and solver status alone do not prove stability over a continuum, infeasibility or optimality. See Appendix~\ref{app:code} for the scripts.

\paragraph{Checks of the extended results.}
With seed $261226$, \texttt{second\_checks.py} tested the three paths in Proposition~\ref{prop:triangle} at $6{,}480$ points in dimensions one through eight. All sampled radii were below $0.948$ and the strictly lower entries changed by less than $10^{-14}$. For Theorem~\ref{thm:uniformsof}, $2{,}000$ round trips included $1{,}000$ rank-deficient cases and $387$ active first expansions. The maximum absolute entrywise recovery error was below $10^{-12}$. For Proposition~\ref{prop:fixed} we compared the split-space conditions with direct polynomial invariance on $512$ coordinate spaces and $60$ additional coupled test cases for each of four plants. All $2{,}288$ outcomes agreed. These checks supplement the proofs.

\begin{table}[!ht]\centering\small
\begin{tabular}{@{}>{\raggedright\arraybackslash}p{3.5cm}>{\raggedright\arraybackslash}p{5.5cm}>{\raggedright\arraybackslash}p{6.1cm}@{}}\toprule
Claim & Test & Outcome\\\midrule
Theorem~\ref{thm:sof}(b) & exact Jury conditions & two intervals, $0$ unstable\\
Example~\ref{ex:annulus} & exact $\tr$, $\det$, rotation symmetry & annulus confirmed\\
Theorem~\ref{thm:module} (sparsity) & 399 nonempty pattern draws, 20 midpoint pairs each & all sampled classifications agree (93 / 306)\\
Corollary~\ref{cor:sofmodule} & left substitution, 300 random $n=3$ instances, 30 pairs each & all sampled classifications agree (30 / 270)\\
Corollary~\ref{cor:sof2} & 200 square full-rank $B$ and 200 single-input trials, $n=2$ & 200 and 159 stabilizers recovered. Where none was returned, random search found none in 900 trials per instance\\
Theorem~\ref{thm:ref} & 100 problems, $n=5$, two plants, two choices of $\mathcal T$ & $J(K_1)\le c\le J(K_0)$ within relative tolerance $10^{-5}$ in 200 tests. At BFGS candidates $|c/J-1|$ up to $7\cdot10^{-5}$\\
Proposition~\ref{prop:dofuniform} & 40 plants, $n=3$ & max closed-loop radius $0.9847$\\
Theorem~\ref{thm:ring} & 6000 gains, $s=1.2$, grid of 401 values of $\theta$ & no mismatch in grid comparison outside a $10^{-3}$ band about radius one. Quadratic margin below $10^{-7}$\\
Proposition~\ref{prop:quad}(b) & 60 pairs, $n=2$, $m=1$, test designs with margin $>10^{-5}$ & $\rho(\Pi)^{1/8}<1$ for all 256 products of length eight per tested design\\
Proposition~\ref{prop:quad}(c) & 60 scalar-block designs and 60 comparisons to vertices & no violations on 41 grid points for margins $>10^{-5}$. Signs agree when both absolute margins exceed $10^{-6}$\\
Proposition~\ref{prop:tie}(b) & $\dim\mathfrak M(\cS)$ by linear algebra, $N=3$, $k_i=4$ & $61=\sum_ik_i(k_i+1)+1$\\
Remark~\ref{rem:redundant} & $wA=w$, $wB=0$ for the sampled model & residual below $10^{-15}$\\\bottomrule
\end{tabular}
\caption{Exact identities and numerical checks. In the reference update row $c$ denotes the solver's reported objective. It is not a certified value of the infimum.}
\end{table}

\clearpage
\section{Open problems}\label{sec:class}

\begin{question}\label{q:rational}
In a semialgebraic sequence, suppose (V) uses rational maps with rational inverses and (E) must define its lifted matrix on the entire product $V\times\R^k$ for a base problem on $V$, in either direction. Require the lifted matrix entries to be rational functions defined throughout that product and affine in the slack. Is every contractible open semialgebraic solution set reachable under these rules? Proposition~\ref{prop:rationaltube} settles the version allowing general open semialgebraic slack domains.
\end{question}

\begin{question}\label{q:uniform}
If $E$ is jointly open and semialgebraic with every nonempty fibre contractible, which further conditions ensure a uniform reformulation in Definition~\ref{def:uniform}? Proposition~\ref{prop:selection} already supplies a continuous semialgebraic section and a fibrewise contraction.
\end{question}

\begin{question}
Can the uniform second-order construction of Theorem~\ref{thm:uniformsof} be replaced by one rational map with a rational inverse, both defined on the respective feasible sets across all ranks?
\end{question}

\begin{question}
For general $(A_i,B_i)$, is the set of mode-dependent gains that stabilize under arbitrary switching always empty or contractible? For $B_i=I$ it is contractible (Proposition~\ref{prop:jsrshape}).
\end{question}

\begin{question}
Under what additional assumptions does the reference update of Theorem~\ref{thm:ref} yield a globally minimizing gain, or admit a modification with a global guarantee? Stationarity of stabilizing accumulation points alone does not imply global optimality or even existence of a minimizer.
\end{question}

\begin{question}
Theorem~\ref{thm:dofmodule} allows all $(X,Y)\in\Omega$. If the Lyapunov blocks and coordinate transformations are restricted, for instance to block-diagonal matrices, which normalized images are convex? When does normalization also preserve stabilizability within the original controller class?
\end{question}

\begin{question}
Under the specific load-frequency dynamics of Section~\ref{sec:Mlfc}, when is the set of stabilizing gains using the local measurements of Proposition~\ref{prop:tie} contractible? Example~\ref{ex:netcounter} uses unrestricted plant matrices.
\end{question}

\section{Reproducibility}\label{app:code}
The source archive includes the following scripts in \texttt{anc/}. Run figure scripts from the archive root, with the \texttt{fig/} directory present. Times are indicative and depend on hardware.
\begin{itemize}[leftmargin=*,itemsep=1pt,parsep=1pt]
\item \texttt{verify\_exact.py} checks Theorem~\ref{thm:sof}(b), Examples~\ref{ex:annulus}, \ref{ex:dof} and~\ref{ex:sf}, and the rank-one determinant identity used in Theorem~\ref{thm:sof}(a) (about 2\,s).
\item \texttt{numerics.py} tests Theorem~\ref{thm:module} on sparsity patterns and checks dynamic reconstruction.
\item \texttt{lfc\_ref.py} tunes reference matrices for Table~\ref{tab:reftune} (about 25\,min on four cores).
\item \texttt{lfc\_net.py} tests Theorem~\ref{thm:ref} (\texttt{check}) and computes Tables~\ref{tab:Mbig} and~\ref{tab:refbig} (\texttt{big}), Table~\ref{tab:refspeed} (\texttt{speed 3 12 10} and \texttt{speed 5 12 2}) and the tree comparisons (\texttt{radial}).
\item \texttt{lfc.py} covers Table~\ref{tab:lfc}, Proposition~\ref{prop:tie}(b) and Remark~\ref{rem:redundant} (about 1\,min on four cores).
\item \texttt{robust\_switch.py} tests Theorem~\ref{thm:ring}, Remark~\ref{rem:ringsharp} and Proposition~\ref{prop:quad}(b),(c).
\item \texttt{shapes.py} generates Figure~\ref{fig:shapes} and \texttt{figs.py} generates the other external plots. The state-feedback chain uses TikZ.

\item \texttt{module\_ext.py} covers Table~\ref{tab:slack} and the midpoint tests after Remark~\ref{rem:dofsurvive} (about 2\,min).
\item \texttt{part2.py} tests left multiplication in Corollary~\ref{cor:sofmodule}, two cases of Corollary~\ref{cor:sof2}, and the reconstruction of Proposition~\ref{prop:dofuniform} numerically. The last test checks the rank-one affinity in Proposition~\ref{prop:rankone} symbolically for $n=3,4$.
\item \texttt{independent\_checks.py} checks gain recovery, the dynamic transformation, the scalar nonattainment example, the cubic stability test, the robust region and the multiplier dimension independently of the SDP solver.
\item \texttt{second\_checks.py} checks the updated scalar example, the triangular homotopy and permutation example, the net-flow embedding, the rank-uniform map and the fixed-plant criterion. Run with Python 3.10 or later and NumPy, with assertions enabled.
\end{itemize}
\par\smallskip\noindent The scripts use Python 3, NumPy, SciPy, SymPy, Matplotlib, CVXPY and Clarabel. The two independent verification scripts require only Python 3.10 or later and NumPy.

\end{document}